\documentclass[aps,prd,twocolumn,showpacs,superscriptaddress,nofootinbib,preprintnumbers]{revtex4-2}

\usepackage{amsmath,amssymb}
\usepackage{color}
\usepackage{graphicx}
\usepackage{appendix}
\usepackage{makecell}
\usepackage{bm}
\usepackage[colorlinks=true,citecolor=blue,linkcolor=blue,urlcolor=blue,backref=false,pdfborder={0 0 0}]{hyperref}
\usepackage{aas_macros}

\newcommand{\Aiso}{A_\mathrm{iso}}
\newcommand{\niso}{n_\mathrm{iso}}
\newcommand{\kiso}{k_\mathrm{iso}}
\newcommand{\fiso}{f_\mathrm{iso}}

\begin{document}

\title{(Non-)Convergence of the Small-Scale Ly$\alpha$ Forest Flux Power Spectrum at $z = 4-5$ in Blue Tilt Cosmologies}

\begin{abstract}

A large family of well-motivated models of dark matter and inflationary physics predicts an enhancement of small-scale power relative to the standard Cold Dark Matter (CDM) paradigm.
Such scenarios affect the formation and dynamics of small-scale gas structures in the intergalactic medium (IGM) which can be directly probed at high-redshift using the Lyman-$\alpha$ (Ly$\alpha$) forest of high-redshift quasars.  
These are also sensitive to the hydrodynamical response of the IGM to photo-heating by cosmic reionization at $z > 5$, which erases (pressure-smooths) kpc-scale structures over a timescale of several hundreds of Myr.  
Capturing these structures, their dynamics, and their effect on the post-reionization IGM likely requires a spatial resolution of a few co-moving kpc or better, higher than typical Ly$\alpha$ forest simulations. 
This work investigates the interplay between reionization pressure smoothing and enhanced dark matter small-scale structure, focusing on the spatial resolution required to capture these effects.  
We find that, for the case of a 
$k^3$ adiabatic enhancement near the boundary of current upper limits from Milky Way satellite galaxies, the highest spatial resolution we can simulate ($2.5$ $h^{-1}$kpc) within a marginally representative box size ($5$ $h^{-1}$Mpc) fails to converge at the $20\%$ level on the Ly$\alpha$ forest flux power spectrum at $k \approx 0.2-0.3$ s km$^{-1}$. 
We additionally find that more recent reionization histories yield less well-converged flux power spectra and larger flux power enhancements in the enhanced structure model relative to CDM.
Our results suggest that the effects of reionization and cosmology on the $4 < z < 5$ forest flux power spectrum, and the numerical requirements needed to resolve them, are all tightly coupled to each other.  

\end{abstract}

\author{Christopher Cain}
\affiliation{Institute of Astronomy, University of Cambridge, Madingley Road, Cambridge CB3 0HA, UK}
\affiliation{KICC - Kavli Institute for Cosmology Cambridge,
Madingley Road, CB3 0HA Cambridge, United Kingdom}
\affiliation{School of Earth and Space Exploration, Arizona State University, Tempe, AZ 85281, USA}

\author{Kimberly K.~Boddy}
\affiliation{Texas Center for Cosmology and Astroparticle Physics, Weinberg Institute for Theoretical Physics, Department of Physics, The University of Texas at Austin, Austin, TX 78712, USA}

\author{Simeon Bird}
\affiliation{Department of Physics and Astronomy, University of California, Riverside, CA 92521, USA}

\author{Anson D'Aloisio}
\affiliation{Department of Physics and Astronomy, University of California, Riverside, CA 92521, USA}

\author{Hy Trac}
\affiliation{Department of Physics, Carnegie Mellon University, Pittsburgh, PA 15213, USA}
\affiliation{McWilliams Center for Cosmology and Astrophysics, Carnegie Mellon University, Pittsburgh, PA 15213, USA}

\maketitle

\section{Introduction}
\label{sec:intro}

Cold and collisionless dark matter (CDM) describes the large scale structure of our Universe remarkably well~\cite{Planck:2018vyg, AtacamaCosmologyTelescope:2025blo, SPT-3G:2025bzu, DES:2024pwq, DESI:2025zgx}.
Structure formation at small scales, on the other hand, is less well constrained and provides an opportunity to scrutinize the concordance $\Lambda$CDM cosmological model and search for deviations.  
In particular, departures from the scale-invariant spectrum inferred by cosmic microwave background (CMB) measurements and large-scale structure (LSS) surveys could indicate beyond-$\Lambda$CDM physics.

A number of well-motivated models of new physics predict enhanced small-scale power, while leaving the successes of $\Lambda$CDM at large scales intact.
Nonstandard inflationary models~\cite{Barrow:1993zq, Linde:1996gt, Garcia-Bellido:1996egv, Gong:2010zf, Lyth:2010zq, Braglia:2020eai, Ebadi:2023xhq, Wang:2024vfv}, quantum decoherence during inflation~\cite{Martin:2018zbe, deKruijf:2024ufs}, bouncing cosmologies~\cite{Cai:2013kja}, primordial magnetic fields~\citep{Subramanian2016,Pavicevic2025}, gravitational particle production of dark matter~\cite{Chung:2004nh, Chung:2011xd, Chung:2013rda, Graham:2015rva, Ling:2021zlj, Kolb:2023ydq, Cyncynates:2023zwj}, and ultralight bosons (e.g., axions)~\cite{Kasuya:2009up, Chung:2015pga, Chung:2016wvv, Cyncynates:2022wlq, Chung:2023xcv, Chung:2024ctx, Amin:2022nlh, Amin:2025dtd, Amin:2025sla} produce power-law enhancements of small-scale structure.
Such enhancements over $\Lambda$CDM have been constrained by a variety of cosmological and astrophysical probes, such as CMB spectral distortions~\cite{Chluba:2012we, Chluba:2013dna}, CMB anisotropies~\cite{Planck:2018jri}, LSS~\cite{Lucchin:1995ff, Borgani:1995rq, Chung:2017uzc, Feix:2019lpo, Feix:2020txt, Buckley:2025zgh}, the Lyman-$\alpha$ (Ly$\alpha$) forest~\cite{Sugiyama:2003tc, Afshordi:2003zb, Irsic2020, Garcia-Gallego:2026phh}, UV luminosity functions~\cite{Yoshiura:2020soa, Sabti:2021unj, Gorghetto:2025uls, Co:2026klr}, Milky Way satellites~\cite{Esteban:2023xpk, Dekker:2024nkb, Graham:2024hah, Wu:2024tdh}, and strong lensing~\cite{Karami:2018qrl, Gilman:2021gkj}.
Additionally, there have been forecasts for future probes, such as ground- and space-based galaxy surveys~\cite{Chung:2023syw} and 21-cm measurements~\cite{Kawasaki:2011ze, Takeuchi:2013hza, Sekiguchi:2013lma, deKruijf:2024voc, Qin:2025gik}.

The subject of this work is the Ly$\alpha$ forest of high-redshift quasars, which has been shown to be able to probe small-scale enhancements to $\Lambda$CDM at the frontier of existing constraints~\citep[e.g.][]{Viel2004,Viel2005,Irsic2020}.  
The forest at redshifts $z = 2-5$ is sensitive to density fluctuations in the low-density intergalactic medium (IGM), reaching below the mass scale of star-forming halos.
Structures at these scales, which include dense filaments and cosmological minihalos~\citep{Shapiro2004} in the $10^4 \lesssim M \lesssim 10^8 M_{\odot}$ mass range, can host non-star-forming gas clumps whose abundance and dynamics can have a significant impact on the small-scale Ly$\alpha$ forest.  
As such, the forest at these redshifts has been used to place strong constraints on enhancements of power at these scales, where deviations from $\Lambda$CDM are otherwise challenging to probe~\cite{Bechtol:2022koa,Sugiyama:2003tc, Afshordi:2003zb, Irsic2020, Garcia-Gallego:2026phh}.   
Some studies have even found a preference for models of enhanced power at $k \gtrsim  20$ Mpc$^{-1}$~\citep{Pavicevic2025, Garcia-Gallego:2026phh} using measurements of the Ly$\alpha$ forest flux power spectrum from Ref.~\cite{Boera2019} at $4 < z < 5$.
These findings further motivate study of IGM physics in these enhanced-power scenarios.

The physical models that produce power-law enhancements can arise from modifications of the primordial adiabatic power spectrum or from the introduction of small-scale isocurvature.
Adiabatic and isocurvature modes possess different transfer functions (TFs) that give rise to different matter power spectra, so nominally, simulating a given enhancement scenario would apply to only one case or the other.
However, we find an approximate mapping (over a range of scales relevant for our work) between the linear TFs for adiabatic and uncorrelated dark matter isocurvature modes\footnote{We focus our study on dark matter isocurvature modes that are completely uncorrelated with the adiabatic modes, but a similar matching procedure can be done with other forms of isocurvature.} that allows our findings to apply broadly to a wide range of models.

We explore the properties of the IGM for an enhanced-power scenario that lies near the boundary of upper limits from Milky Way dwarf galaxies~\citep{Esteban:2023xpk, Dekker:2024nkb} using detailed numerical simulations of a re-ionizing IGM.  
Our simulations capture an effect that has been under-studied in the context of Ly$\alpha$ forest constraints on dark matter: the pressure-smoothing and evaporation of mini-halos by reionization at $z > 5$.  
When ionization fronts (I-fronts) sweep through the universe, they impulsively heat IGM gas from $10-1000$K to $20000-30000$K via photo-ionizations~\citep{DAloisio2019,Zeng2021}.
An important set of consequences of this heating is the photo-evaporation of minihalos by I-fronts~\citep{Shapiro2004,Iliev2005,Chan2023} and pressure-smoothing of over-dense filaments~\citep{McQuinn2011,Park2016,DAloisio2020,Nasir2021}.  
Following Refs.~\cite{DAloisio2020,Nasir2021}, we collectively term these two processes as ``relaxation.''
Their principal effect is to erase the smallest gas structures in the IGM over a timescale of hundreds of Myr, ultimately suppressing small-scale fluctuations in the Ly$\alpha$ forest~\citep[e.g.][]{Nasir2016,Puchwein2023,Doughty2023}.

On the other hand, dynamical relaxation can also produce a temporary enhancement in small-scale IGM temperature and velocity fluctuations~\citep{Hirata2018,Montero-Camacho2024,Cain2024a,Irsic2026}, both of which also influence the Ly$\alpha$ forest.
Over-pressured, high-density gas expands into small-scale voids, driving adiabatic cooling (heating) inside (at the boundaries of) minihalos and filaments.
This effect can produce large small-scale fluctuations in temperature and peculiar velocity that can persist down to $z = 4$ or even later.
Fully capturing these enhanced fluctuations requires very high spatial resolution, since they are sensitive to the details of how the smallest structures in the cold, fully neutral IGM are erased by reionization.
These structures, which can have sizes of a co-moving kpc or smaller~\citep{Gnedin2000}, are typically not fully resolved in Ly$\alpha$ forest studies at $z \gtrsim 4$.  
They are also much more abundant in dark matter cosmologies with enhanced small-scale power, suggesting that these effects should be tightly coupled to dark matter physics.

The importance of understanding the interplay between dark matter physics, reionization, and small-scale IGM structure in the context of the $4 < z < 5$ Ly$\alpha$ forest has been accentuated by several recent developments.  
Several lines of evidence have emerged from studies of $z > 5$ quasar spectra that reionization ended somewhere between $z = 5$ and $6$~\citep{Becker2015,Bosman2018,Eilers2018,Kulkarni2019,Keating2019,Nasir2020,Becker2021,Zhu2022,Zhu2023,Gaikwad2023,Zhu2024,Spina2024,Becker2024,Qin2024,Hashemi2026,Zhu2026}.  
This, combined with a late midpoint inferred from \textit{Planck} low-$\ell$ polarization data~\citep{Planck:2018vyg,Tristram2024}, indications of a short duration of reionization from small-scale CMB anisotropies~\citep{Reichardt2020,Beringue2025,Chaubal2026}, and complementary evidence of a late and rapid reionization from galaxy Ly$\alpha$ damping wings~\citep{Umeda2023,Tang2024b,Kageura2025} together paints the picture of a late and rapid reionization.  
In this picture, at $z = 5$, most of the IGM was likely re-ionized within the last few hundred Myr, roughly the timescale over which relaxation is expected to take place~\citep{DAloisio2020}.  
This suggests that the highest-redshift flux power spectrum measurement from Ref.~\cite{Boera2019} may be sampling the IGM at various stages of the relaxation process.

To address these questions, we perform a suite of simulations to study how dynamical relaxation affects the Ly$\alpha$ forest in both $\Lambda$CDM and scenarios that predict a power-law enhancement in small-scale power, the latter of which should be more strongly impacted by small-scale hydrodynamical effects.
Towards this end, we seek to understand the associated requirements for spatial resolution to achieve a converged Ly$\alpha$ forest flux power spectrum. 
We also consider the implications of our findings for potential constraints of new physics and reionization, leaving a more rigorous comparison with data to future work.

This paper is organized as follows.
In Sec.~\ref{sec:spectrum}, we present our modeling of the primordial and matter power spectra and describe our procedure for matching between enhancements from adiabatic versus isocurvature modes.
In Sec.~\ref{sec:simulations}, we describe our simulations, including how we generate our initial conditions and model the effects of reionization on small-scale structure.  Sec.~\ref{sec:results} presents our main results, including convergence of the small-scale Ly$\alpha$ forest in different cosmologies and how this changes under different reionization scenarios.
We conclude in Sec.~\ref{sec:conclusions}.
Throughout, we assume the following cosmological parameters, unless otherwise noted: $\Omega_m = 0.305$, $\Omega_{\Lambda} = 1 - \Omega_m$, $\Omega_b = 0.048$, $h = 0.68$, $n_s = 0.9667$, and $\sigma_8 = 0.82$, consistent with \textit{Planck} 2018 results~\cite{Planck:2018vyg}.
We fix the effective number of relativistic neutrino species to $N_\mathrm{eff} = 3.046$ and assume neutrinos are massless.
Distances are in co-moving units unless otherwise specified, and velocities\footnote{Hubble flow velocities (in proper km/s) are related to co-moving distance units via $1~\mathrm{s/km} = 10 (1+z) \left[ \Omega_M (1+z)^3 + \Omega_\Lambda\right]^{-1/2}~\mathrm{h/Mpc}$.  } are quoted in proper units.

\section{Modeling Enhanced Power at Small Scales}
\label{sec:spectrum}

CMB anisotropy measurements are consistent with a nearly scale-invariant primordial power spectrum at large scales of $k \lesssim 1~\mathrm{Mpc}^{-1}$~\cite{Planck:2018vyg, AtacamaCosmologyTelescope:2025blo, SPT-3G:2025bzu}; thus, any substantial modifications must be limited to small scales, where the primordial spectrum is less well-constrained or not currently constrained at all.
In Sec.~\ref{sec:spectrum-primordial}, we describe our parameterizations for modeling a small-scale blue tilt via an enhancement to the primordial adiabatic power spectrum or an enhancement from uncorrelated CDM isocurvature.
We discuss the effect on the linear matter power spectrum in Sec.~\ref{sec:spectrum-matter} and provide a mapping between the two enhancement scenarios in Sec.~\ref{sec:spectrum-matching}.

\subsection{Primordial power spectrum}
\label{sec:spectrum-primordial}

\subsubsection{Adiabatic spectrum}
The dimensionless power spectrum of primordial adiabatic scalar perturbations is
\begin{equation}
  \mathcal{P}_\mathcal{R} (k)
  \equiv \frac{k^3}{2\pi^2} P_{\mathcal{R}}(k)
  = A_s \left(\frac{k}{k_0}\right)^{n_s - 1} \,,
  \label{eq:pps_adiabatic}
\end{equation}
where $k$ is the wave number associated with modes of the curvature perturbation $\mathcal{R}$, $P_{\mathcal{R}}$ is the dimensionful primordial adiabatic power spectrum, and $A_s$ and $n_s$ are the spectral amplitude and tilt, respectively.
We use the pivot scale $k_0 = 0.05~\mathrm{Mpc}^{-1}$, which aligns with the typical choice used for CMB analyses.

\begin{figure}[t]
  \centering
  \includegraphics[width=0.95\linewidth]{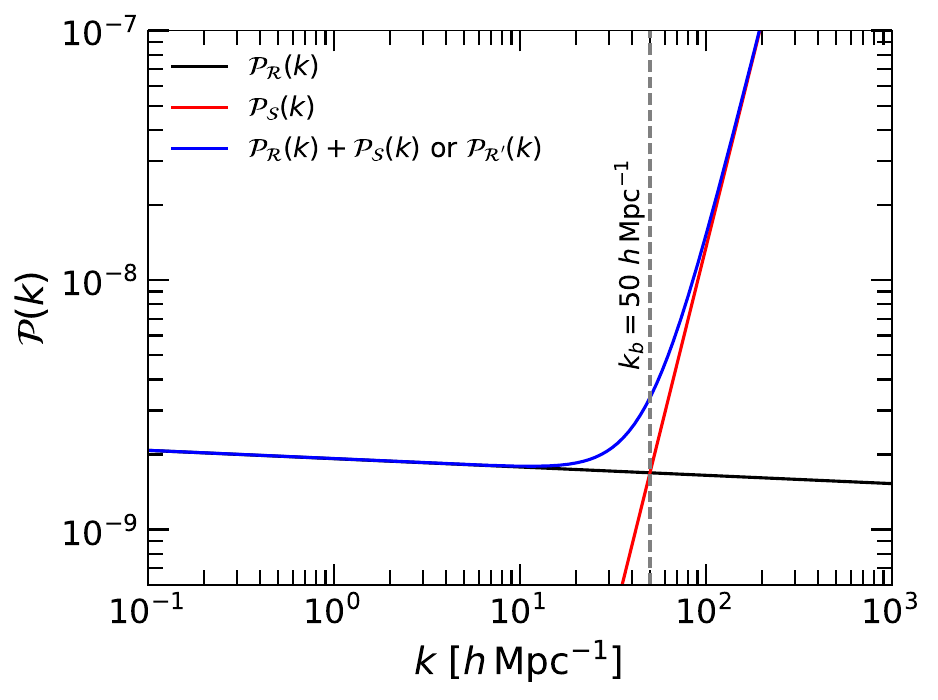}
  \caption{Primordial power spectra for scalar adiabatic and/or uncorrelated CDM isocurvature perturbations as a function of wave number $k$.
    We show the standard adiabatic spectrum (solid black) with tilt $n_s=0.9667$ and amplitude $A_s=2.1 \times 10^{-9}$ at the pivot scale $k_0 = 0.05~\mathrm{Mpc}^{-1}$.
    A total blue-tilted primordial spectrum (blue solid) is generated by introducing a power-law break in the adiabatic spectrum or incorporating a CDM isocurvature mode (solid red), which we assume to be uncorrelated with the adiabatic mode.
    For both cases, we set the scale of the power-law break at $k_b = 50~h$ Mpc$^{-1}$ and the power-law index $n_b = 3$ (or isocurvature tilt $\niso = 4$).  }
  \label{fig:primordial}
\end{figure}

The first mechanism we consider for obtaining a small-scale enhancement is modifying the primordial adiabatic power spectrum at scales below a power-law breaking scale $k_b$.
Physical models~\cite{Barrow:1993zq, Linde:1996gt, Garcia-Bellido:1996egv, Gong:2010zf, Lyth:2010zq, Braglia:2020eai, Ebadi:2023xhq, Wang:2024vfv, Martin:2018zbe, deKruijf:2024ufs, Cai:2013kja} exhibit smooth transitions between the standard form of the adiabatic spectrum in Eq.~\eqref{eq:pps_adiabatic} for $k \ll k_b$ and a power-law enhancement with spectral index (not tilt) $n_b > 0$ for $k \gg k_b$.
We employ the following parameterization:
\begin{equation}
  \mathcal{P}_{\mathcal{R}'} (k) = A_s \left(\frac{k}{k_0}\right)^{n_s - 1} \left[ 1 + \left(\frac{k}{k_b}\right)^{n_b - n_s + 1} \right] \,,
  \label{eq:pps_adiabatic_smooth_break}
\end{equation}
which has the desired features at limiting values of $k$, as demonstrated in Fig.~\ref{fig:primordial}.
We distinguish Eq.~\eqref{eq:pps_adiabatic_smooth_break} from Eq.~\eqref{eq:pps_adiabatic} by denoting the curvature perturbation with a prime: $\mathcal{R}'$.

In the transition region near $k \sim k_b$, the functional form of the primordial spectrum is model-dependent; however, a common feature among models is that the transition region spans a small range in $k$.
An extreme parameterization would be a piecewise continuous function that abruptly changes the spectral index from $n_s - 1$ to $n_b$ at $k=k_b$.
The piecewise function is smaller than Eq.~\eqref{eq:pps_adiabatic_smooth_break} by a factor of 2 at the transition.
We have verified that using the piecewise function with $n_b=3$ has a $\lesssim 5\%$ impact on our simulations of the Lyman-$\alpha$ forest flux power, so we do not expect any model-dependence near the transition to affect our main results.

\subsubsection{CDM isocurvature spectrum}
Another mechanism to generate enhanced power is through an isocurvature mode $\mathcal{S}$, producing a total dimensionless primordial power spectrum
\begin{equation}
  \mathcal{P}_\mathrm{tot} (k) = \mathcal{P}_\mathcal{R} (k) + \mathcal{P}_\mathcal{S} (k) \,,
  \label{eq:pps_total}
\end{equation}
where we assume that the adiabatic and isocurvature modes are completely uncorrelated.
For an isocurvature power spectrum
\begin{equation}
  \mathcal{P}_\mathcal{S} (k) = \Aiso \left(\frac{k}{k_0}\right)^{\niso - 1} \,,
  \label{eq:pps_isocurvature}
\end{equation}
where $A_{\rm iso}$ and $n_{\rm iso}$ are the amplitude and tilt for the isocurvature mode, respectively.
The smooth power-law break occurs around the scale
\begin{equation}
  \kiso = k_0 \fiso^{2/(n_s - \niso)} \,,
  \label{eq:k_b}
\end{equation}
where
\begin{equation}
  \fiso^2 \equiv \frac{\Aiso}{A_s} = \left(\frac{\kiso}{k_0}\right)^{n_s - \niso}
\end{equation}
represents the relative amplitude of the isocurvature perturbation.
While there can be multiple isocurvature modes with arbitrary cross-correlations present in the Universe, we consider only a single, completely uncorrelated isocurvature mode.

In particular, we focus on CDM isocurvature, which is generated in various early-Universe models of dark matter and can produce a range of spectral tilts $\niso$~\cite{Chung:2004nh, Chung:2011xd, Chung:2013rda, Graham:2015rva, Ling:2021zlj, Kolb:2023ydq, Cyncynates:2023zwj, Kasuya:2009up, Chung:2015pga, Chung:2016wvv, Cyncynates:2022wlq, Chung:2023xcv, Chung:2024ctx, Amin:2022nlh, Amin:2025dtd, Amin:2025sla}.
An interesting scenario is the case of ``white-noise isocurvature,'' which features a steep blue-tilted spectrum with $\niso = 4$, resulting in a flat, scale-free \textit{dimensionful} primordial power spectrum at small scales.
We study this particular case because of its connection to dark matter models, such as axion-like particles, and because of the significant impact that such a steep slope has on small-scale observables.
While some models predict correlations between the isocurvature and adiabatic modes, neglecting the contribution from the cross-correlation in Eq.~\eqref{eq:pps_total} results in a conservative limit on the amplitude of isocurvature, assuming the contribution is positive.

As shown in Fig.~\ref{fig:primordial}, the form of the blue-tilted adiabatic spectrum in Eq.~\eqref{eq:pps_adiabatic_smooth_break} matches precisely that of the total spectrum with isocurvature in Eq.~\eqref{eq:pps_total} if we identify $n_b = n_\mathrm{iso} - 1$ and $k_b = \kiso$.
However, these two cases are distinct when considering the clustering of matter, because adiabatic and isocurvature modes do not experience the same growth during radiation domination.

\subsection{Linear matter power spectrum}
\label{sec:spectrum-matter}

Enhanced primordial power results in an enhancement of the dimensionless linear matter power spectrum
\begin{subequations}
  \begin{align}
    \Delta^2_{\mathcal{R}'}(k,z) &= \mathcal{P}_{\mathcal{R}'}(k) T^2_\mathrm{ad}(k,z) \label{eq:mps_adiabatic_break} \\
    \Delta^2_{\mathcal{R}+\mathcal{S}}(k,z) &= \mathcal{P}_\mathcal{R}(k) T^2_\mathrm{ad}(k,z) + \mathcal{P}_\mathcal{S}(k) T^2_\mathrm{iso}(k,z) \label{eq:mps_isocurvature} \,,
  \end{align}
  \label{eq:mps}%
\end{subequations}
where $T_\mathrm{ad}$ and $T_\mathrm{iso}$ are the linear matter TFs that arise from the evolution of modes with adiabatic and CDM-isocurvature initial conditions, respectively.
Assuming massless neutrinos, baryons and CDM constitute the total matter abundance: $\Omega_m = \Omega_b + \Omega_c$.
The linear matter TF thus has contributions from both matter components, weighted by their fractional contributions to $\Omega_m$:
\begin{equation}
  T_X(k,z) = \frac{\Omega_b}{\Omega_m} T_{X,b} (k,z) + \frac{\Omega_c}{\Omega_m} T_{X,c} (k,z)
\end{equation}
where $X\in \{\mathrm{ad}, \mathrm{iso}\}$.

\begin{figure}[t]
  \centering
  \includegraphics[width=0.95\linewidth]{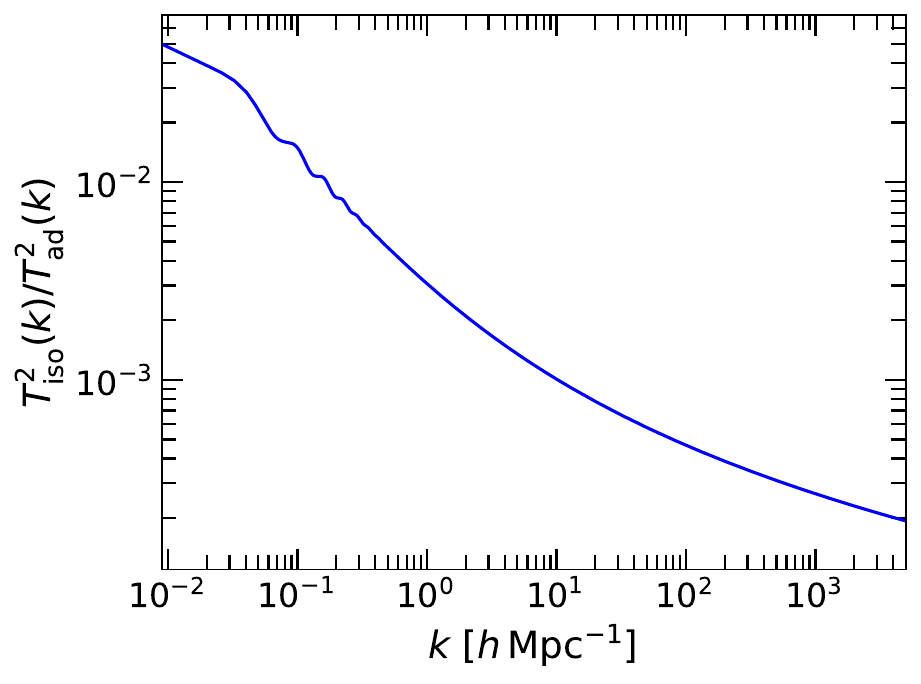}
  \caption{Ratio of the square of the linear matter TFs for isocurvature and adiabatic modes, as a function of the mode wavenumber $k$.
    For $k\gg k_\mathrm{eq}$, matter perturbations experience scale-independent growth, so this ratio is constant at late times.}
  \label{fig:transfer-ratio}
\end{figure}

After matter-radiation equality, all matter perturbations deep within the horizon ($k \gg k_\mathrm{eq}$, where $k_\mathrm{eq}$ is the wavenumber of the mode entering the horizon at equality) have the same growth function, regardless of initial condition (i.e., adiabatic vs.\ isocurvature).
Therefore, the scale-dependent ratio of the adiabatic and isocurvature TFs remains constant at late times and small scales, as we show in Fig.~\ref{fig:transfer-ratio}.
Moreover, this ratio is the same for the individual baryon and CDM TFs, which allows us to cast the blue-tilt modifications to the linear matter power spectrum, with respect to the standard adiabatic scenario, as
\begin{subequations}
  \begin{align}
    \frac{\Delta^2_{\mathcal{R}^\prime}(k,z)}{\Delta^2_{\mathcal{R}}(k,z)} &= 1 + \left(\frac{k}{k_b}\right)^{n_b - n_s + 1}
    \label{eq:mps_adiabatic_break_ratio} \\
    \frac{\Delta^2_{\mathcal{R}+\mathcal{S}}(k,z)}{\Delta^2_{\mathcal{R}}(k,z)} &= 1 + \fiso^2 \left(\frac{k}{k_0}\right)^{\niso - n_s} \frac{T_\mathrm{iso}^2 (k)}{T_\mathrm{ad}^2 (k)} \label{eq:mps_isocurvature_ratio} \,,
  \end{align}
  \label{eq:mps_ratio}%
\end{subequations}
where we suppress writing the explicit $z$ dependence for the TFs.

\subsection{Approximate matching between enhancement scenarios}
\label{sec:spectrum-matching}

\begin{figure}[t]
  \centering
  \includegraphics[width=0.95\linewidth]{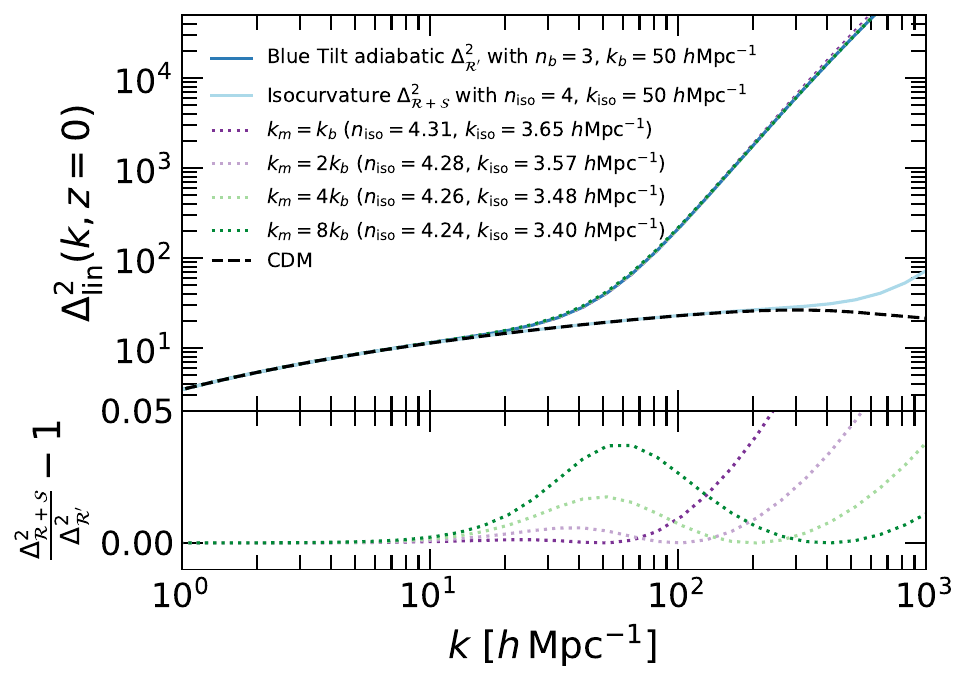}
  \caption{Matching of the dimensionless linear matter power spectrum, shown at $z=0$, between adiabatic and uncorrelated CDM isocurvature enhancements.
    The fiducial Blue Tilt model in \S\ref{sec:spectrum-fiducial} is for an adiabatic enhancement with $n_b=3$ and $k_b = 50~h\mathrm{Mpc}^{-1}$ (solid dark blue).
    Using the equivalent underlying primordial spectrum for CDM isocurvature with $\niso = n_b + 1$ and $\kiso = k_b$ produces a distinctly different matter power spectrum (solid light blue) due to the different evolution of isocurvature modes.
    We demonstrate our matching procedure at various $k_m$ (see legend) that produce matter power spectra with isocurvature enhancements (dotted green and purple) that agree well with the adiabatic Blue Tilt model, and the corresponding residual spectra (with respect to the Blue Tilt) are shown in the bottom panel.
    CDM is plotted for reference (black dashed).}
  \label{fig:matching}
\end{figure}

The difference between the adiabatic and isocurvature TFs shown in Fig.~\ref{fig:transfer-ratio} is due to the logarithmic enhancements small-scale adiabatic modes receive from growth during radiation domination.
Because the ratio $T_\mathrm{iso}(k)/T_\mathrm{ad}(k) \propto 1/\ln(k)$, the functional forms of the matter power spectra in Eq.~\eqref{eq:mps_ratio} cannot match exactly for any choice of $\{n_b,k_b,\niso,\Aiso\}$.
In particular, for $n_b = \niso - 1$ and $k_b = \kiso$ such that the primordial spectra in Eqs.~\eqref{eq:pps_adiabatic_smooth_break} and \eqref{eq:pps_total} coincide, the associated linear matter power spectra are not the same, as shown in Fig.~\ref{fig:matching}.

However, we can achieve an approximate matching between adiabatic and isocurvature enhancements by making the substitution
\begin{equation}
  \left.\frac{T^2_\mathrm{iso}(k)}{T^2_\mathrm{ad}(k)}\right|_{k=k_m} \to \left.A_m \left(\frac{k}{k_0}\right)^{\alpha_m} \right|_{k=k_m}
\end{equation}
in Eq.~\eqref{eq:mps_isocurvature_ratio}, where we choose the power-law substitution function to be the line tangent to $T^2_\mathrm{iso}(k)/T^2_\mathrm{ad}(k)$ (on a log-log scale, as shown in Fig.~\ref{fig:transfer-ratio}) at some matching scale $k_m$.
By equating the expressions in Eq.~\eqref{eq:mps_ratio}, for a given $k_b$ and $n_b$, the matched isocurvature parameters are
\begin{align}
  \Aiso &= \frac{A_s}{A_m} \left(\frac{k_0}{k_b}\right)^{n_b - n_s + 1} \\
  \niso &= n_b + 1 - \alpha_m \,.
\end{align}
The matching is optimized at the chosen scale $k_m$, as demonstrated in Fig.~\ref{fig:matching}.
The matching scale is relevant for $k_m \geq k_b$, and pushing $k_m$ to larger values forces better agreement at large $k$ while sacrificing agreement at scales near $k_b$.
Regardless, we can find a narrow range of isocurvature parameters to match with the enhanced adiabatic matter power spectrum to within 5\% over a wide range of $k$.
Although we demonstrate the matching at $z=0$, scale-independent growth of matter perturbations maintains matching at the redshifts of interest for our work.
We provide further details on matching in Appendix~\ref{app:matching}.

Finally, note that whether a small-scale enhancement is due to a break in the adiabatic spectrum or the addition of isocurvature, the power-law enhancement must cut off at some small scale determined by the details of a given model.
For the purposes of this work, we assume the power-law behavior holds up to $k \approx 10^3$ s km$^{-1}$, which is the smallest scale that our highest-resolution simulations achieve.

\subsection{Fiducial cosmology}
\label{sec:spectrum-fiducial}

Given our ability to match adiabatic and CDM isocurvature enhancements within the 5\% level, we can study a single blue-tilted scenario that applies to both cases.
For our simulations, we choose a fiducial cosmology with $k_b = 50~h\mathrm{Mpc}^{-1}$ and $n_b = 3$ for the enhanced adiabatic spectrum in Eq.~\eqref{eq:pps_adiabatic_smooth_break}.
Our fiducial case can approximately map to uncorrelated CDM isocurvature with, for example, $\fiso = 1.0 \times 10^{-3}$ and $\niso = 4.24$ (dotted dark green curve in Fig.~\ref{fig:matching}).  
Throughout the remainder of this paper, we refer to our fiducial enhanced scenario as the ``Blue Tilt'' cosmology.

\begin{figure*}
    \centering
    \includegraphics[width=0.95\linewidth]{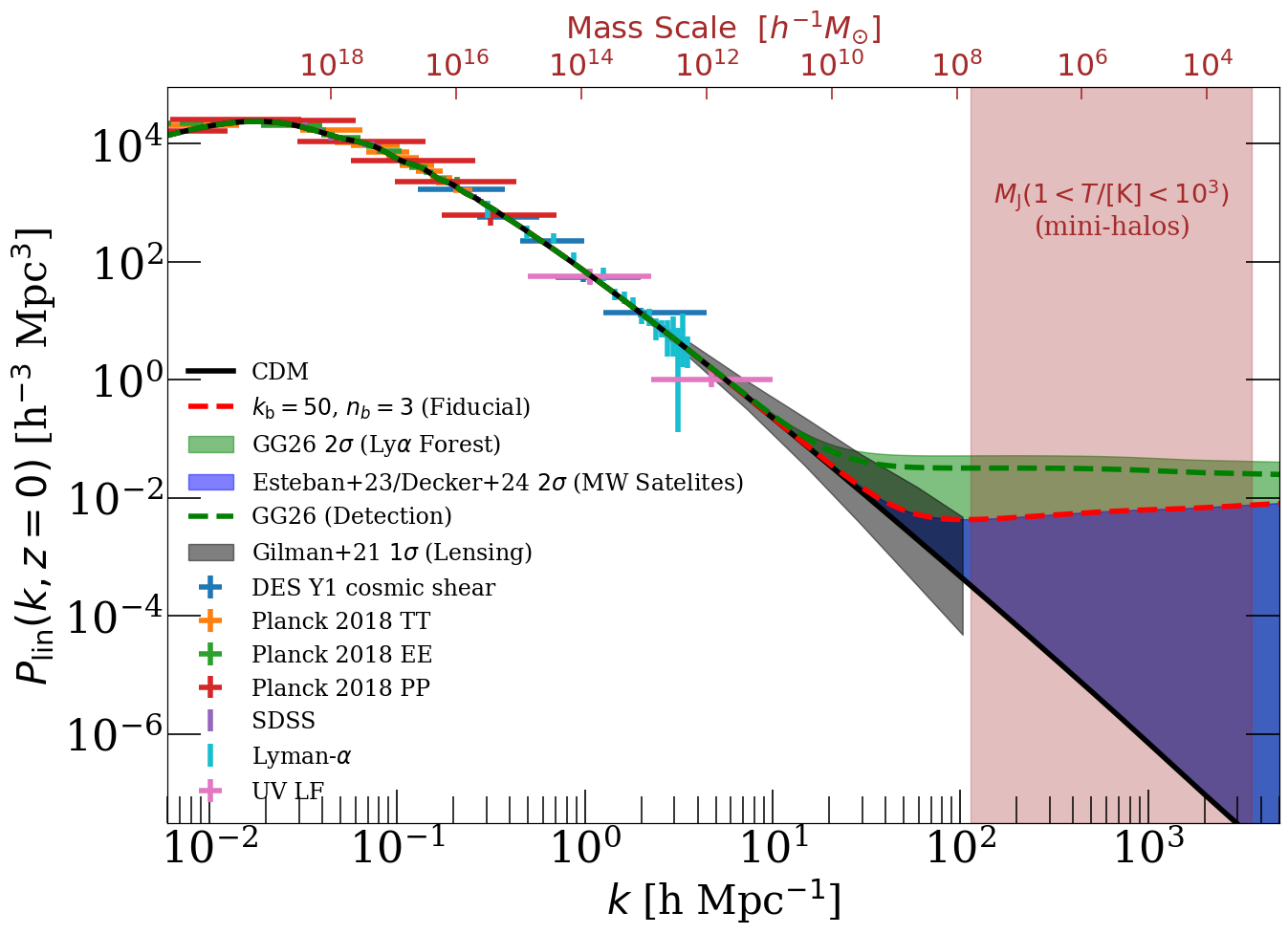}
    \caption{Linear matter power spectrum at $z = 0$ for the models considered in this work alongside measurements and limits from the literature.  The black solid and red-dashed curves show CDM and our fiducial Blue Tilt scenario, respectively.  Measurements at large scales are from the CMB anisotropy~\citep{Planck:2018vyg}, galaxy clustering from SDSS~\citep{Reid2010}, cosmic shear from DES~\citep{Troxel2018}, the Lyman-$\alpha$ forest~\citep{Viel2004,Chabanier2019}, and the galaxy UV luminosity function~\citep{Sabti:2021unj}.  The gray shaded region denotes small-scale lensing constraints from~\citet{Gilman:2021gkj}.  The upper limit and claimed iso-curvature detection from~\citet{Garcia-Gallego:2026phh} are shown as a green shaded region and dashed line, respectively. The most stringent upper limits on $n_b = 3$ adiabatic enhancements from Milky Way satellites from Refs.~\cite{Esteban:2023xpk,Dekker:2024nkb} are indicated by the blue-shaded region.  Our fiducial Blue Tilt model is selected to lie near the $2\sigma$ limits from these works.  The brown shaded region denotes the range of $k$ and mass scales expected for mini-halos in the cold, pre-reionization IGM.  This figure was inspired by Figure 10 of Ref.~\cite{Gilman:2021gkj} and Figure 1 of Ref.~\cite{Cain:2022ehj}.  }
    \label{fig:pk_lin_summary}
\end{figure*}

In Fig.~\ref{fig:pk_lin_summary} (based on Fig.~10 of Ref.~\cite{Gilman:2021gkj} and Fig.~1 of Ref.~\cite{Cain:2022ehj}), we show the dimensionful linear matter power spectrum at $z = 0$ for CDM (black solid) and our fiducial Blue Tilt scenario (red dashed).  
We show for comparison a collection of measurements constraining larger scales of $k \lesssim 10~h\,\mathrm{Mpc}^{-1}$ from CMB anisotropy~\citep{Planck:2018vyg}, large-scale structure~\citep{Reid2010,Troxel2018}, the Lyman-$\alpha$ forest~\citep{Viel2004,Chabanier2019}, the UV luminosity function~\citep{Sabti:2021unj}, and gravitational lensing~\citep{Gilman:2021gkj}
(see caption for details).  
Upper limits on $n_b = 3$ adiabatic-enhanced power models from Milky Way satellites~\cite{Esteban:2023xpk,Dekker:2024nkb} are also shown (blue shaded region).  
Note that our fiducial model, by design, lies very close to their $2\sigma$ upper limits.  
We also show for comparison the recent upper limit and claimed isocurvature detection from~\citet{Garcia-Gallego:2026phh} (shaded green region and dashed green curve).  
The brown shaded region denotes the range of $k$ scales (and halo masses, see top axis) corresponding to IGM Jeans masses for temperatures in the range $1 < T < 10^3$ K.  
Small-scale baryonic structures at these scales are sensitive to both reionization and the small-scale dark matter structure enhancements considered here.  

\section{Simulations of the Intergalactic Medium}
\label{sec:simulations}

\subsection{Initial Conditions}
\label{subsec:init_conditions}

We generate initial conditions for our simulations (described below) using first-order linear perturbation theory (1LPT) with separate TFs for dark matter and baryons from CAMB~\citep{Lewis2000}.  
For our simulations with a blue tilt, we re-scale the baryon and DM TFs in our fiducial CDM cosmology by the square root of the term in brackets in Eq.~\eqref{eq:pps_adiabatic_smooth_break}.  
Following Ref.~\cite{DAloisio2020}, we initialize our simulations at $z_{\rm init} = 300$.  

\begin{figure}
    \centering
    \includegraphics[width=0.98\linewidth]{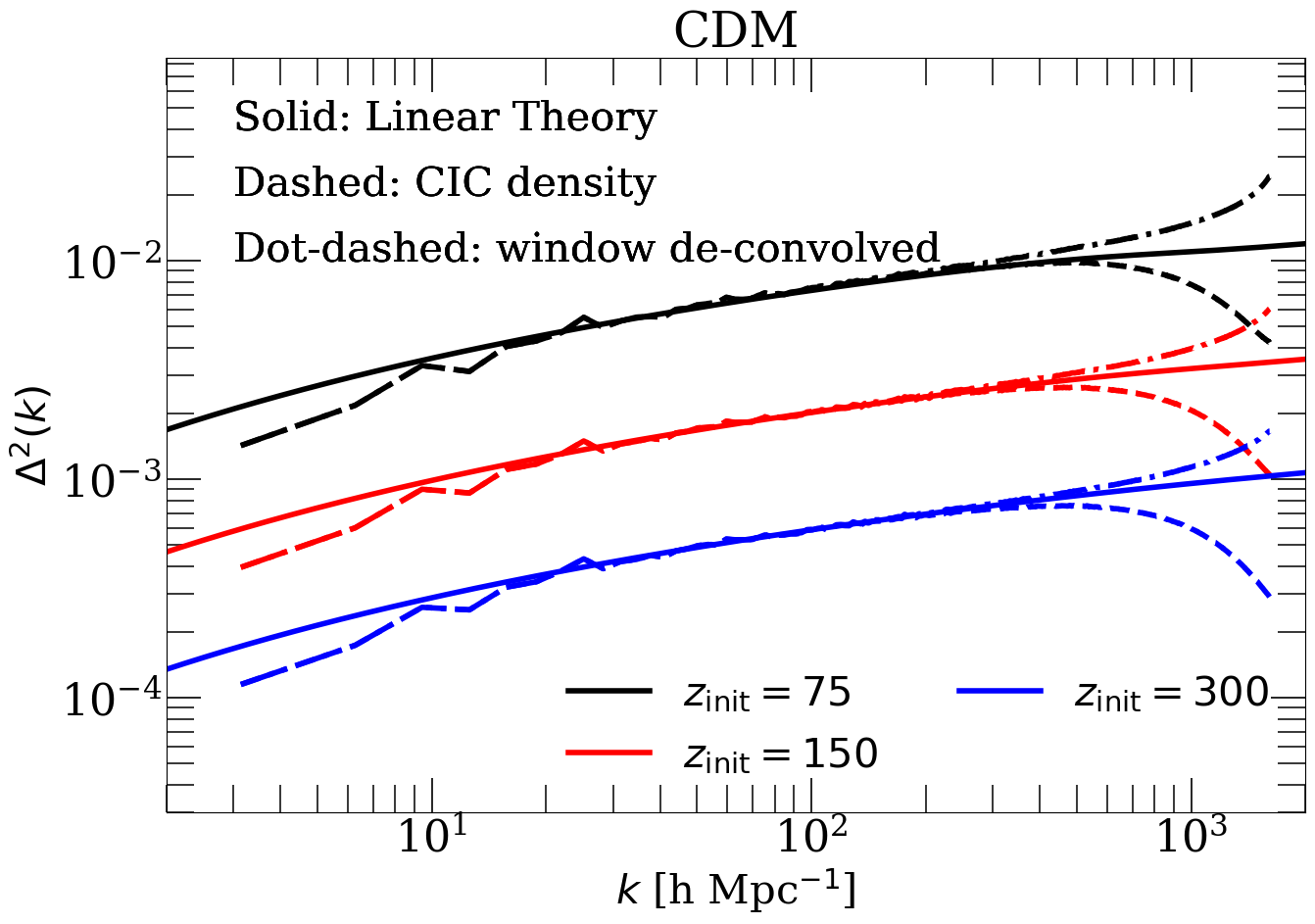}
    \includegraphics[width=0.98\linewidth]{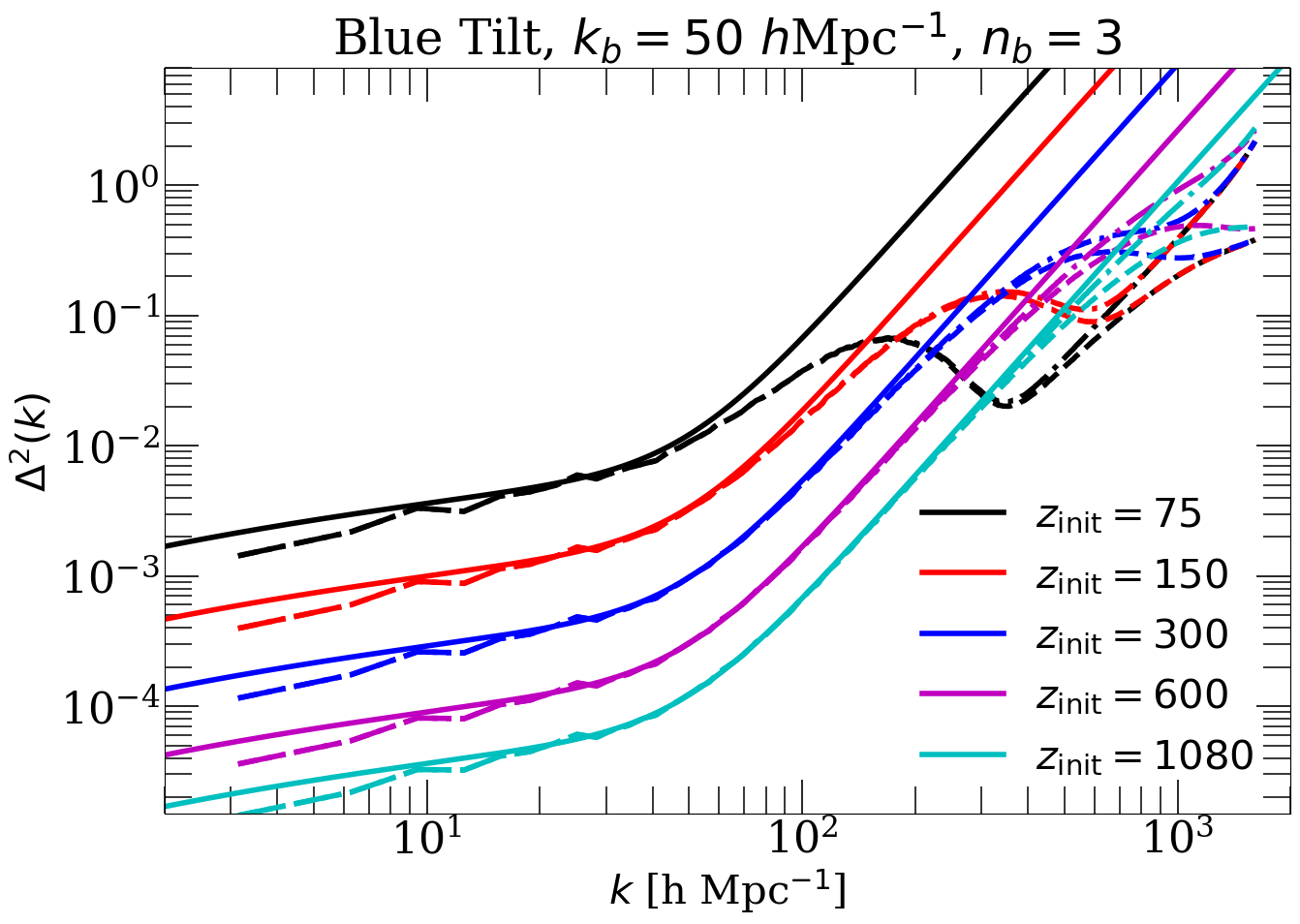}
    \caption{{\bf Top:} Initial matter power spectra for CDM simulations starting at $z_{\rm init} = 300$, $150$, and $75$.  Solid lines denote the linear theory prediction from CAMB, while dashed lines denote the power spectrum of the initial particle distribution, and the dot-dashed lines the same after de-convolution with the cloud-in-cell window function.  {\bf Bottom:} The same for our fiducial Blue Tilt model with $k_b = 50$ $h$ Mpc$^{-1}$ and $n_b = 3$, with curves shown up to $z_{\rm init} = 1080$.  The power spectrum of the particles deviates from that of linear theory at $k > k_b$, with the deviation reaching larger scales for lower $z_{\rm init}$.  The particles and linear theory agree well a factor of $2$ away from the Nyquist only for $z_{\rm init} = 1080$.  } 
    \label{fig:DM_power_ICs}
\end{figure}

In our fiducial Blue Tilt model, the power spectrum rises so quickly at small scales that the highest-$k$ modes resolved in our simulations have already started to go non-linear by $z = 300$.  
In Fig.~\ref{fig:DM_power_ICs}, we show the dimensionless initial dark matter linear power spectrum in CDM (top panel) and for our fiducial Blue Tilt parameters (bottom panel) at $z_{\rm init} = 300$ and at several other initialization redshifts (see legend).  
Solid curves denote the linear matter power spectrum obtained from the CAMB TFs, the dashed lines denote the power spectrum of the DM particles after cloud-in-cell (CIC) smoothing onto a mesh, and dot-dashed curves indicate the effect of de-convolving these by the CIC window function.  
The dashed and dot-dashed curves terminate at the Nyquist wavenumber of the simulation, which for this test case is $k_{\rm nyquist} = \pi / (2 \text{h$^{-1}$ kpc}) \approx 1.6 \times 10^3 \text{h Mpc$^{-1}$}$ (slightly higher than that of our fiducial simulations---see below).

We see in the top panel that, for the CDM case at $z_{\rm init} \geq 75$, fluctuations at all resolved scales are well in the linear regime---that is, $\Delta^2 \ll 1$.  
The power spectrum of the 1LPT particle field also agrees well with theory, diverging significantly only within a factor of $2$ of $k_{\rm nyquist}$.  
In Appendix~\ref{app:zinit}, we show that these values of $z_{\rm init}$ yield converged Ly$\alpha$ forest power spectra at $z = 5$ for CDM, as we might expect. 
However, in the bottom panel, we can see that the same is not true for the Blue Tilt case.  
For $z_{\rm init} = 75$, the power spectrum of the displaced particles diverges from linear theory almost immediately at $k > k_b$, and even $z_{\rm init} = 300$ falls well below linear theory at $k \gtrsim 300 \text{ h Mpc$^{-1}$}$.  
From the cyan curve, we can see that initializing at $z_{\rm init} = 1080$ is required to get good agreement between the power spectrum of our 1LPT initial particle field and linear theory to within a factor of $2$ of $k_{\rm nyquist}$. 
This result suggests that caution should be taken when initializing simulations with strongly blue-tilted initial fluctuations that resolve $k \gtrsim 100$ $h$Mpc$^{-1}$.  

In Appendix~\ref{app:zinit}, we quantify the convergence of the Ly$\alpha$ forest flux power spectrum at $4 < z < 5$ with $z_{\rm init}$ in our Blue Tilt and CDM runs, and summarize our findings briefly here.  
Fortunately, we find that Blue Tilt simulations with $z_{\rm init} = 300$ and $150$ give very similar results for the flux power spectrum despite noticeable differences in the evolution of the dark matter fluctuations at small scales. 
For $z_{\rm init} = 75$, however, we see strongly divergent behavior in the forest power spectrum, suggesting that by this point the errors in small-scale structure formation become large enough to substantially affect the post-reionization IGM.  
We further show in Appendix~\ref{app:zinit} that going to higher $z_{\rm init}$ (up to $1080$) also gives the same results as $z_{\rm init} = 300$, giving us confidence that our fiducial choice of $z_{\rm init}$ gives converged results.  
Appendix~\ref{app:kcut} further demonstrates that this is because a majority of the effect of the small-scale enhancement on the forest flux power comes from scales with $50 < k/[h\text{ Mpc}^{-1}] < 300$, which are captured reasonably well in our initial conditions with $z_{\rm init} = 300$.  

\subsection{\textsc{RadHydro} Simulations}
\label{subsec:radhydro}

We evolve the dark matter and baryons down to $z = 4$ using the \textsc{RadHydro} code of Refs.~\citep{Trac2004,Trac2007}.  
In \textsc{RadHydro}, dark matter is evolved using Lagrangian particles with a Particle-Mesh (PM) gravity scheme, and baryons are treated on a rectangular Eulerian mesh.  
The simulation initially runs with only gravity and hydrodynamics, assuming adiabatic thermal evolution after full de-coupling from the CMB at $z \approx 150$.
At a specified reionization redshift $z_{\rm re}$, we switch on a spatially uniform ionizing background with HI photo-ionization rate $\Gamma_{-12} \equiv \Gamma_{\rm HI}/[10^{-12}\text{ s}^{-1}]$, which impulsively heats the gas to a (roughly) uniform temperature of $\sim 30,000$~K. 
At $z < z_{\rm re}$, the gas responds as if an ionization front (I-front) had raced through it at $z = z_{\rm re}$.  
Note that our approach differs from that of Refs.~\cite{DAloisio2020,Cain2024a,Cain2026} in that we do not model radiative transfer effects; as we see below, this is computationally necessary to achieve the target combination of box size and spatial resolution needed for this work.  
We have found, however, that the effect of including radiative transfer (which captures self-shielding correctly) on the Ly$\alpha$ forest flux power spectrum (our primary target observable) is small compared to those under study here.  
Note that this suggests that our main results are not significantly affected by self-shielded Lyman-limit systems~\citep{Rogers:2017bmq, Ho:2025ajo}.  
We refer the interested reader to Refs.~\cite{DAloisio2020,Cain2026} for more details on the code and simulation setup employed here.  

\renewcommand{\arraystretch}{1.5}
\begin{table*}
    \centering
    \footnotesize
    \begin{tabular}{|c|c|c|c|c|c|c|}
    \hline \hline
       {\bf Group Name} & {\bf Cosmology} & {\bf $L_{\rm box}$ [$h^{-1}$Mpc]} & {\bf $\bm{N_{\rm gas}}^{1/3}$} & $\bm{z_{\rm re}}$ & {\bf Note} & {\bf \#}\\
       \hline \hline
        Fiducial & CDM, Blue Tilt & $5$ & $256$, $512$, $1024$, $2048$ & $5.5$, $7$, $9$, $15$ & & 32\\
        \hline
        Box Size & CDM, Blue Tilt & $2.5$, $10$, $20$ & $256$, $512$, $1024$, $2048$ & $7$ & Excluded $(N_{\rm gas}^{1/3}, L_{\rm box})  = (2048$, $2.5$) & 22\\
        \hline
        Fiducial Cold & CDM, Blue Tilt & $5$ & $256$, $512$, $1024$ & $5.5$, $7$, $9$, $15$ & $T_{\rm reion} = 20000$ K & 24\\
        \hline
        Fiducial Pre-heating & CDM, Blue Tilt & $5$ & $256$, $512$, $1024$ & $5$, $7$, $9$, $15$ & $T_{\rm min} = 10^3$ K at $z < 15$ & 24\\
        \hline
        $z_{\rm init}$ Tests & CDM, Blue Tilt & $2$ & $256$, $1024$ & $7$ & $z_{\rm init} =75,150,300,1080$ & 12\\
        \hline
        Nyx Tests & CDM, Blue Tilt & $2$ & $256$, $1024$ & $7$ & Nyx Code & 8\\
        \hline
        PM-Tests & CDM, Blue Tilt & $2$ & $256$, $1024$ & $7$ & MP-Gadget Code, P3M & 8\\
       \hline \hline 
       {\bf Total} & & & & & & 130\\
       \hline \hline
    \end{tabular}
    \caption{Summary of our suite of IGM simulations used in this work.  Our Fiducial suite varies spatial resolution and $z_{\rm re}$ at a fixed box length of $5$ $h^{-1}$Mpc, and includes our highest spatial resolution of $2.5$ $h^{-1}$kpc.    
    Our suite also includes runs with varying box sizes, a lower post-reionization IGM temperature, and a prescription for extreme pre-heating of the IGM by X-ray sources.  
    Lastly, we have run several sets of numerical tests, which are described in Appendices~\ref{app:zinit}-\ref{app:PM}.  
    See text for further details.  }
    \label{tab:simulation_summary}
\end{table*}

In Table~\ref{tab:simulation_summary}, we summarize the simulations used in this work.  Our ``Fiducial'' suite, the main focus of this study, has a box size of $5$ $h^{-1}$Mpc and varies both the spatial resolution and reionization redshift.  
We vary the former from $\approx 20$ $h^{-1}$kpc ($N_{\rm gas} = 256^3$) to $\approx 2.5$ $h^{-1}$kpc ($N_{\rm gas} = 2048^3$), and we vary $z_{\rm re}$ from $5.5$ to $15$, spanning the redshift range within which the bulk of reionization likely occurred.\footnote{Some patches of the universe may have been re-ionized at $z > 15$ if Pop III stars played a significant role at very early times~\citep{Ahn2021,Tan2025}, although see Ref.~\citep{Wu2021} for limits on such scenarios.}  Our fiducial box size of $5$ $h^{-1}$Mpc is motivated by the finding of Ref.~\cite{Doughty2023} that the Ly$\alpha$ flux power spectrum is converged at the $\sim 10-20\%$ level at this box size (their Fig. 5).  
Note that this choice of box size is required to achieve our target resolution of $2.5$ $h^{-1}$kpc, a factor of $2$ higher than the highest studied by Ref.~\cite{Doughty2023}, and close to that used in Ref.~\cite{Cain2024a}.  
We explore box size convergence in this work using the ``Box Size'' suite, which spans a factor of $8$ in this parameter.  For computational expediency we include runs with $z_{\rm re} = 7$ only for box size tests.  

We have also run two sets of simulations in both cosmologies that vary two important physical parameters in our benchmark suite: the post-reionization temperature of the gas, $T_{\rm reion}$, and the temperature of the pre-ionized IGM.  
The former is set by the speed of ionization fronts~\citep{DAloisio2019,Zeng2021}, and there is some uncertainty as to what these were during reionization~\citep{Wilson2025}.  
We mimic the effect of slower I-fronts (and lower $T_{\rm reion}$) by reducing $\Gamma_{-12}$ by a factor of $10$, which results in $T_{\rm reion} \approx 20,000$K.  
We refer to this as our ``Fiducial-Cold'' suite.  
We also include simulations where we impose a temperature floor of $10^3$ K at $z > 15$ in the neutral IGM to crudely mimic\footnote{We note that Ref.~\cite{Davies2023} implemented a more self-consistent, time-dependent X-ray heating curve and found little qualitative difference with the results of Ref.~\cite{DAloisio2020}.  } the effects of extreme X-ray pre-heating (following the procedure of Ref.~\cite{DAloisio2020}).  
This set of runs roughly brackets the effect of ``pre-smoothing'' by X-ray sources on the Ly$\alpha$ forest~\citep{Furlanetto2006,Fialkov2014c,Montero-Camacho2024}.  
Due to computational limitations, we were unable to include our highest resolution of $2.5$ $h^{-1}$kpc for these runs, although we do include all $4$ values of $z_{\rm re}$ up to $5$ $h^{-1}$kpc for the fiducial box size.

Finally, we have run a number of tests to quantify the effects of several numerical choices that may affect our results.  
These are enumerated by the remaining rows.  
We consider different $z_{\rm init}$ in Appendix~\ref{app:zinit}, study the range of $k$ scales responsible for driving differences between our CDM and Blue Tilt cosmologies in Appendix~\ref{app:kcut}, benchmark our \textsc{RadHydro} simulations against the \textsc{Nyx} code~\citep{Almgren2013} in Appendix~\ref{app:Nyx} to quantify uncertainty arising from our hydrodynamical algorithm, and against the MP-Gadget code~\citep{Feng2018} in Appendix~\ref{app:PM} to bracket the effect of our use of particle-mesh gravity and an Eulerian mesh for the gas.  
The latter test also includes a comparison to the P3M\footnote{Particle-particle-particle-mesh.  } N-body code used in Ref.~\cite{Trac2015}.  
In short, these tests demonstrate that our main qualitative conclusions presented in the next section are robust to uncertainties arising from these numerical choices.  
We refer the reader to Appendices~\ref{app:zinit}-\ref{app:PM} for more details.

\section{Results}
\label{sec:results}

\subsection{Small-scale hydrodynamical effects}
\label{subsec:small_scale}

\begin{figure*}
    \centering
    \includegraphics[width=\linewidth]{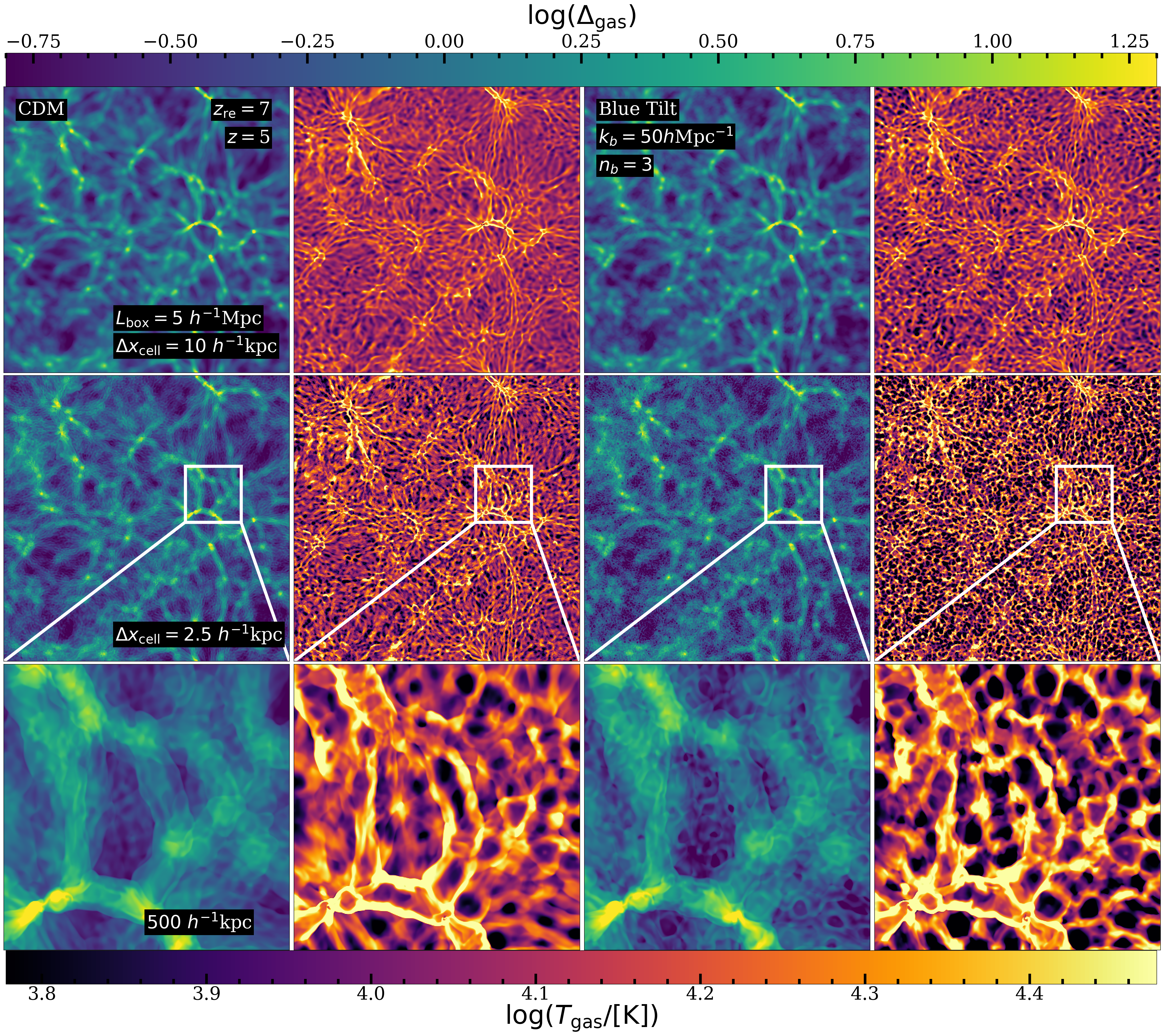}
    \caption{Visualization of the small-scale dynamical response of IGM gas to reionization in fiducial CDM and Blue Tilt models, and its effect on the IGM density and thermal structure.  The layout of the figure is the same as that of Figure 1 of Ref.~\cite{Cain2024a}, except that the left and right sets of panels compare CDM and Blue Tilt models at $z = 5$ rather than different redshifts.  The box length is also a factor of $2.5$ larger ($5$ vs. $2$ $h^{-1}$Mpc) and the top and middle panels compare spatial resolutions of $10$ $h^{-1}$kpc and $2.5$ $h^{-1}$kpc.  The low-resolution runs are visually very similar in their density fields and show only modest differences in thermal structure.  This owes to the fact that the small-scale response of the IGM is poorly resolved and that the Blue Tilt cosmology only adds a modest amount of extra power at well-resolved scales.  There is a marked difference, however, between the high-resolution runs.  The already-strong small-scale temperature fluctuations seen in the CDM case are stronger yet and fill the volume more completely in the Blue Tilt case.  Temperatures reach larger extremes, and the density field is noticeably ``pock-marked'' with the remnants of ``exploded'' minihalos in the zoom-in on the right.  }
    \label{fig:visualization}
\end{figure*}

We begin by studying the effects of enhanced small-scale dark matter power on the dynamics of the post-reionization IGM.  
In Figure~\ref{fig:visualization}, we show slices through the density ($\Delta$) and temperature ($T$) fields in our fiducial CDM (left) and Blue Tilt (right) runs with $z_{\rm re} = 7$ at $z = 5$.  
The figure layout - with low-resolution on top, high-resolution in the middle, and zoom-ins of the latter on bottom - is the same as that of Figure 1 of Ref.~\cite{Cain2024a}.  
We also show the temperature in log color-scale rather than linear, since this shows more clearly the magnitude of small-scale $T$ fluctuations.  
The slices are one gas cell thick - $10$ $h^{-1}$ kpc in the top and $2.5$ $h^{-1}$kpc in the middle and bottom rows.

We first see that the differences in the $\Delta$ and $T$ fields between CDM and Blue Tilt models in the top row are quite modest.  
This is to be expected for two reasons: (1) the effects of small-scale hydrodynamic response of IGM gas on density and temperature are poorly resolved for cell sizes of $10$ $h^{-1}$kpc (see Ref.~\cite{Cain2024a}) and (2) the cutoff wavenumber corresponds to a spatial scale of $2 \pi /k_b \approx 125$ $h^{-1}$kpc, 
such that the smallest well-resolved scales receive only a modest boost in power for our fiducial Blue Tilt cosmology.  
By $z = 5$, these small differences have already been largely smoothed away by relaxation, leaving almost identical density fields and only modest differences in the thermal structure of the gas.  

\begin{figure*}
    \centering
    \includegraphics[width=0.95\linewidth]{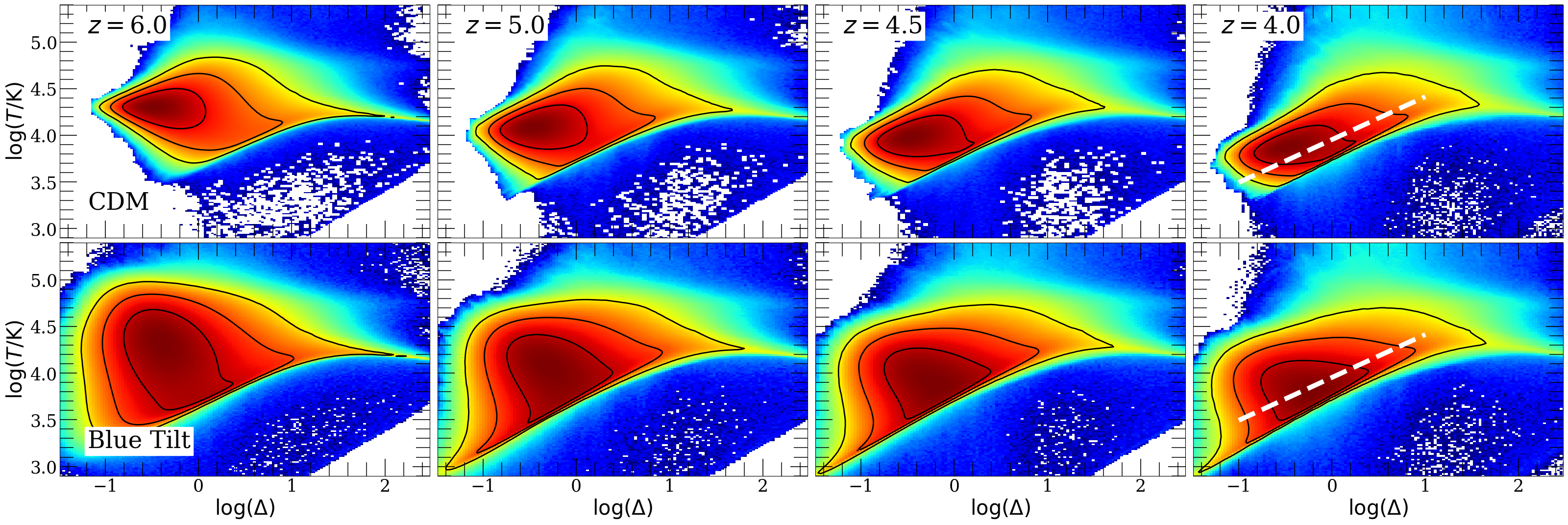}
    \caption{Temperature-density relation in our fiducial CDM (top) and Blue Tilt (bottom) runs with $z_{\rm re} = 7$ and $2.5$ $h^{-1}$kpc spatial resolution.  From left to right, the panels show $z = 6$, $5$, $4.5$, and $4$.  The 2D PDFs are shown in log color scale with solid lines denoting $1$, $2$, and $3\sigma$ contours, mirroring Figure 2 of Ref.~\cite{Cain2024a}.  The white line in the $z = 4$ panel indicates the temperature-density slope analytically predicted by Ref.~\cite{McQuinn2016}.  The scatter in the TDR is much higher in the Blue Tilt model than in CDM at all redshifts, especially at densities below the cosmic mean which are most relevant for setting forest transmission at $z = 4-5$.  The scatter remains elevated by several tenths of a dex out to $z = 4$, nearly a Gyr after reionization.  }
    \label{fig:TDR}
\end{figure*}

The middle row shows the same snapshots in our highest-resolution runs with $2.5$ $h^{-1}$kpc cells.  
In both cases, a ``ringing'' effect appears in the density field, as pointed out by Refs.~\cite{DAloisio2020,Puchwein2023,Davies2023,Irsic2026}.  
Small-scale temperature fluctuations are enhanced significantly in both cosmologies, but the effects are much more dramatic in the Blue Tilt run.  
The density field in this case also shows an effect not evident in the CDM run - the gas is noticeably ``pock-marked'' by distinct ``rings'' of gas surrounding the remnants of small mini-halos that exploded when heated by reionization.  
These locations are seen as tightly-packed, volume-filling cold spots in the temperature field, with temperatures of only a few thousand K. 
As discussed in Ref.~\cite{Cain2024a}, these cold spots arise due to rapid adiabatic cooling as the over-densities expand after being heated by I-fronts.  
The characteristic spatial scale of these strong density and temperature fluctuations is a few $10$s of $h^{-1}$kpc - roughly the sound crossing time of the gas since reionization occurred $\approx 300$ Myr earlier.  
These results show that the effect of relaxation on small-scale IGM gas dynamics is larger in enhanced-power scenarios than in CDM.  
They also suggest that this physics is far from converged even at our highest resolution, especially in the latter\footnote{Note our simulations (and statements about convergence) only include primordial gas physics in the diffuse IGM, not star formation and metal pollution.  If these effects are present in halos near the atomic cooling limit, and significantly affect the Ly$\alpha$ forest at these redshifts, convergence requirements to capture these effects may be even more stringent.  Consideration of these possible effects is beyond the scope of this work.  }.

In Figure~\ref{fig:TDR}, we compare the temperature-density relation (TDR) in the highest-resolution fiducial CDM and Blue Tilt runs at $z = 6$, $5$, $4.5$, and $4$.  
The plot format and color scheme are the same as that of Figure 2 of Ref.~\cite{Cain2024a}, except that we have reversed the direction of increasing redshift, such that cosmic time increases left to right.  
The CDM case displays similar evolution to that shown in the 2nd row of Figure 2 of Ref.~\cite{Cain2024a}.  
The main difference is that the TDR at low redshifts extends to wider extremes in $T$, which can be attributed to the larger box size used here~\citep{Doughty2023}.  
As in Ref.~\cite{Cain2024a}, the white-dashed line in the right-most panel shows the TDR at $z = 4$ analytically predicted by Ref.~\cite{McQuinn2016}, which agrees with the trend line of the TDR but misses its scatter.  

The Blue Tilt case shows a substantial enhancement in scatter over the CDM case.  
At $z = 6$, there is over an order of magnitude in scatter (within the $3\sigma$ range denoted by the outermost black line) and no discernible correlation between $T$ and $\Delta$.  
The scatter is particularly extended at densities below the cosmic mean, which are most relevant for setting the Ly$\alpha$ forest transmission at these high redshifts.  
Indeed, the gas reaches lower densities too, with a non-negligible fraction of the gas at $\Delta < 0.1$.  
By $z = 5$, gas at the cold end of the TDR has formed a density-dependent temperature floor that scales roughly as $\propto \Delta^{3/5}$, but the scatter to higher temperatures remains much larger than in the CDM case.  
Even at $z = 4$, nearly a Gyr after reionization, the scatter in the TDR is still several tenths of a dex larger in the Blue Tilt case than in CDM.  

This brief exploration highlights two key findings of this work: (1) that small-scale hydrodynamical effects in the IGM are substantially enhanced in models with a Blue Tilt DM power spectrum and (2) that spatial resolution convergence of this physics is worse than in the CDM case.  
The remainder of this work will focus on quantifying the corresponding effect on the Ly$\alpha$ forest flux power spectrum and how these effects interplay with the timing of reionization.  

\subsection{Effect on the 1D flux power spectrum}
\label{subsec:1Dflux}

\subsubsection{Example sightlines \& Ly$\alpha$ transmission spectra}
\label{subsubsec:example_forest}

\begin{figure*}
    \centering
    \includegraphics[width=\linewidth]{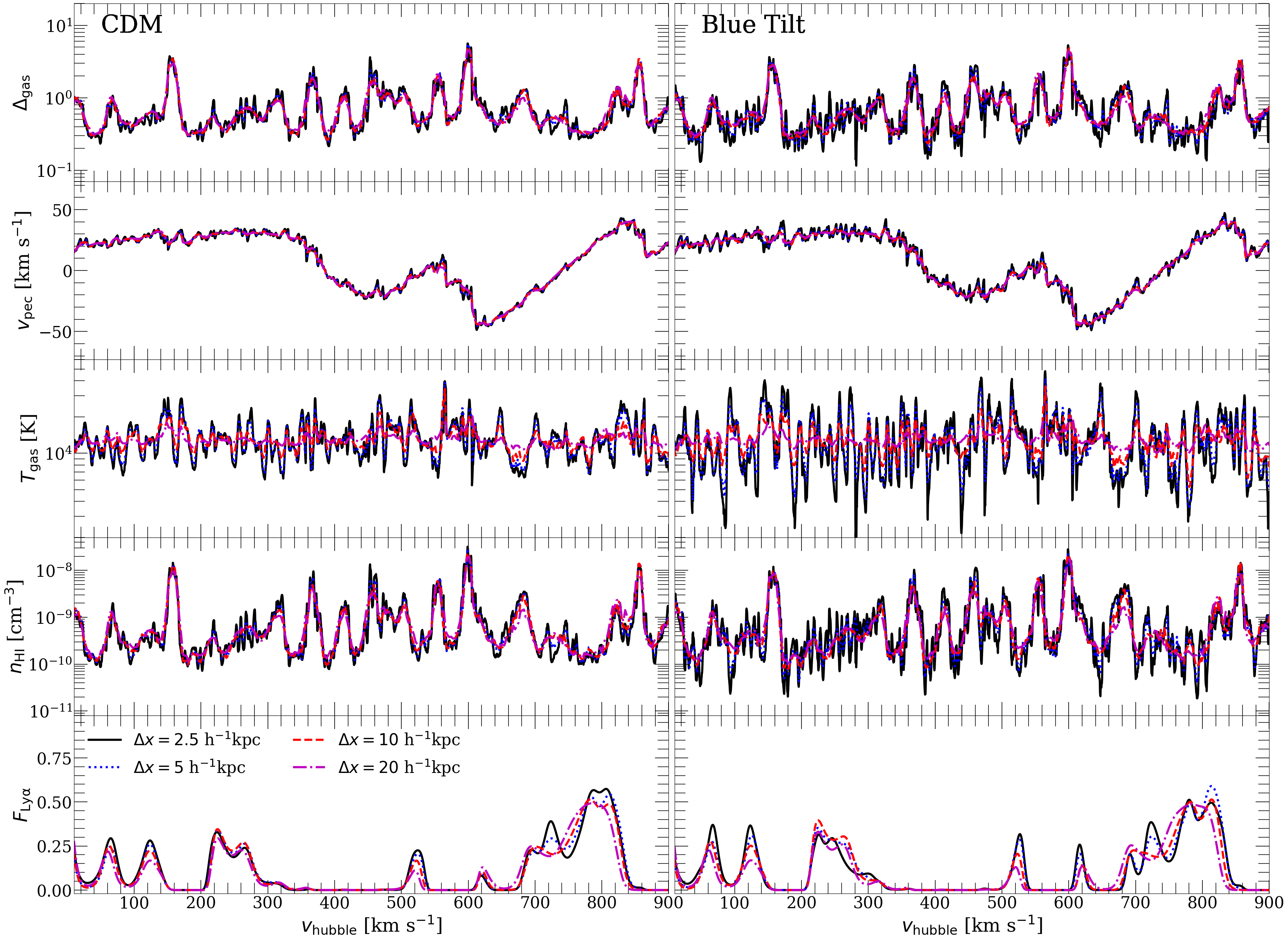}
    \caption{Examples of sightlines through the simulation volume used to compute Ly$\alpha$ forest transmission spectra in the CDM (left) and Blue Tilt (right) cosmologies.  From top to bottom, the rows show the gas density $\Delta_{\rm gas}$, peculiar velocity along the line of sight $v_{\rm pec}$, gas temperature $T_{\rm gas}$, HI number density $n_{\rm HI}$, and Ly$\alpha$ forest transmission $F_{\rm Ly\alpha}$.  Different curves show different spatial resolutions ranging from $20$ $h^{-1}$kpc to $2.5$ $h^{-1}$kpc (see legend) for our simulation with $L_{\rm box} = 5$ $h^{-1}$Mpc and $z_{\rm re} = 7$ at $z = 5$.  }
    \label{fig:sightline_examples}
\end{figure*}

We illustrate in Figure~\ref{fig:sightline_examples} how spatial resolution affects the Ly$\alpha$ transmission properties of the gas in the CDM and Blue Tilt cosmologies.  
The top row shows the gas density in units of the mean, $\Delta_{\rm gas}$, along a random line of sight (LOS) through the Fiducial simulation with $z_{\rm re} = 7$ at $z = 5$, with CDM on the left and Blue Tilt on the right.  
The x-axis is the Hubble flow velocity along the LOS.  
The magenta, red, blue, and black lines show resolutions of $\Delta x = 20$, $10$, $5$, and $2.5$ $h^{-1}$kpc, respectively.  
The 2nd through 5th rows show the gas peculiar velocity $v_{\rm pec}$, temperature $T_{\rm gas}$, HI number density $n_{\rm HI}$, and Ly$\alpha$ transmission $F_{\rm Ly\alpha}$, respectively.

In CDM, differences in $\Delta_{\rm gas}$ and $v_{\rm pec}$ are modest, reflecting the relative similarity of the low- and high-resolution density fields in Figure~\ref{fig:visualization}.  
There is a marked difference in $T_{\rm gas}$, however.  
In the $\Delta x = 20$ $h^{-1}$kpc case, temperature fluctuations are modest and mostly follow the density ones, but as resolution increases, $T$ fluctuations amplify and no longer trace $\Delta$ fluctuations, as we have already seen.  
This results in somewhat stronger fluctuations in $n_{\rm HI}$, which is set in part by the temperature-dependent recombination coefficient.  
These effects translate to modest differences in $F_{\rm Ly\alpha}$, which displays slightly higher transmission spikes and, in the case of the strong transmission feature on the right, noticeably more structure.  

These effects are amplified in the Blue Tilt case.  The gas density now differs considerably between resolutions, with stronger fluctuations at higher resolution reflecting the aftermath of more violent relaxation.  
The increase in $T$ fluctuations is even more drastic.  
The combined effect of these amplified fluctuations drives more significant differences in both $n_{\rm HI}$ and $F_{\rm Ly\alpha}$.  
We see that transmission spikes tend to reach higher amplitudes in the highest-resolution Blue Tilt run than in the CDM case, driven by a combination of deeper gas under-densities and higher $T$ in gas closer to or below the mean density.  
One interesting finding is that additional fluctuations in $v_{\rm pec}$ driven by hydrodynamical effects remain small compared to the larger-scale gas flows they inhabit, which are driven by large-scale structure formation.  
This suggests that the effect of small-scale $v_{\rm pec}$ fluctuations on $F_{\rm Ly\alpha}$ is likely smaller than that of temperature and perhaps density.  

We see from these comparisons that the hydrodynamical effects described in the previous section have a considerable effect on the Ly$\alpha$ forest transmission at tens to hundreds of km/s scales.  
In what follows, we will study how these effects change the 1D power spectrum of the forest transmission.  

\subsubsection{Convergence of the forest flux power}

To calculate the flux power spectrum $P_{\rm F}(k)$, we first define the 1D flux over-density, given by 
\begin{equation}
    \delta_{\rm F}(\vec{x}) \equiv \frac{F(\vec{x})}{\overline{F}}-1
    \label{eq:deltaF}
\end{equation}
where $F(\vec{x})$ is the Ly$\alpha$ transmission at position $\vec{x}$ along some LOS, and $\overline{F}$ is the mean transmission averaged over many sightlines.  
When computing the power spectrum for individual simulations, we re-scale the Ly$\alpha$ opacities by a constant factor to reproduce the measured\footnote{Specifically, Ref.~\cite{Boera2019} measured $\overline{F} = 0.1845$, $0.2441$, $0.3605$ at $z = 5$, $4.6$, and $4.2$.  We re-scale our optical depths to match these respective values in our $z = 5$, $4.5$, and $4$ simulation snapshots.  Note that the small offset in redshift of the $z = 4.5$ and $4$ snapshots has a minimal effect on our findings.  } $\overline{F}(z)$ from Ref.~\cite{Boera2019}.  
The power spectrum is then given by
\begin{equation}
    P_{\rm F}(k) \equiv \langle \tilde{\delta}_{\rm F} \tilde{\delta}_{\rm F} \rangle
\end{equation}
where the tilde represents a Fourier transform and the average is taken within fixed $k$ bins.  
We compute $F(\vec{x})$ in each simulation for $1000$ random sightlines, each traveling a path length\footnote{Note that our sightlines must wrap around the box many times to sample a path length this long.  
To prevent repeated structures along the LOS from biasing the power spectrum, we require sightlines to be at an angle of at least a few degrees with respect to all three box axes, so that the structures seen on each repeated pass through the box are different. } of $\approx 7500$ km/s, for a total path length of $7.5 \times 10^6$ km/s, which is sufficient for a converged power spectrum.  
Our mock spectra have $\approx 1$ km/s resolution, sufficient to capture the power spectrum accurately at the smallest relevant scales.  

\begin{figure*}
    \centering
    \includegraphics[width=0.98\linewidth]{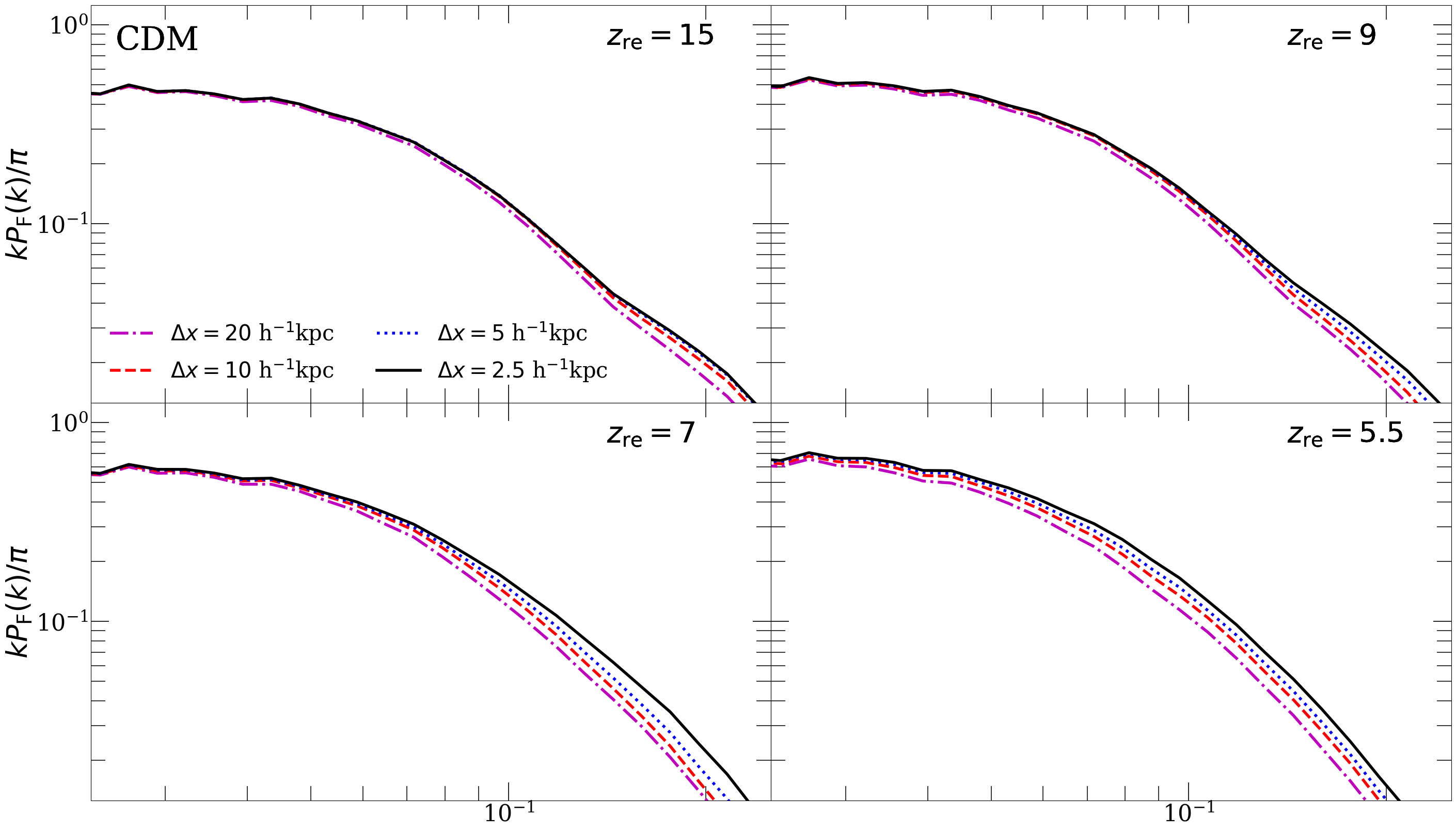}
    \includegraphics[width=0.98\linewidth]{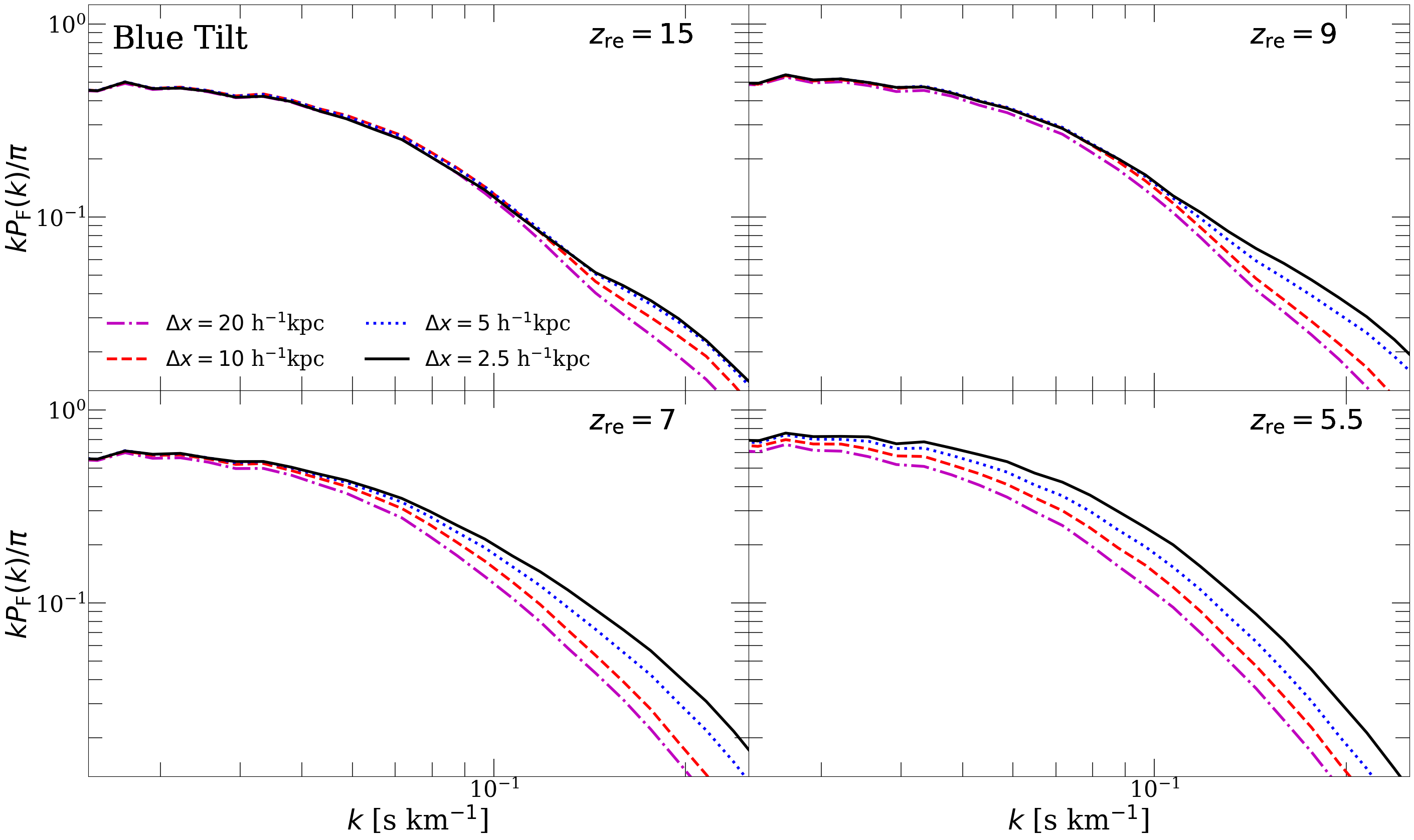}
    \caption{Summary of Ly$\alpha$ forest flux power spectra in our Fiducial simulation suite at $z = 5$.  The top and bottom halves of the plot show results for CDM and Blue Tilt models, respectively, while individual panels compare resolutions at fixed $z_{\rm re}$ (top right of each panel).  The black solid curve indicates our highest-resolution runs.  See text for details.  }
    \label{fig:resolution_convergence}
\end{figure*}

In Figure~\ref{fig:resolution_convergence}, we show $P_{\rm F}(k)$ for our entire Fiducial suite, with CDM results in the top half  of the plot and Blue Tilt results in the bottom half.  
In each half of the plot, each panel compares all four resolutions we simulated for a different $z_{\rm re}$ value, indicated in the top right of the panel.  
Comparing just the CDM cases in the top half, we immediately see that both the shape and degree of convergence of $P_{\rm F}(k)$ are sensitive to $z_{\rm re}$.  
At the smallest $k$ our box can accommodate\footnote{Note that $P_{\rm F}(k)$ near the box scale is probably too low in our simulations, since we do not include the effect of patchy reionization, which begins to become important at scales above a few $h^{-1}$Mpc~\citep{Puchwein2023}.  }, the flux power spectra are well-converged in all cases and there is only a modest dependence of amplitude on $z_{\rm re}$.  
However, at higher $k$, the shape of $P_{\rm F}(k)$ and its resolution convergence are all sensitive to $z_{\rm re}$.  
Convergence is best for the $z_{\rm re} = 15$ case, which displays a small bump at $k > 0.1$ s km$^{-1}$ that grows larger with increasing resolution.  
In this case, $P_{\rm F}$ appears fully converged at all scales at $\Delta x = 5$ $h^{-1}$kpc resolution, in line with the findings of Ref.~\cite{Doughty2023}.  

However, as $z_{\rm re}$ decreases (that is, reionization becomes more recent), several things happen.  
First, the bump smooths, becoming completely indistinct by $z_{\rm re} = 7$.  
Second, small-scale power decreases, since the gas is hotter at $z = 5$ and thus subject to stronger thermal broadening.  
Finally, resolution convergence gets worse, and starts affecting progressively smaller $k$ values.  
In the $z_{\rm re} = 7$ and $5.5$ cases, it is clear that $P_{\rm F}(k)$ is not fully converged at $\Delta x = 5$ $h^{-1}$kpc - indeed, it is unclear whether it even is at $\Delta x = 2.5$ $h^{-1}$kpc.  
This immediately shows that resolution convergence, including its dependence on $k$, is sensitive to dynamical relaxation, even in our benchmark CDM model.  

In the bottom half of the plot, we see that these trends are accentuated in the Blue Tilt scenario.  
As in CDM, the differences between resolutions in the $z_{\rm re} = 15$ case are modest (though larger), and the $\Delta x = 5$ $h^{-1}$kpc case seems well-converged.  
However, this is no longer true when reionization is more recent, and the lack of convergence that emerges is larger than in CDM.  
The trend at high $k$ of steadily decreasing power is also partially reversed for the highest-resolution runs, with the highest-$k$ power in the $z_{\rm re} = 9$ and $7$ cases being larger than that of $z_{\rm re} = 15$ and $5.5$.  
This suggests that the effects of relaxation on temperature fluctuations are so large in this cosmology that they out-weigh the effects of thermal broadening at higher gas temperatures.  

\begin{figure*}
    \centering
    \includegraphics[width=0.98\linewidth]{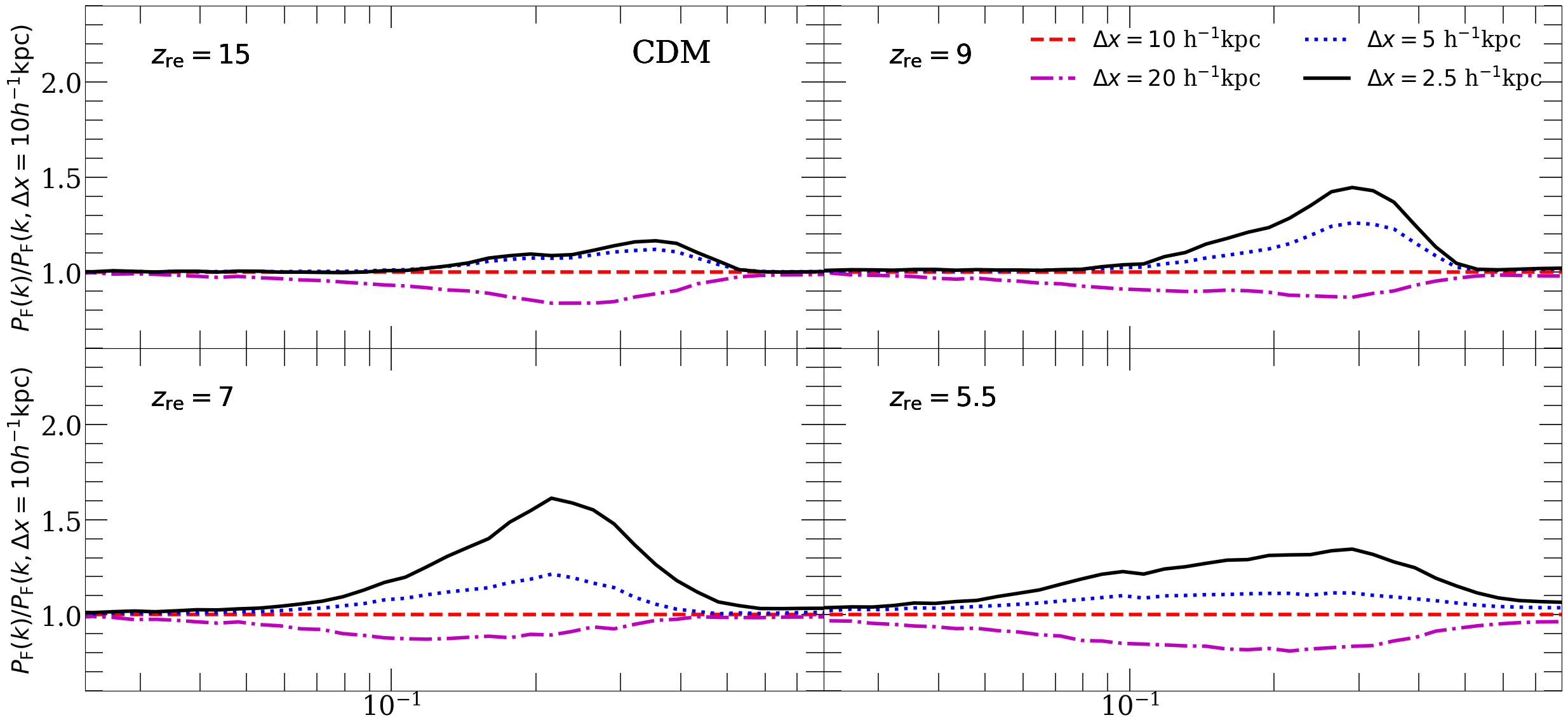}
    \includegraphics[width=0.98\linewidth]{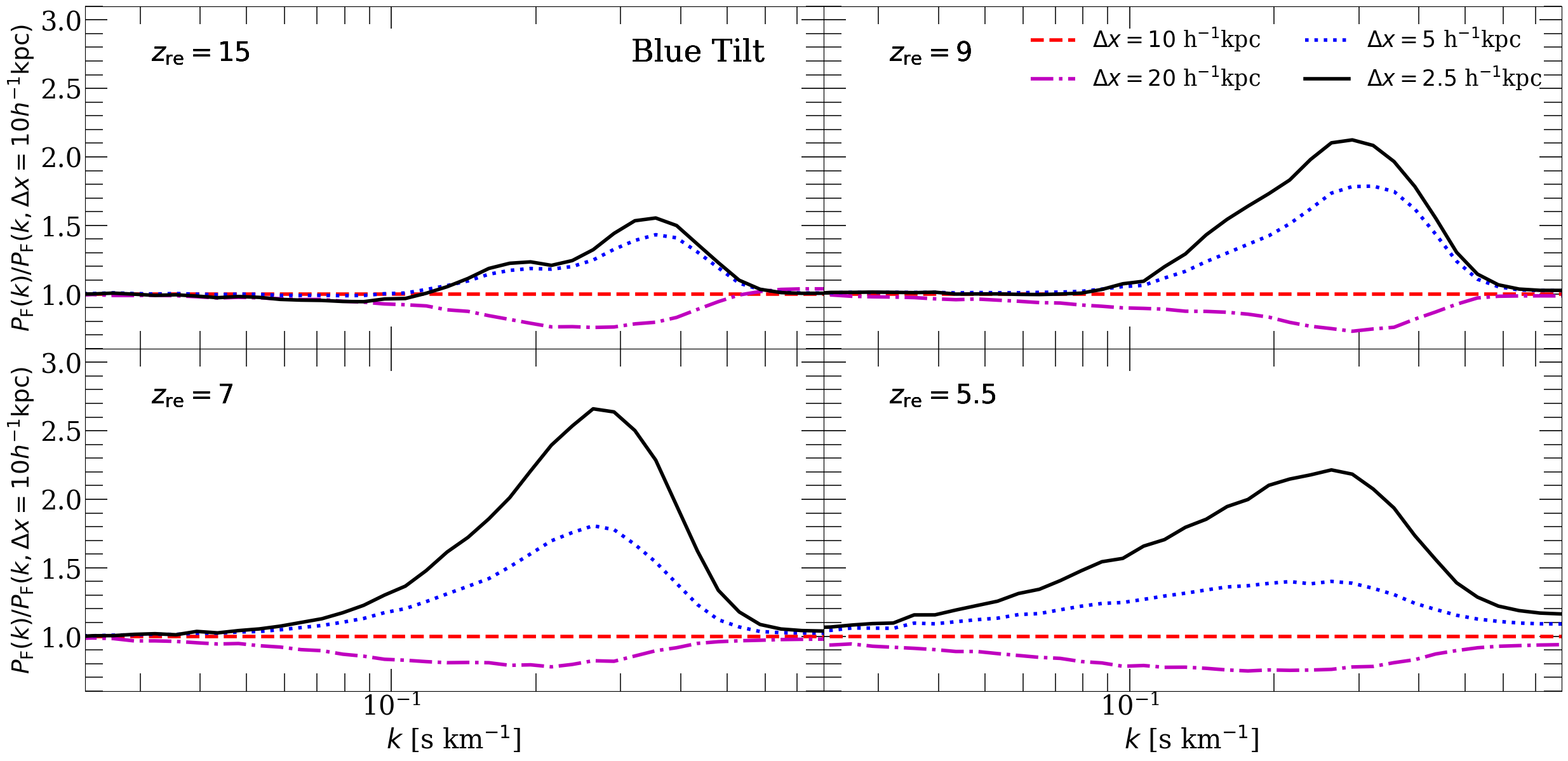}
    \caption{Fractional differences in $P_{\rm F}(k)$ in our fiducial suite relative to runs with $10$ $h^{-1}$kpc resolution at $z = 5$.  The top (bottom) half of the plot shows results for CDM (Blue Tilt), and panels show different $z_{\rm re}$ as in the previous figure.  The CDM case appears reasonably well-converged for $z_{\rm re} = 15$ at $\Delta x = 5$ $h^{-1}$kpc, but convergence becomes worse when reionization was more recent.  Differences at $k < 0.1$ s km$^{-1}$ become larger with decreasing $z_{\rm re}$, reaching the $20\%$ level for $z_{\rm re} = 5.5$.  Maximum fractional differences are largest for $z_{\rm re} = 9$ and $7$ cases, reaching above a factor of $2$ at $k \approx 0.2-0.3$ s km$^{-1}$ for those cases.  }
    \label{fig:resolution_convergence_ratios}
\end{figure*} 

In Figure~\ref{fig:resolution_convergence_ratios}, we show all the same curves in Figure~\ref{fig:resolution_convergence}, but divided through by the $\Delta x = 10$ $h^{-1}$kpc (red-dashed) curve in each panel, so as to precisely quantify resolution convergence.  
As in that plot, we see that $P_{\rm F}$ is well-converged at all scales for the $\Delta x = 5$ $h^{-1}$kpc runs for $z_{\rm re} = 15$ only.  
In CDM, the peak ratio between $P_{\rm F}$ for $\Delta x = 2.5$ and $10$ $h^{-1}$kpc resolutions (which occurs at $k \approx 0.2-0.3$ s km$^{-1}$ depending on $z_{\rm re}$) is $\approx 1.15$, $1.6$, and $1.35$ for $z_{\rm re} = 9$, $7$, and $5.5$, respectively.  
At $k = 0.1$ s km$^{-1}$, differences are at the few-percent level for $z_{\rm re} = 15$ and $9$, and $\approx 20\%$ for $z_{\rm re} = 7$ and $5.5$.  
These differences are significant given that the uncertainty on the flux power spectrum measurements of Ref.~\cite{Boera2019} is $10\%$-level up to $k \approx 0.2$ s km$^{-1}$.  

These differences grow significantly in the Blue Tilt cosmology.  
The peak ratios mentioned above between $\Delta x = 2.5$ and  $\Delta x = 10$ $h^{-1}$kpc become $\approx 1.6$, $2.2$, $2.6$, and $2.3$.  
At $k = 0.1$ s km$^{-1}$, convergence is similar for $z_{\rm re} = 15$ and $9$, but the $z_{\rm re} = 7$ and $5.5$ cases display $\approx 30\%$ and $60\%$ differences, respectively.   
At $k \approx 0.3$ s km$^{-1}$, the deviation is largest for the $z_{\rm re} = 7$ case, and is nearly a factor of $3$ between $10$ and $2.5$ $h^{-1}$kpc resolutions\footnote{The high-$k$ power enhancement likely peaks for $z_{\rm re} = 7$ because it takes some time for small-scale temperature fluctuations to build up after I-fronts sweep through a region.  Thus, for $z_{\rm re} = 5.5$ at $z = 5$ (a difference of only $\approx 100$ Myr), the amplitude of temperature fluctuations has not yet peaked.  }.  
Factor of $1.5-2$-level differences in forest flux power at these $k$ are exceptionally large in the context of efforts to constrain IGM and cosmological parameters at these redshifts.  
We can also see that for $z_{\rm re} = 7$ and $5.5$, there is no clear indication that $P_{\rm F}(k)$ is starting to converge at our two highest resolutions, suggesting that even higher resolution may be required to obtain satisfactory convergence.  

Despite the fact that extra structure in the high-resolution runs enters at $< 20$ $h^{-1}$kpc in our convergence runs, $P_{\rm F}(k)$ is affected at scales well below $0.1$ s km$^{-1}$ in recently-ionized gas ($z_{\rm re} = 5.5$ and $7$), which correspond to much larger physical scales ($\gtrsim$ $0.5$ $h^{-1}$Mpc).  There are at least two possible reasons for this.  First, the impact of hydrodynamic relaxation on temperature and density fluctuations is likely modulated by the largest density modes in the box, such that fluctuations are strongest near the most over-dense filaments and halos.  This could transfer power to scales somewhat larger than the ones responsible for driving the relaxation itself.  Another is the well-known effect of mode-missing in the 1D power spectrum\footnote{Because each sightline integrates over the two transverse directions, $P_{\rm F}(k_\parallel) = (2\pi)^{-1}\int_{k_\parallel}^{\infty} P^{\rm 3D}_{\rm F}(k)\,k\,dk$, such that every $k_\parallel$ receives contributions from all 3D modes with $|k| \geq k_\parallel$, including those near our resolution limit.
The non-linear transformation $F = e^{-\tau}$ and thermal broadening mix scales further, so that poorly-resolved small-scale structure in 3D can appear in $P_{\rm F}(k)$ at much smaller $k$.  }, which shifts power from smaller scales to larger ones in $P_{\rm F}(k)$.  If the second effect contributes significantly to the low-$k$ enhancement, then statistics that are more local in configuration space, such as the wavelet scattering transform~\cite{Tohfa2024} or the dark pixel and dark gap statistics~\cite{McGreer2015, Zhu2021}, may be better converged.

Our findings indicate that (1) neither CDM nor our fiducial Blue Tilt cosmology shows converged $P_{\rm F}(k)$ even at the highest resolutions we simulate, and (2) convergence is up to several times worse in the Blue Tilt scenario.  
We also found that convergence is strongly sensitive to the reionization redshift, especially in the case of the Blue Tilt cosmology.    
This suggests that $P_{\rm F}(k)$ at $z = 4-5$ contains information about both small-scale dark matter physics and the reionization history that requires very high-resolution simulations to fully capture.

\subsubsection{Box size convergence}
\label{subsubsec:box_size}

\begin{figure*}
    \centering
    \includegraphics[width=0.95\linewidth]{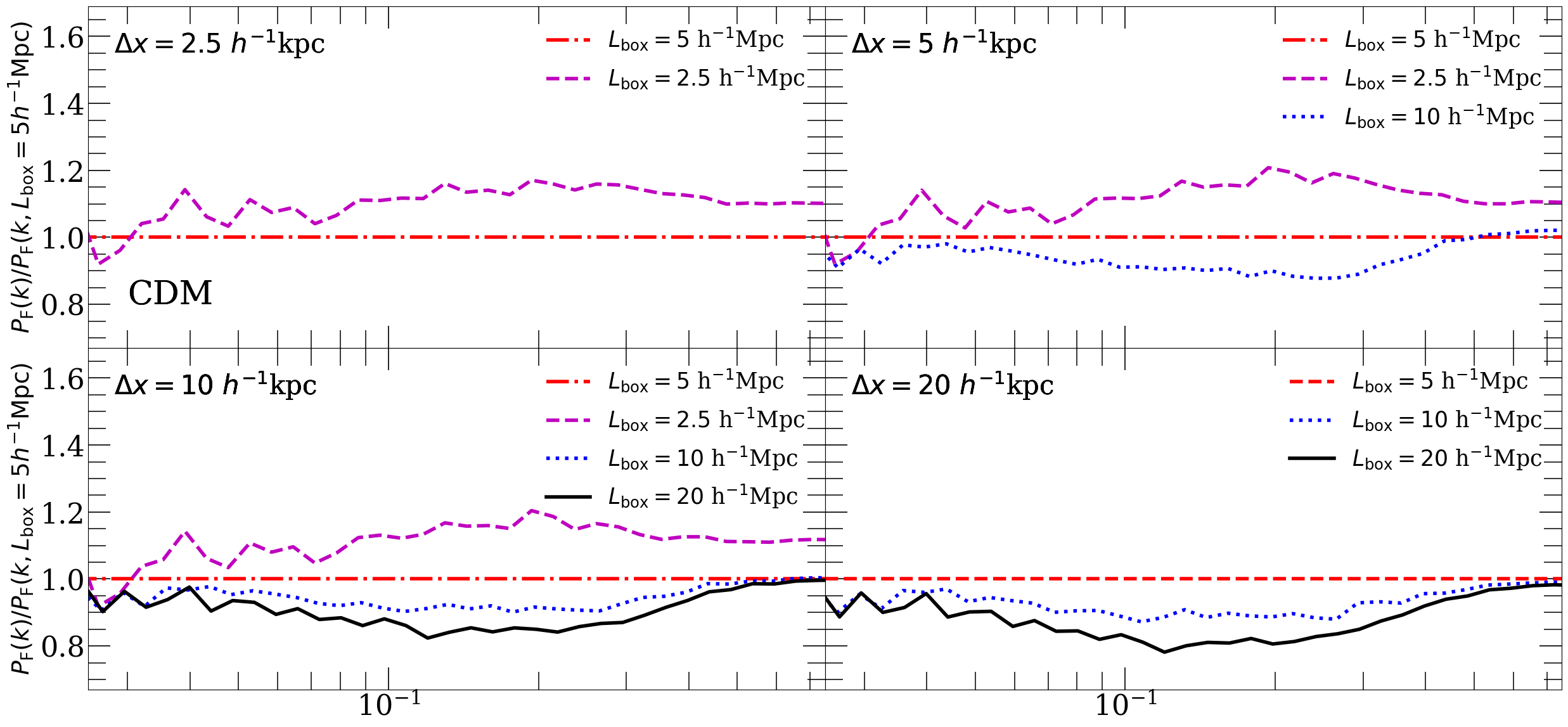}
    \includegraphics[width=0.95\linewidth]{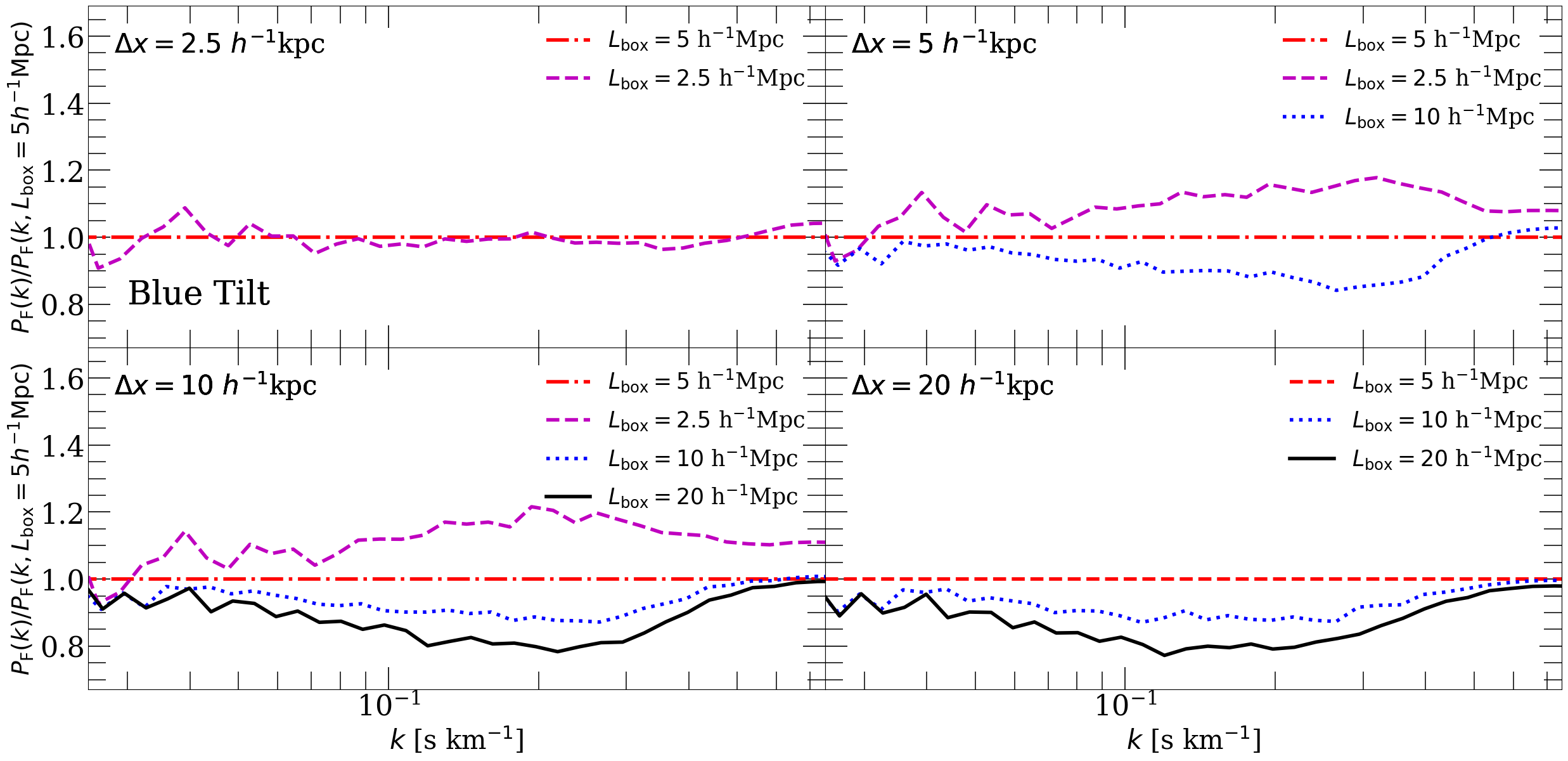}
    \caption{Convergence of $P_{\rm F}(k)$ with simulation box size.  The layout is similar to Figure~\ref{fig:resolution_convergence}, except that each panel shows the ratios of different box sizes with the $5$ $h^{-1}$Mpc case for different resolutions.  We see $10-20\%$ deviations between $5$\ and $10$ $h^{-1}$Mpc box sizes and $5-10\%$ differences between $10$ and $20$ $h^{-1}$Mpc.  Fortunately, box size convergence is roughly independent of small-scale DM physics, even at our highest resolutions when the differences at small scales are largest.  }
    \label{fig:box_size_convergence}
\end{figure*}

As discussed in \S\ref{subsec:radhydro}, achieving our target spatial resolution of $\Delta x = 2.5$ $h^{-1}$kpc limits our fiducial box size to $5$ $h^{-1}$Mpc, smaller than the minimum box size $10$ $h^{-1}$Mpc that Ref.~\cite{Doughty2023} found was required to achieve converged $P_{\rm F}(k)$.  
It is therefore important that we explore the robustness of our findings to box size.  
To this end, Figure~\ref{fig:box_size_convergence} shows the effect of different box sizes at fixed resolution.  
As in Figure~\ref{fig:resolution_convergence}, the top and bottom halves of the plot show CDM and Blue Tilt, respectively.  
Each panel shows several box sizes (legend in top right) at fixed spatial resolution (top left).  
For each resolution, we show the ratio of $P_{\rm F}(k)$ with that of our fiducial box size, $5$ $h^{-1}$Mpc.  
Note that we show all four box sizes only for $\Delta x = 10$ $h^{-1}$kpc.  
All the runs we show here have $z_{\rm re} = 7$, and we again show results at $z = 5$.  

We see first that, in agreement with the findings of Ref.~\cite{Doughty2023}, our smallest box sizes are not fully converged on the small-scale power spectrum amplitude.  
In all cases, we see that small-scale power is suppressed in larger volumes at fixed $\overline{F}$.  
The $2.5$ and $5$ $h^{-1}$Mpc boxes differ by up to $\sim 20\%$, and the $5$ and $10$ $h^{-1}$Mpc boxes differ at the $10\%$ level.  
There is even a modest $5-10\%$ difference between the $10$ and $20$ $h^{-1}$Mpc boxes at the lowest resolutions, suggesting that $P_{\rm F}(k)$ may be slowly-converging with respect to box size.  
However, despite the fact that the amplitude of $P_{\rm F}(k)$ on small scales differs significantly between different spatial resolutions and cosmologies, the fractional differences between box sizes are remarkably similar across all panels.  
This is true even for spatial resolutions $\leq 10$ $h^{-1}$kpc, where the differences between CDM and Blue Tilt cosmologies start to become significant.  
The only exception is the $\Delta x = 2.5$ $h^{-1}$kpc case, for which the Blue Tilt case gives the appearance of full convergence, while the CDM case differs by $\approx 15\%$ between $5$ and $2.5$ $h^{-1}$Mpc boxes.  
Our results suggest that fractional differences between $P_{\rm F}(k)$ at different box sizes do not depend too strongly on spatial resolution or cosmology.  
This suggests that although our $P_{\rm F}(k)$ on small scales is likely over-estimated for our fiducial $5$ $h^{-1}$Mpc box size, the fractional differences we find between different resolutions and DM cosmologies are likely robust at the $\sim 10\%$ level.  
Our findings also hint that corrections for box size are likely smaller and easier to robustly calibrate than resolution corrections in this context.

\subsection{Implications for constraints on dark matter and reionization}
\label{subsec:small_scale_power_constraints}

In this section, we will study the implications of our findings for existing and forthcoming attempts to constrain the nature of dark matter and properties of reionization using $P_{\rm F}(k)$.  
In \S\ref{subsubsec:reion_avg}, we describe how we average $P_{\rm F}(k)$ over our different reionization redshifts to model the global small-scale flux power in different reionization scenarios, and in \S\ref{subsubsec:DM_implications} we briefly explore the consequences of resolution and reionization for constraints on dark matter.  

\subsubsection{Averaging over reionization histories}
\label{subsubsec:reion_avg}

\begin{figure}
    \centering
    \includegraphics[width=0.95\linewidth]{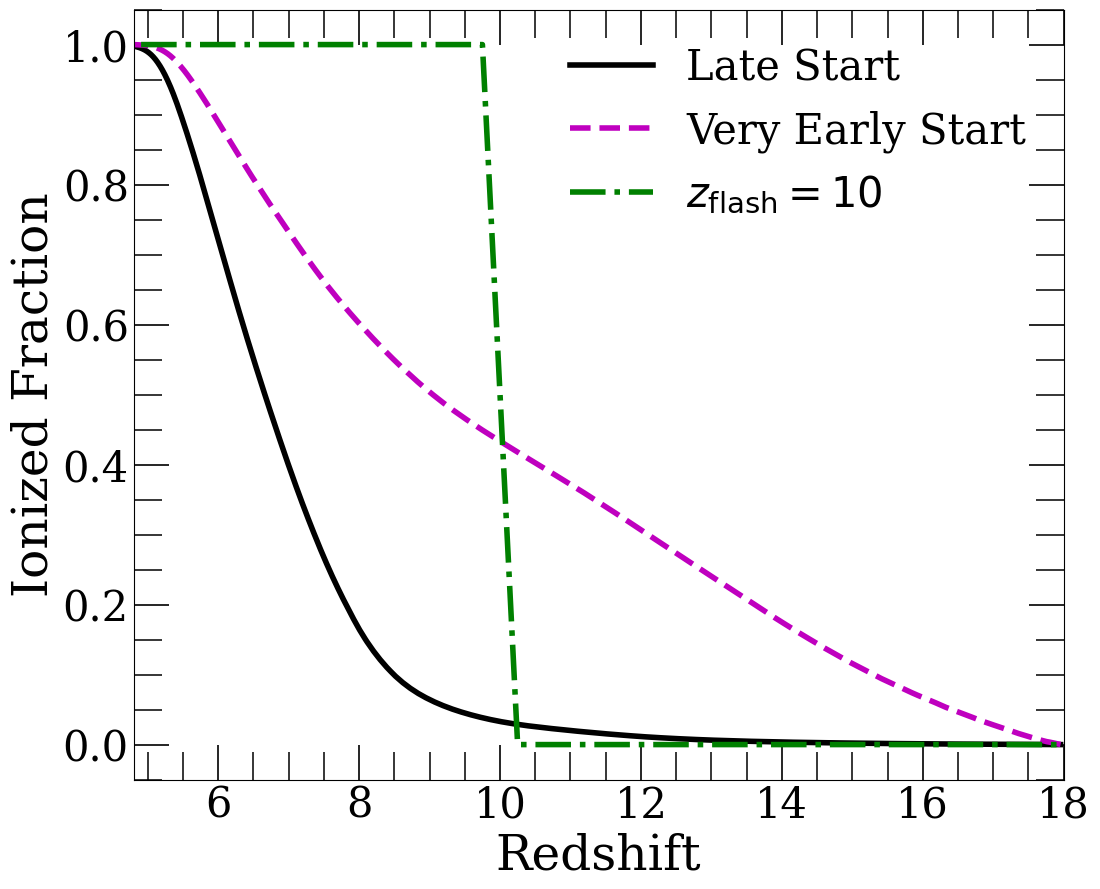}
    \includegraphics[width=0.95\linewidth]{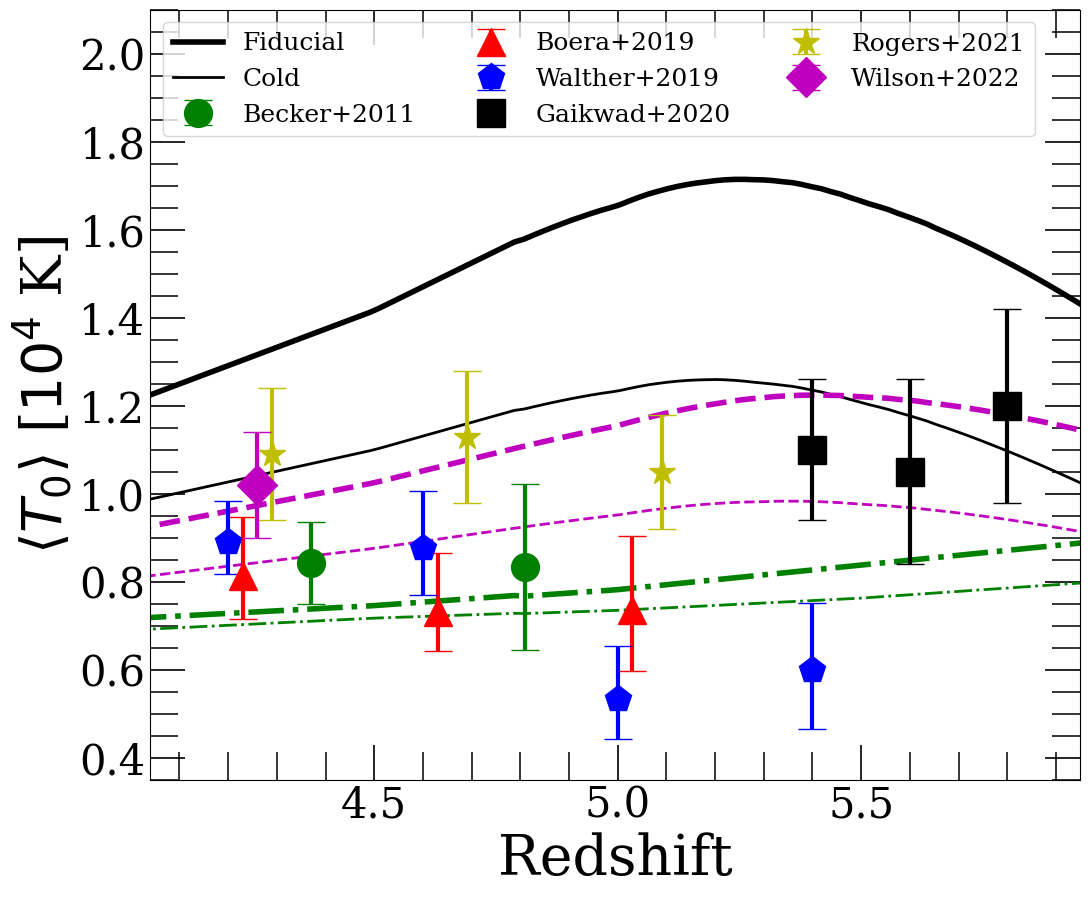}
    \caption{{\bf Top:} Reionization histories considered in this work. We consider three representative scenarios in this work - a late and rapid scenario (Late Start), a very extended but late-ending model (Very Early Start), and an instantaneous reionization history at $z = 10$ ($z_{\rm flash} = 10$).  {\bf Bottom}: Average temperature at mean density in the IGM for each reionization history.  Thick lines denote the fiducial scenario and thin lines the ``Fiducial-Cold'' case with a smaller $T_{\rm reion}$.  More rapid/recent reionization histories with larger $T_{\rm reion}$ produce a hotter IGM at $z < 5.5$.  Constraints are shown from Refs.~\citep{Becker2011,Boera2019,Walther2019,Gaikwad2020,Rogers2021,Wilson2022}.  }  
    \label{fig:reion_histories}
\end{figure}

Each of our simulations captures small-scale Ly$\alpha$ forest flux statistics in a small patch of the universe that re-ionizes coherently at $z = z_{\rm re}$.  
We can express the flux over-density for one such patch as
\begin{equation}
    \label{eq:deltaF_zre}
    \delta_{\rm F}(\vec{x},z_{\rm re},z) = \frac{F(\vec{x},z_{\rm re},z)}{\overline{F}(z)} - 1
\end{equation}
where $\overline{F}(z)$ is defined to be the mean transmission {\it averaged over all patches of the universe}.  
This can be estimated by summing the mean flux over many patches with different reionization redshifts.  
Analogously to Equation 8 of Ref.~\cite{DAloisio2020}, we can write
\begin{equation}
    \label{eq:mean_flux_IGM}
    \overline{F}(z) = \int dz_{\rm re} \frac{dx^{\rm V}_i}{dz_{\rm re}} \overline{F}(z_{\rm re},z)
\end{equation}
where $\overline{F}(z_{\rm re},z)$ is the mean transmission within a single patch with reionization redshift $z_{\rm re}$ at redshift $z$. 
Here, $\frac{dx^{\rm V}_i}{dz_{\rm re}}$ is the volume-weighted distribution of reionization redshifts, which is equivalent to the redshift derivative of the volume-averaged reionization history.  
We evaluate Equation~\ref{eq:mean_flux_IGM} for a given reionization history by interpolating between our four simulated $z_{\rm re}$ values to get $\overline{F}(z_{\rm re},z)$.  
We then re-scale the optical depths along sightlines through {\it all four simulations by the same factor} to recover $\overline{F}(z)$ equal to the Ref.~\cite{Boera2019} measurements.  
Importantly, this means that none of the individual simulations have mean transmission equal to the measured mean fluxes.  
Indeed, more recently re-ionized simulations have higher $\overline{F}(z_{\rm re},z)$ because they are at higher temperatures at fixed redshift.  
The globally-averaged flux power spectrum is then given by
\begin{equation}
    \label{eq:mean_power_IGM}
    \overline{P}_{\rm F}(k,z) = \int dz_{\rm re} \frac{dx^{\rm V}_i}{dz_{\rm re}} P_{\rm F}(k,z,z_{\rm re})
\end{equation}
where 
\begin{equation}
    \label{eq:power_zre}
    P_{\rm F}(k,z,z_{\rm re}) = \langle \tilde{\delta}_{\rm F}(\vec{x},z_{\rm re},z) \tilde{\delta}_{\rm F}(\vec{x},z_{\rm re},z) \rangle
\end{equation}
is the flux power for a patch with fixed $z_{\rm re}$. 
The effect of our scheme is to average the small-scale flux power in patches of the universe that re-ionize at different times, with flux densities appropriately normalized by the analogously averaged global mean flux.  
Note that we naturally include the fact that $T_0$ fluctuates and is spatially correlated with the reionization redshift field, since our simulations that re-ionize more recently are hotter at fixed redshift.  
However, this approach {\it does not} capture the direct effect of patchy reionization on the large-scale flux power, as this would require a much larger volume.  
Rather, it seeks to capture the indirect effect of patchy reionization on $P_{\rm F}(k)$ at small scales on which the reionization redshift field is {\it locally} coherent\footnote{In particular, the average in Equation~\ref{eq:mean_power_IGM} requires that fluctuations in the $z_{\rm re}$ field are independent of fluctuations in the forest transmission at $k$ scales over which the average is computed.  Since $z_{\rm re}$ fluctuates on few-Mpc scales, this should be valid for $k \gtrsim$ $0.02$ s km$^{-1}$.  }.  
Our procedure also misses expected spatial correlations between the $z_{\rm re}$ field and the large-scale density field - as such, our results in this section should be regarded as approximate.

The top panel of Figure~\ref{fig:reion_histories} shows the reionization histories we consider.  
The black solid line is the ``Late Start/Late End'' model from Ref.~\cite{Cain2024b} - it starts reionization late at $z \approx 9$ and ends it late by $z \approx 5$. 
The magenta dashed line is from Ref.~\cite{Gangolli2024} - it ends at a similar time but starts much earlier at $z = 17$.  
The green dot-dashed model is an unrealistic, illustrative case in which reionization occurs instantaneously at a redshift of $z = 10$.  
We refer to these here as the ``Late Start'', ``Very Early Start'', and ``$z_{\rm flash} = 10$'' models, respectively.  
These three scenarios will serve to illustrate the sensitivity of $P_{\rm F}(k)$ to the timing of reionization.  

In the bottom panel, we show the average temperature at mean density, $\langle T_{\rm 0} \rangle$, for each reionization history.  
This is the quantity typically constrained in efforts to measure the IGM temperature from the small-scale flux power spectrum.  
To compute $\langle T_{\rm 0} \rangle$, we first average $T(\Delta = 1)$ over each simulation volume (recall from Figure~\ref{fig:TDR} that there is considerable spread), then average over reionization history analogously to Equation~\ref{eq:mean_power_IGM}.  
The thick lines show this quantity for our Fiducial simulations (which have $T_{\rm reion} \approx 30,000$K), and the thin lines show the same for our Fiducial-Cold suite (with $T_{\rm reion} \approx 20,000$K).  
The Late Start scenario predicts somewhat higher temperatures than expected based on thermal history constraints at these redshifts~\citep{Becker2011, Boera2019,Walther2019,Gaikwad2020,Rogers2021,Wilson2022}, suggesting that $T_{\rm reion} \approx 30,000$ K is likely somewhat too high (see Ref.~\cite{DAloisio2019} for further discussion).  
The Cold scenario is in better agreement with measurements for that reionization history - as are both versions of the Fiducial Very Early Start case.   
The $z_{\rm flash} = 10$ model comes in at the low end of recent temperature measurements.  

\subsubsection{Implications for small-scale constraints}
\label{subsubsec:DM_implications}

\begin{figure*}
    \centering
    \includegraphics[width=\linewidth]{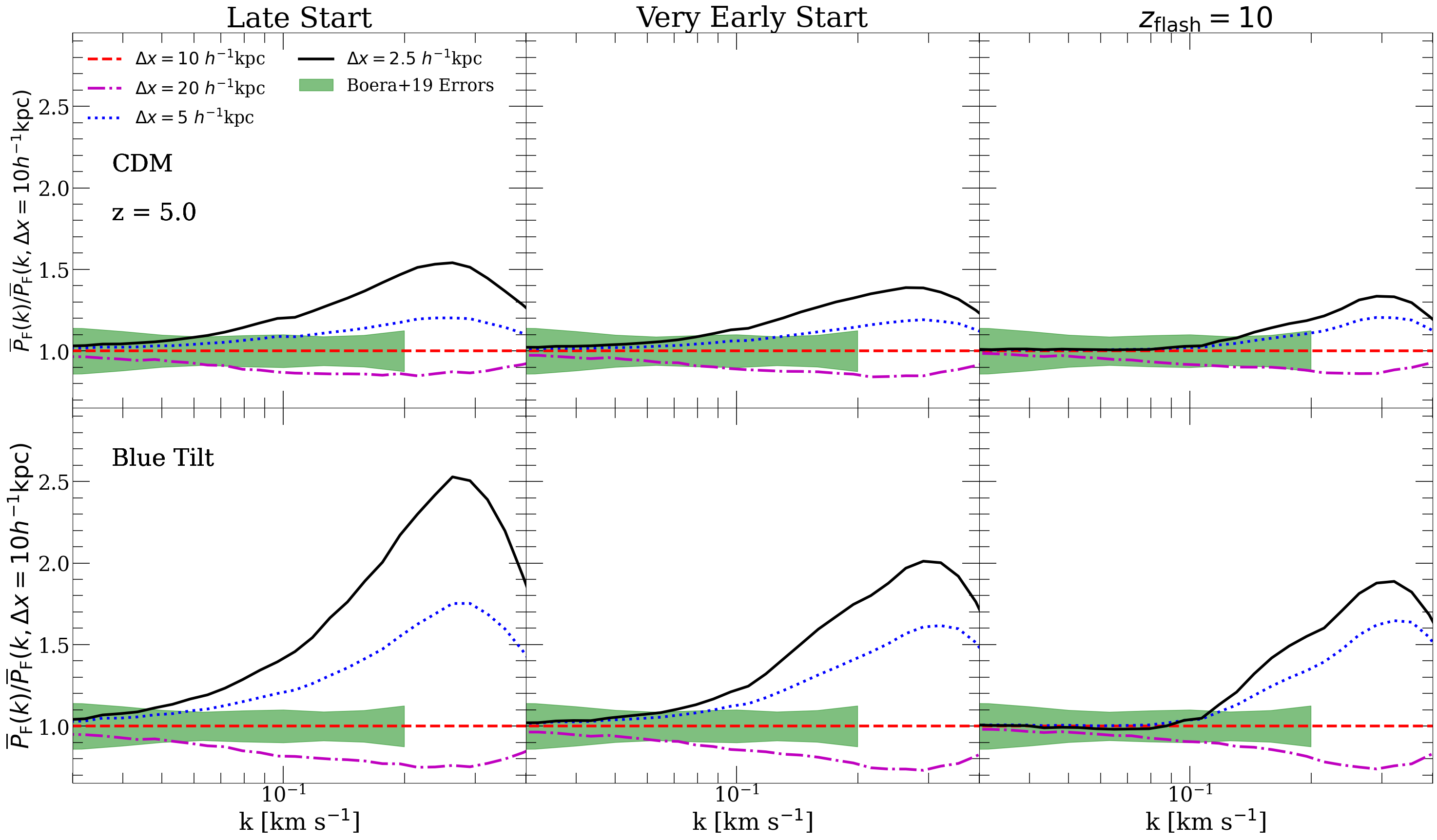}
    \caption{Convergence of $\overline{P}_{\rm F}(k)$ for our three reionization histories at $z = 5$.  The top and bottom rows show results for CDM and Blue Tilt, respectively, while each column indicates a different reionization history from Figure~\ref{fig:reion_histories}.  We show ratios relative to the $10$ $h^{-1}$ kpc case, as in Figure~\ref{fig:resolution_convergence_ratios}.  
    The green shaded region shows the $1\sigma$ statistical uncertainty of the Ref.~\cite{Boera2019} measurements vs. $k$.  Convergence differs depending on the reionization history, with the later/more recent histories being less converged, and showing differences out to smaller $k$.  See text for details. 
    }
    \label{fig:global_flux_ratios}
\end{figure*}

Figure~\ref{fig:global_flux_ratios} is similar to Figure~\ref{fig:resolution_convergence_ratios}, except that it shows the convergence of $\overline{P}_{\rm F}(k)$ averaged over reionization histories rather than at fixed reionization redshifts.  
The top and bottom rows compare DM cosmologies, and each column shows a different reionization history from Figure~\ref{fig:reion_histories}.  
The green shaded region shows the statistical uncertainties of the $P_{\rm F}(k)$ measurements at $z = 5$ from Ref.~\cite{Boera2019}.  
As we might expect from Figure~\ref{fig:resolution_convergence_ratios}, differences between resolutions are larger for later reionization histories, especially for the Blue Tilt scenario and at $k \lesssim 0.1$ s km$^{-1}$.  
In all cases, differences between $\Delta x = 10$ $h^{-1}$kpc and $2.5$ $h^{-1}$kpc simulations are larger than the Ref.~\cite{Boera2019} uncertainties at at least one $k$ value where measurements exist.  
In CDM, the largest deviation is for the Late Start case, and reaches $\gtrsim 3\sigma$ at the highest $k$ value with a measurement.  
These differences are dwarfed in the Blue Tilt cosmology; there, the $\Delta x = 2.5$ $h^{-1}$kpc case is several $\sigma$ away from the $10$ $h^{-1}$kpc one at $k \approx 0.2$ s km$^{-1}$, even for the $z_{\rm flash} = 10$ scenario.  
In the Late Start model, this difference is $\approx 3\sigma$ even at $k = 0.1$ s km$^{-1}$, and does not get inside the $1\sigma$ uncertainties until $k \approx 0.05$ s km$^{-1}$.  

These results show that, especially for the relatively late reionization histories preferred by current observations, differences between $10$ and $2.5$ $h^{-1}$ kpc resolutions are large enough to significantly bias constraints on DM properties and/or reionization/IGM thermal parameters from {\it existing} $P_{\rm F}(k)$ measurements at $k \gtrsim 0.1$ s km$^{-1}$.  
In CDM, this effect can be as high as $\approx 2-3\sigma$ relative to statistical uncertainty in $P_{\rm F}(k)$ at $k \approx 0.2$ s km$^{-1}$ for typical resolutions of Ly$\alpha$ forest simulations ($10-20$ $h^{-1}$kpc).  
In our fiducial Blue Tilt scenario, they can be much higher, and can substantially affect inference from measurements at $k \lesssim 0.1$ s km$^{-1}$.  
It follows that achieving statistics-limited constraints on dark matter cosmologies from {\it current data} at these wavenumbers requires spatial resolutions of {\it at least} $2.5$ $h^{-1}$kpc, and possibly higher.  
In conjunction with the minimum box size requirement of $10-20$ $h^{-1}$Mpc noted by Ref.~\cite{Doughty2023} and confirmed by us in \S\ref{subsubsec:box_size}, reaching this resolution would require at least $4000^3$-$8000^3$ gas cells/particles (depending on box size), presenting a considerable (but not insurmountable~\citep{Bird:2022ulj, Lewis:2022kwf, Pakmor:2022yyn, Schaye:2023jqv}) computational challenge for further studies.  

Before continuing, we note (as discussed in \S\ref{subsec:radhydro}) that our simulations use a uniform ionizing background, and thus under-estimate the effects of self-shielding damped Lyman-$\alpha$ absorbers (DLAs) and Lyman-limit systems (LLSs) on $P_{\rm F}(k)$.  
While the former are generally masked in observational data, the latter are often not and arise from precisely the population of mini-halos at the scales under study here~\citep{Abel:1997fh, Ho:2025ajo}.  
As discussed in \S\ref{subsec:radhydro}, we have run a test in a $2$ $h^{-1}$Mpc box near our production resolution and found that including radiative transfer had a small ($\sim 5\%$) effect on $P_{\rm F}(k)$ at scales of interest, suggesting that the effects of LLSs on our main results are likely to be small.  However, the small box size used for this test may result in LLSs being under-produced, especially in the Blue Tilt cosmology where they should be much more common.  If LLSs substantially affect the small-scale flux power spectrum, they may contribute further to the lack of convergence in $P_{\rm F}(k)$, especially in the Blue Tilt scenario.  

\begin{figure*}
    \centering
    \includegraphics[width=0.98\linewidth]{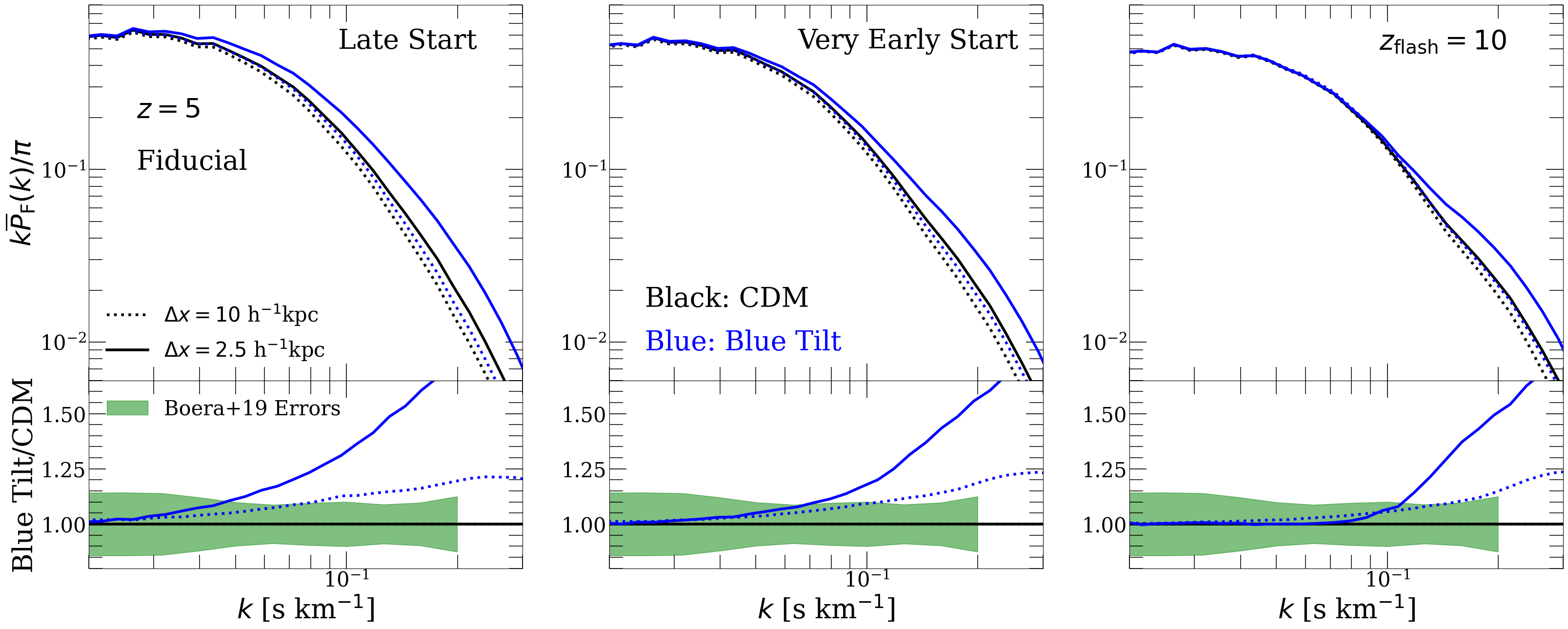}
    \includegraphics[width=0.98\linewidth]{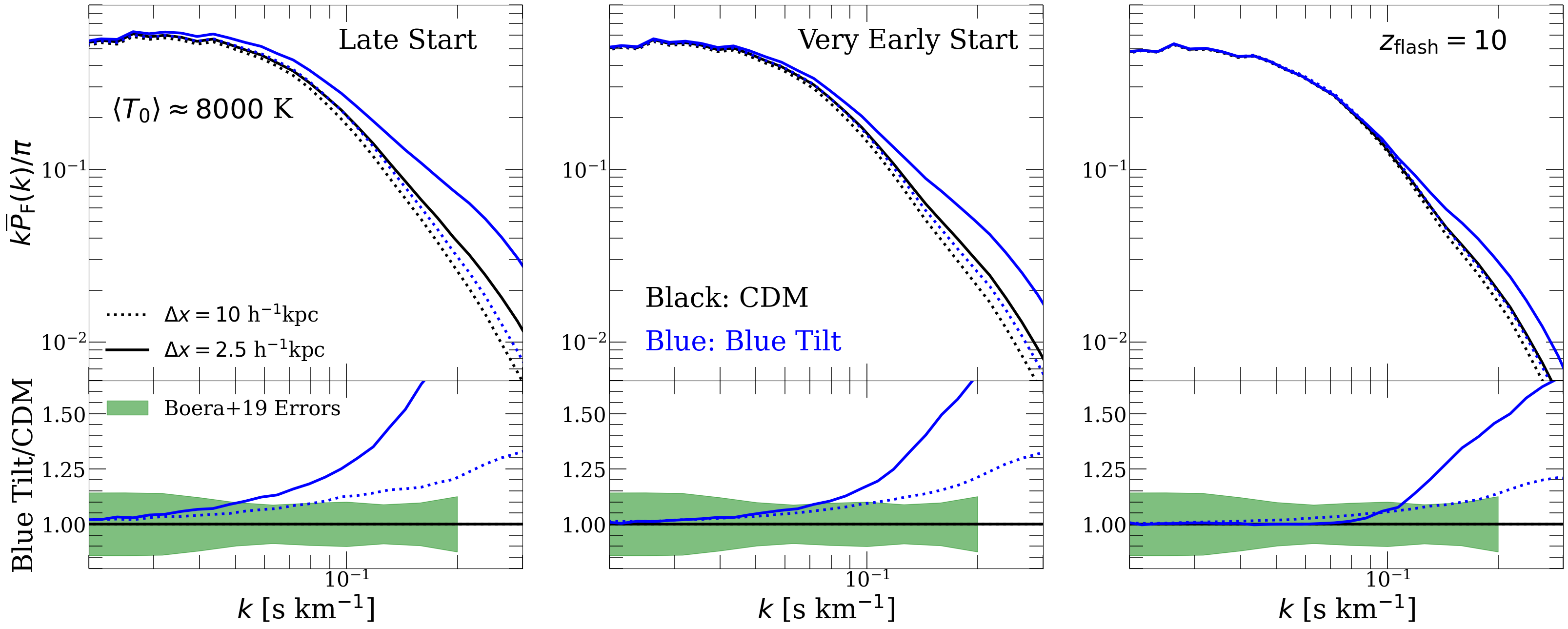}
    \caption{{\bf Top}: Direct comparison of CDM vs. Blue Tilt cosmologies (black vs. blue) at different resolutions (dotted vs. solid) for different reionization histories (panels).  The second row shows the fractional difference between the Blue Tilt and CDM cases compared to $1\sigma$ uncertainties from Ref.~\cite{Boera2019} at $z = 5$.  Differences between cosmologies grow rapidly as spatial resolution improves, by margins larger than the $1\sigma$ uncertainties in measurements at $k \gtrsim 0.1$ s km$^{-1}$.  Differences at low $k$ are larger in scenarios where the universe re-ionized more rapidly and recently.  {\bf Bottom}: Same as the top, but after re-scaling all gas temperatures such that the IGM-averaged $
    \langle T_0 \rangle$ (Figure~\ref{fig:reion_histories}) is $\approx 8000$ K.  This shows that the qualitative differences between reionization histories are similar even at fixed $T_0$.  }
    \label{fig:measurement_comparison_power}
\end{figure*}

The top half of Figure~\ref{fig:measurement_comparison_power} considers the effect of convergence from a different angle - by comparing the differences between $P_{\rm F}(k)$ in CDM and Blue Tilt cosmologies at $z = 5$ for our Fiducial runs under different assumptions about reionization.  
We show, for each reionization history, $\overline{P}_{\rm F}(k)$ in the CDM (black) and Blue Tilt (blue) cosmologies, with dotted and solid curves denoting resolutions $\Delta x = 10$ $h^{-1}$kpc and $2.5$ $h^{-1}$kpc, respectively.  
We see, reminiscent of Figure~\ref{fig:resolution_convergence}, that the shape of $P_{\rm F}(k)$, its resolution convergence, and the differences between CDM and Blue Tilt are {\it all} sensitive to the reionization history.  
In the $z_{\rm flash} = 10$ case, the ``bump'' at high $k$ is prominent, but the two cosmologies differ appreciably only at $k > 0.1$ s km$^{-1}$.  
As reionization becomes more recent, the power spectrum smooths out and the cosmologies differ (and become less converged) at lower $k$.  
This reinforces our finding that convergence, reionization, and cosmology are all tightly coupled to each other in their effect on $P_{\rm F}(k)$.  

The second row shows the fractional differences between the Blue Tilt and CDM cosmologies, again compared to the $1\sigma$ uncertainties from Ref.~\cite{Boera2019}.  
We see that the fractional differences between cosmologies are themselves un-converged, and follow a similar trend to the absolute differences between resolutions at fixed cosmology in Figures~\ref{fig:resolution_convergence_ratios} and~\ref{fig:global_flux_ratios}.  
These differences are sufficiently un-converged at $\Delta x = 10$ $h^{-1}$kpc to bias inferences from existing data, and this situation gets worse for more recent reionization histories.  
Indeed, at $\Delta x = 10$ $h^{-1}$kpc, these two cosmologies would appear only marginally distinguishable using current data, but for $\Delta x = 2.5$ $h^{-1}$kpc we can see that they would be distinguishable at several $\sigma$ if the reionization history and IGM temperature were known exactly.  
These differences will become still more statistically significant in the coming years with higher-resolution forest flux power measurements (such as will be possible with the upcoming GHOSTLy survey).  

In the bottom half of the plot, we show the same thing, but after re-scaling\footnote{For the \textsc{late start}, \textsc{very early start}, and \textsc{$z_{\rm flash} = 10$} models, we re-scale all gas temperatures by a factor of $0.5$, $0.7$, and $1.1$, respectively.  } the reionization-averaged temperatures in each simulation (thick lines in Figure~\ref{fig:reion_histories}) such that $\langle T_0 \rangle \approx 8000$ K, close to the measured $T_0$ from Ref.~\cite{Boera2019}. 
In the Late Start and Very Early Start cases, there is now significantly more power at small scales owing to the reduced effects of thermal broadening at lower gas temperatures.  
We also see that the ``bump'' feature at small scales begins to emerge more in the later reionization models, although it remains less prominent than in the \textsc{$z_{\rm flash} = 10$} case.  
However, the fractional differences between models remain similar after re-scaling temperatures, including their scale-dependence.  
This demonstrates that the comparisons in this section are not simply the result of the IGM being at different average temperatures, but are an explicit result of the timing of reionization\footnote{Several prior works~\citep[e.g.][]{Nasir2016,Boera2019,Garcia-Gallego:2026phh} have noted this dependence, and parameterized the net effect of reionization by the cumulative heat injection up to the current redshift, $u_0$.  We do not attempt to make comparisons between simulations at both fixed $T_0$ and $u_0$ in this work, and as such it is not clear whether the effect of the reionization history can be fully described by this single parameter.  We defer further investigation along these lines to future work.  }.

\begin{figure*}
    \centering
    \includegraphics[width=0.95\linewidth]{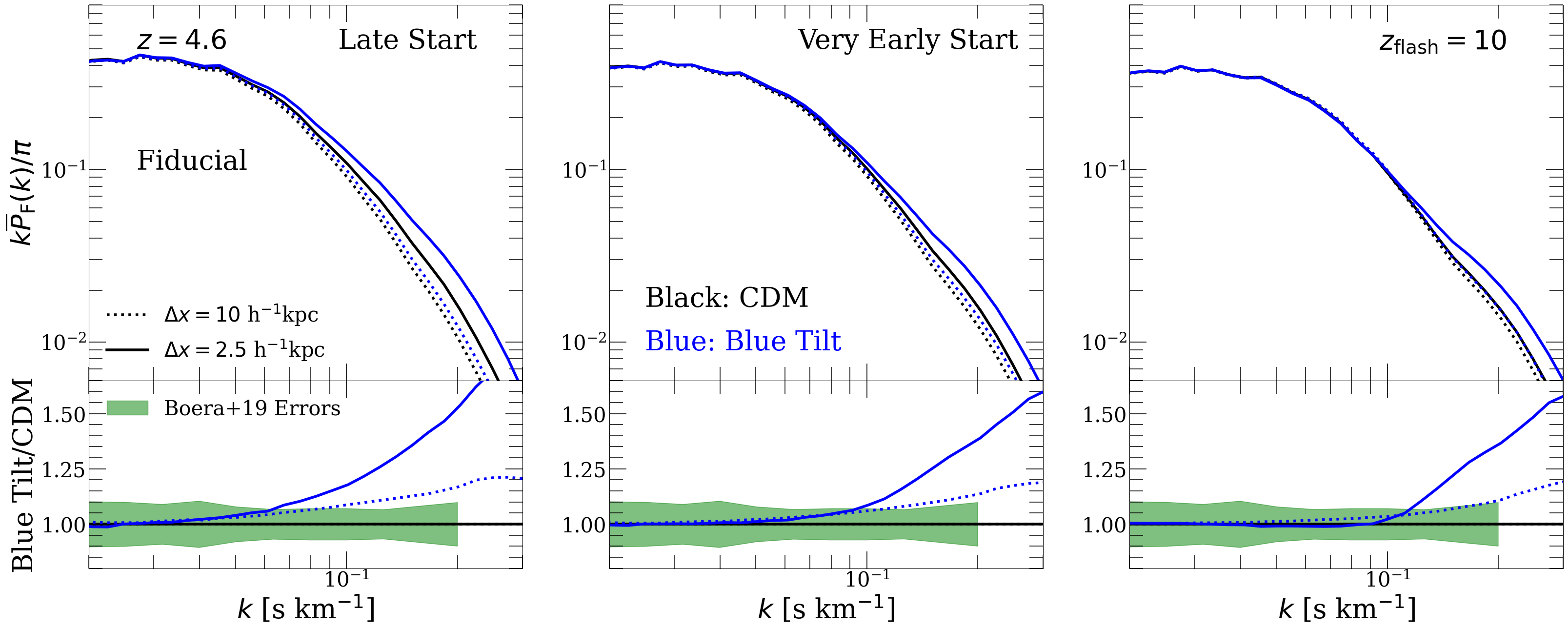}
    \includegraphics[width=0.95\linewidth]{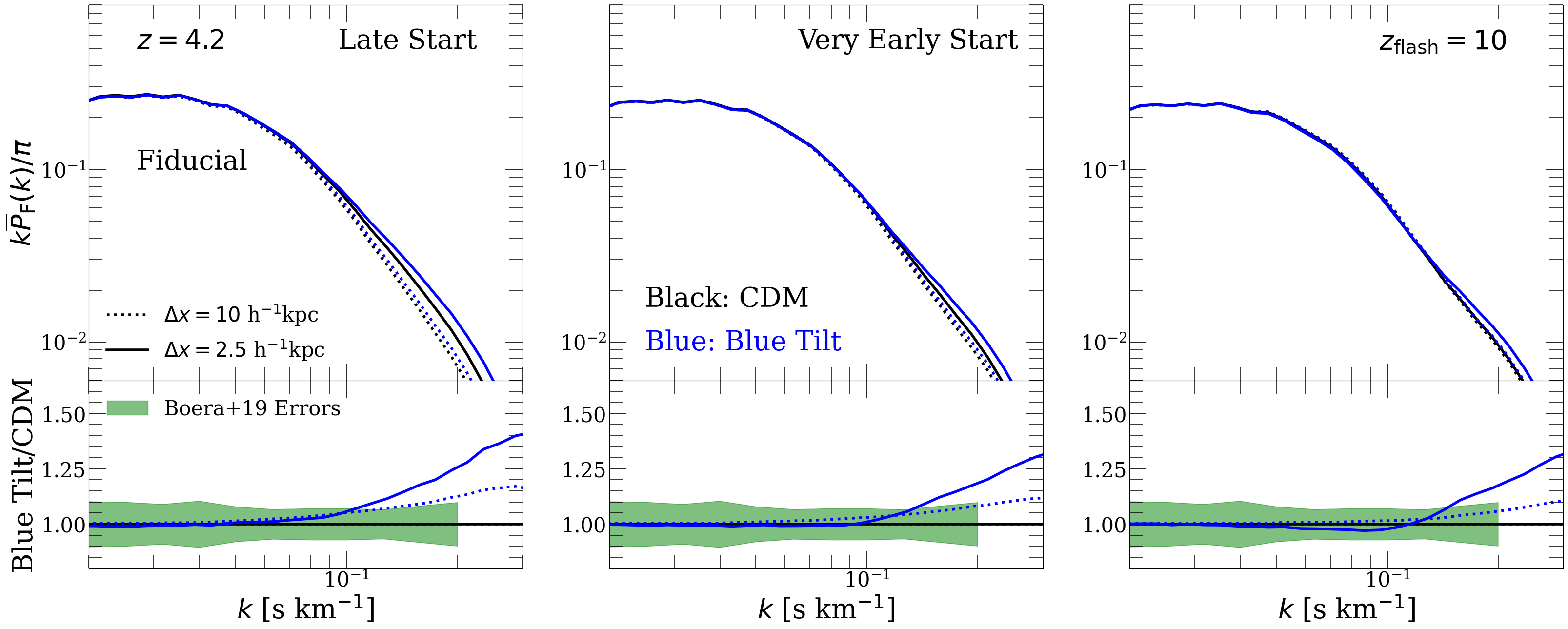}
    \caption{Same as Figure~\ref{fig:measurement_comparison_power}, but showing $z = 4.6$ (top) and $4.2$ (bottom).  Differences between resolutions, cosmologies, and reionization histories all get smaller as time progresses, and become at most a couple $\sigma$ significant by $z = 4.2$.  As the IGM loses memory of reionization, it also loses memory of the small-scale structure most sensitive to the nature of dark matter.  }
    \label{fig:measurement_comparison_power_z4.6}
\end{figure*}

Figure~\ref{fig:measurement_comparison_power_z4.6} extends these comparisons to $z = 4.6$ (top) and $4.2$ (bottom).  
As redshift decreases and time passes since reionization, differences between resolutions, cosmologies, and reionization histories all get smaller.  
In the $z_{\rm flash} = 10$ case, sensitivity to cosmology and resolution is almost completely gone, barely exceeding the $1\sigma$ level by $z = 4.2$.  
Unsurprisingly, these effects persist for longer given later reionization histories, but still weaken substantially.  
The flux power in different reionization histories also assumes a more similar shape in both cosmologies.  
The disappearance of these differences happens for two reasons: (1) the mean transmission of the IGM increases and the forest loses sensitivity to small-scale under-densities, and (2) the longer the IGM has been re-ionized, the more time it has to relax to a new hydrodynamical/thermal equilibrium and lose memory of its reionization history.  
The effects of enhanced small-scale structure are also erased because the added structure is at scales that reionization erases.  
As these small structures are erased and the IGM ``forgets'' about reionization, numerical convergence also becomes less of a problem because un-resolved structure before reionization becomes less important.  
However, even close to $z = 4$, there are still statistically significant differences between the blue curves in the bottom panels, indicating that the IGM retains enough memory of reionization at these low redshifts to potentially constrain these effects.  

\begin{figure*}
    \centering
    \includegraphics[width=0.95\linewidth]{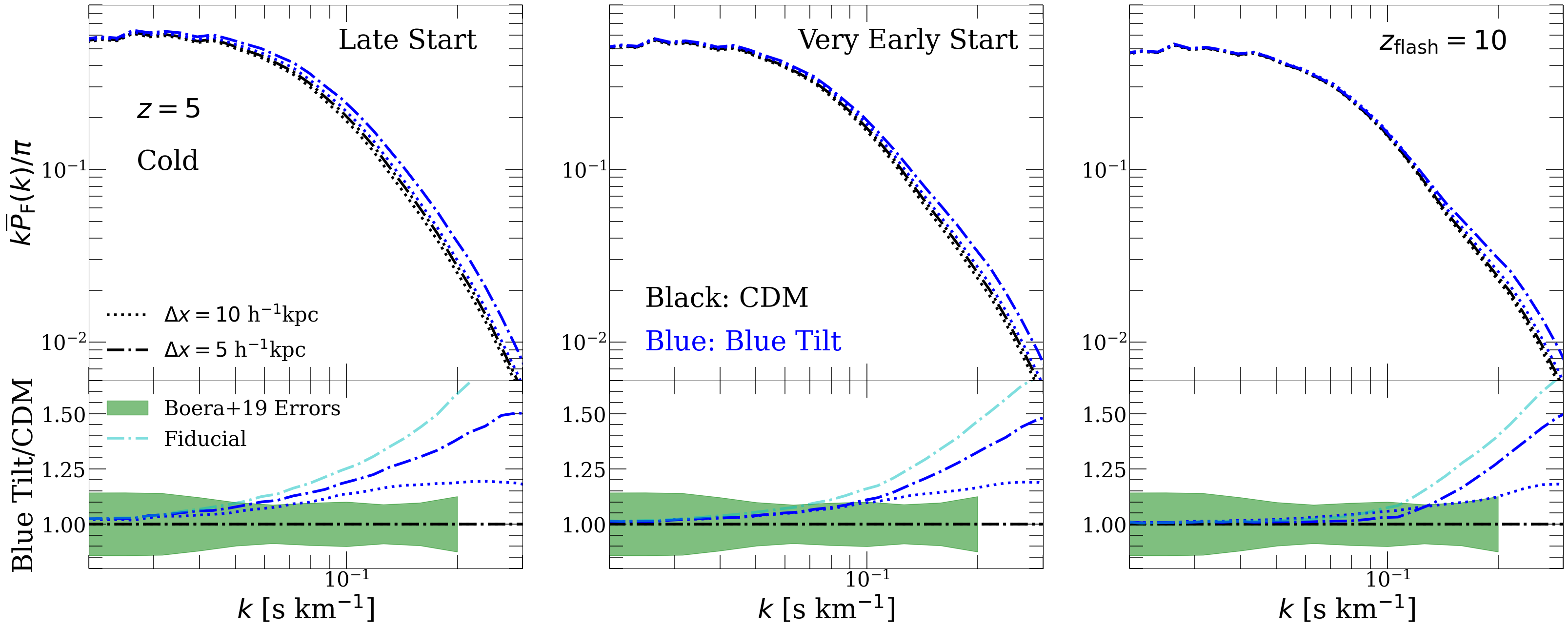}
    \includegraphics[width=0.95\linewidth]{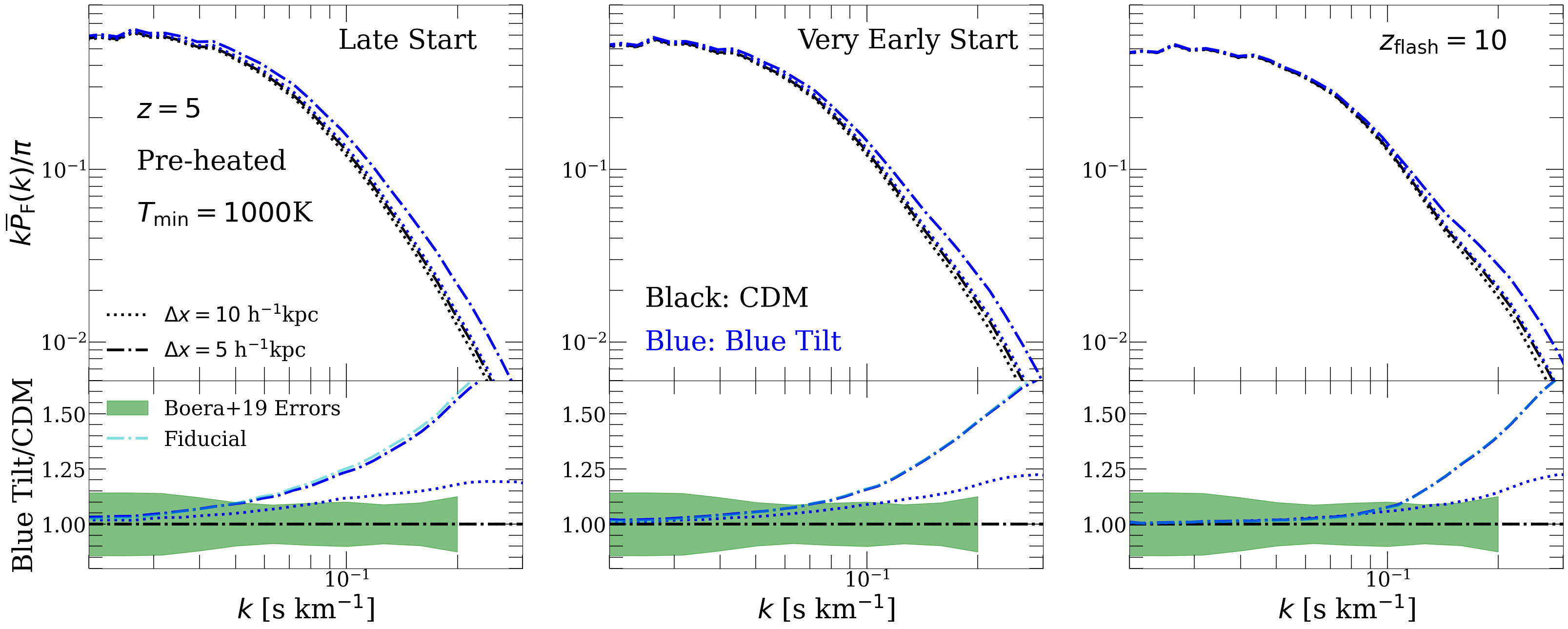}
    \caption{{\bf Top}: Same as Figure~\ref{fig:measurement_comparison_power}, but for our Fiducial-Cold simulations with $T_{\rm reion} \approx 20000$K (down from $\approx 30000$ K in the fiducial suite).  We compare $10$ and $5$ $h^{-1}$kpc resolutions this time, and in the bottom panel show the Blue Tilt/CDM ratio for our Fiducial case as the faded cyan dot-dashed curve.  Small-scale power is overall higher than the Fiducial case in both cosmologies thanks to the colder IGM temperatures, which reduce thermal broadening of the Ly$\alpha$ line.  Fractional differences between cosmologies are smaller because temperature fluctuations from dynamical relaxation add less fractional power, but the differences are still larger than current measurement uncertainties at $k > 0.1$ s km$^{-1}$.  {\bf Bottom}: the same for our simulations that include an extreme pre-heating model.  We find that X-ray pre-heating does not affect $P_{\rm F}(k)$ or its difference between cosmologies at the level of existing measurement uncertainties.  }
    \label{fig:measurement_comparison_power_COLD}
\end{figure*}

Lastly, in Figure~\ref{fig:measurement_comparison_power_COLD}, we show the same kind of plot (again at $z = 5$) for our Fiducial Cold and Fiducial Pre-Heating sets of runs (top and bottom, respectively).  
By way of reminder, the former re-ionizes to a lower peak temperature, and the latter includes an extreme model for the effects of X-ray pre-heating on the pre-ionized gas structures. 
Since we were unable to do $\Delta x = 2.5$ $h^{-1}$kpc resolution runs for these cases due to computational limitations, we compare resolutions of $\Delta x = 10$ and $5$ $h^{-1}$kpc (dotted and dot-dashed).  
To help ground the comparison, the faded cyan line in each of the bottom panels shows the ratio of Blue Tilt and CDM $P_{\rm F}(k)$ for the Fiducial suite at $5$ $h^{-1}$kpc resolution.  

In the top row, we see that resolution effects are somewhat smaller in the Cold suite than in the Fiducial one.  
At $10$ $h^{-1}$kpc resolution, the fractional differences between cosmologies are actually quite similar to those in the Fiducial case.  
However, for $5$ $h^{-1}$kpc resolution, they are smaller by up to $\approx 2\sigma$ (relative to measurement uncertainty).  
This is perhaps slightly surprising in light of our finding in Figure~\ref{fig:measurement_comparison_power} that these fractional differences were reasonably insensitive to re-scalings of the gas temperature.  
However, there are two reasons that invoking a lower $T_{\rm reion}$ is not equivalent to simply re-scaling temperature.  
The first is that lower $T_{\rm reion}$ results in modestly less violent dynamical response and thus slightly less extreme temperature fluctuations (although Ref.~\cite{Cain2024a} found this difference to be small).  
Perhaps a larger difference results from the fact that although the gas re-ionizes to a lower temperature, it cools to roughly the same temperature floor, resulting in modestly reduced overall $T$ fluctuations.  
We suspect that these effects together account for the smaller differences in flux power between cosmologies.  
However, we note that these differences remain statistically significant when compared to the Ref.~\cite{Boera2019} measurements, and would only increase further if we could simulate up to $\Delta x = 2.5$ $h^{-1}$kpc as we did in Figure~\ref{fig:measurement_comparison_power}.  

The trends with reionization history seen in Figure~\ref{fig:measurement_comparison_power} with respect to the shape of $P_{\rm F}(k)$ remain essentially the same in the Cold scenario.  
The ``bump'' at high $k$ is indiscernible in the Late Start case, begins to appear for the Very Early Start model, and becomes prominent for $z_{\rm flash} = 10$.  
Importantly, this suggests that these effects are not just due to the IGM being at different temperatures, but are a distinct artifact of the timing of localized hydrodynamical response.  
In combination with our findings in the bottom half of Figure~\ref{fig:measurement_comparison_power}, this suggests that they should be distinguishable from the effects of IGM temperature on the power spectrum shape.  

Lastly, we look at the effect of pre-heating in the bottom row.  
It is perhaps surprising that pre-heating has almost no effect on the differences between dark matter cosmologies.   Indeed, the blue and cyan dot-dashed curves are within a few percent in the Late Start case and indistinguishable in the other two.  
This suggests that the scales that affect $P_{\rm F}(k)$ substantially are insensitive to the modest reduction in small-scale structure before reionization in the pre-heated models.  
These differences would likely be slightly larger at $2.5$ $h^{-1}$kpc resolution, since more of the structure at scales affected by pre-heating would be resolved.  
However, this would be unlikely to meaningfully change our qualitative results.  

Our findings here can be summarized by several key takeaways.  
The first is that a spatial resolution of $\approx 10$ $h^{-1}$kpc is insufficient to converge on $P_{\rm F}(k)$ or its dependence on dark matter small-scale structure and reionization, for the cosmologies considered here.  
Much higher resolutions of {\it at least} $2.5$ $h^{-1}$kpc (and perhaps higher) are required to converge at a level smaller than the uncertainties on existing measurements at $4 < z < 5$.  
Second, the effects of cosmology are intimately coupled with those of reionization.  
Different reionization histories result in different levels of small-scale $P_{\rm F}(k)$ enhancement in our Blue Tilt scenario over CDM, and change its $k$ dependence significantly.  
Finally, these qualitative conclusions are insensitive to the temperature that the gas reaches in the wake of I-fronts or the amount of pre-heating the neutral IGM is subject to before reionization starts.  
These results present considerable challenges and opportunities for forthcoming Ly$\alpha$ forest studies at $4 < z < 5$.

\section{Conclusion}
\label{sec:conclusions}

We have studied the effects of enhanced small-scale dark matter power on the 1D flux power spectrum of the Ly$\alpha$ forest at $4 < z < 5$, focusing on its consequences for the numerical convergence of IGM simulations and interplay with the reionization history.  
Our findings can be summarized as follows: 

\begin{itemize}

    \item Cosmologies with enhanced small-scale dark matter power come in several flavors, two of the most common being those that predict enhancements to the primordial scalar perturbations via adiabatic or isocurvature modes. 
    These make different predictions for the matter power spectrum at decoupling given the same primordial perturbations because adiabatic and isocurvature modes evolve differently during radiation domination.  
    We outline a method to approximately match the linear matter power between these two scenarios, and recover $5\%$-level accuracy between the two scenarios.  
    This shows that constraints on adiabatic perturbations can be interpreted as constraints on isocurvature ones, and vice versa, to high accuracy.  

    \item We have run simulations in the concordance CDM cosmology as well as a Blue Tilt scenario with enhanced adiabatic fluctuations characterized by a break scale $k_{\rm b} = 50$ $h$Mpc$^{-1}$ and power-law index $n_b = 3$.  
    This scenario lies near current $2\sigma$ upper limits from Milky Way satellite studies.  
    We find, consistent with, e.g., Ref.~\cite{Cain2024a}, that heating from reionization drives large temperature fluctuations that persist to $z = 5$ and below in patches of the universe that re-ionize at $z \lesssim 7$.  
    We further find that these fluctuations are substantially larger in our fiducial Blue Tilt cosmology than in CDM.  
    
    \item We characterized the importance of these effects for numerical resolution convergence of the simulated 1D Ly$\alpha$ forest flux power spectrum at $4 < z < 5$.  We find that, for marginally representative box sizes of $5$ $h^{-1}$Mpc, these small-scale effects do not show clear evidence of convergence even at the highest resolution we simulate, $2.5$ $h^{-1}$kpc.  
    Additionally, we find that convergence becomes substantially worse in the Blue Tilt cosmology.  
    We find factor of $2$ to $3$-level differences in flux power at $k \approx 0.2-0.3$ s km$^{-1}$ between $10$ $h^{-1}$kpc resolution (which is typical of forest studies at these redshifts) and $2.5$ $h^{-1}$kpc, depending on reionization redshift.  
    These differences can also be large at smaller $k$ for more recently ionized gas, reaching the $50\%$ level at $k = 0.1$ s km$^{-1}$ for our most extreme scenario.

    \item Consistent with Ref.~\cite{Doughty2023}, we find that our fiducial box size of $5$ $h^{-1}$Mpc is insufficient to capture the full range of density fluctuations that set $P_{\rm F}(k)$, resulting in a $10-20\%$ over-estimate of $P_{\rm F}(k)$ depending on $k$ relative to a $20$ $h^{-1}$Mpc box size at fixed spatial resolution.  
    Encouragingly, we find that fractional box-size convergence in $P_{\rm F}(k)$ is reasonably insensitive to resolution, reionization redshift, and cosmology.  

    \item We outline a procedure for averaging small-scale flux power over simulations with different reionization redshifts to estimate the global small-scale power for different reionization histories.  
    We then use this to study the effect of the assumed reionization history on our findings using several representative scenarios.  
    We use the statistical uncertainties from the measurements of Ref.~\cite{Boera2019} to assess the importance of absolute and relative differences in flux power for the interpretation of existing data.  
    We find that even the CDM simulations are un-converged at levels greater than measurement uncertainty at $k \gtrsim 0.1$ s km$^{-1}$, and that this situation worsens significantly in the Blue Tilt case.  
    For our latest and most rapid reionization history, these differences are $\gtrsim 3\sigma$ at $k = 0.1$ s km$^{-1}$ and much larger at $k = 0.2-0.3$ s km$^{-1}$ for the Blue Tilt case.  

    \item We find that the convergence, shape, and effect of cosmology on the small-scale flux power are all tightly coupled to the details of the reionization history.  
    Earlier reionization scenarios display smaller differences between cosmologies and resolutions, with these differences appearing only at $k \gtrsim 0.1$ s km$^{-1}$ as a distinct ``bump''-like feature.  
    For later reionization histories, the enhancement (and lack of convergence) extends to smaller $k$ and the bump feature is smoothed out.  
    These effects are most prominent at $z = 5$ and begin to fade at lower redshifts, although they remain statistically significant even close to $z = 4$.  
    Our results suggest that forest flux power measurements may be able to disentangle the effects of cosmology and the timing of reionization.  

    \item Our qualitative results are insensitive to two sources of modeling uncertainty: the temperature to which gas is heated in the wake of ionization fronts ($T_{\rm reion}$), and the pre-heating of the IGM by X-rays before reionization starts.  
    Lowering $T_{\rm reion}$ modestly reduces the fractional differences between dark matter cosmologies at $5$ $h^{-1}$kpc resolution, but not enough to render these differences converged to within measurement uncertainties.  
    X-ray pre-heating has a very small (few percent or less) effect on these differences.  
     
\end{itemize}

Our findings suggest that forthcoming efforts to constrain small-scale dark matter power using the Ly$\alpha$ forest will require modeling frameworks capable of capturing at least $4$ orders of magnitude of dynamic range.  
They suggest that $\sim$ kpc scale IGM physics has an out-sized impact on small-scale forest flux power, and that this effect is strongly sensitive to the timing of reionization.  
Forthcoming analyses will have to capture both this small-scale physics and account for its modulation by large-scale reionization patchiness, which will require exceptionally high-dynamic range simulations (with at least $4000^3$-$8000^3$ resolution elements for the $10-20$ $h^{-1}$Mpc boxes needed to converge on $P_{\rm F}(k)$) that can capture both effects simultaneously and/or frameworks that average over many realizations of smaller volumes, such as the approach employed here.  
We plan to explore these possibilities in forthcoming work.

\begin{acknowledgments}
The authors thank Olga Garcia Gallego, Vid Irsic, and Martin Haehnelt for helpful discussions and comments on the draft of this manuscript.  
We acknowledge the Texas Advanced Computing Center (TACC) at The University of Texas at Austin for providing high-performance computing resources that have contributed to the research results reported within this paper. 
Some computations used to support this work were run using computational resources distributed under NSF ACCESS allocations TG-PHY240332 and on the Sol supercomputer at Arizona State University.  
CC acknowledges support from the Kavli Institute for Cosmology, Cambridge, and the Beus Center for Cosmic Foundations at Arizona State University.  
KB acknowledges support from the National Science Foundation (NSF) under Grant No.~PHY-2413016 and acknowledges the Aspen Center for Physics, which is supported by NSF Grant No.~PHY-2210452, where part of this work was performed.  AD acknowledges support from NSF grant AST-2045600.  HT acknowledges support from NASA grant 80NSSC22K0821. SB acknowledges support from NSF AST-2509639. S.B. was supported in part by grant 63667
from the John Templeton Foundation. The opinions expressed in this publication are those of the author(s) and do not necessarily reflect the views of the John Templeton Foundation.
\end{acknowledgments}

\appendix

\section{Matching adiabatic and CDM isocurvature enhancements}
\label{app:matching}

As described in \S\ref{sec:spectrum-matter}, matter fluctuations with adiabatic and isocurvature (specifically, we consider CDM isocurvature that is uncorrelated with the adiabatic modes) initial conditions have different transfer functions and thus result in different linear matter power spectra.
In order to allow our results for a blue-tilted adiabatic primordial spectrum to be more broadly applicable to scenarios that have blue-tilted isocurvature, we present in \S\ref{sec:spectrum-matching} one possible method of determining isocurvature parameters that result in a linear matter power spectrum that closely matches our fiducial Blue Tilt model.
Here, we describe in more detail the matching between the linear matter power spectra $\Delta^2_{\mathcal{R}^\prime} (k)$ with the adiabatic enhancement and $\Delta^2_{\mathcal{R} + \mathcal{S}} (k)$ with the isocurvature enhancement.

\begin{figure}[t]
  \centering
  \includegraphics[width=0.95\linewidth]{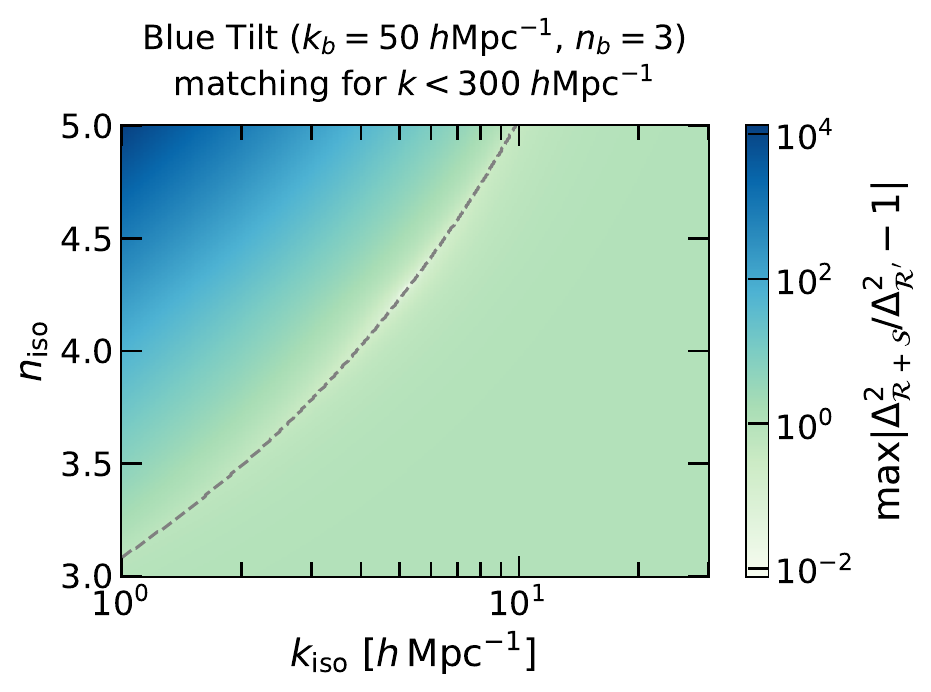}
  \caption{Heat map of the maximum residual between the linear matter power spectrum $\Delta^2_{\mathcal{R}+\mathcal{S}}$ for blue-tilted isocurvature (with isocurvature parameters $\niso$ and $\kiso$) and $\Delta^2_{\mathcal{R}^\prime}$ for blue-tilted curvature (corresponding to our Blue Tilt fiducial model).
  The maximum residual is obtained from comparing the two spectra for $k < 300~h\mathrm{Mpc}^{-1}$, corresponding to the smallest scale our simulations are sensitive to (see \S\ref{app:kcut}).
  Below and to the right of the gray dashed line, residuals are negative; above and to the left of the gray dashed line, residuals are positive (as seen in the bottom panel of Fig.~\ref{fig:matching}).}
  \label{fig:matching_scan}
\end{figure}

For a given set of parameters for a blue-tilted adiabatic scenario, such as our fiducial Blue Tilt model, we can simply scan over the isocurvature parameters $\niso$ and $\kiso$ (or $\Aiso$) to determine the level of agreement between the linear matter power spectra in the two cases.
A straightforward metric for agreement is the maximum of the residual $\Delta^2_{\mathcal{R} + \mathcal{S}} / \Delta^2_{\mathcal{R}^\prime} - 1$ over a specific range in $k$.
In Fig.~\ref{fig:matching_scan}, we show the magnitude of the maximum residual in the range $k < 300~h\mathrm{Mpc}^{-1}$.
The gray dashed curve indicates the boundary between positive and negative residuals.
The region up and to the left of the gray curve encompasses isocurvature parameters that have matter power spectra that rise more steeply starting at larger scales, so the residual is positive, as shown in the bottom panel of Fig.~\ref{fig:matching}.
The region down and to the right of the gray curve represents isocurvature contributions that are more mild and do not produce as much enhancement, so the residual is negative.
As $\niso$ approaches 1, the isocurvature spectrum becomes scale-invariant and starts matching the scale-invariant adiabatic spectrum at small-scales; however, on large scales, the isocurvature remains scale invariant and produces excess large-scale power, so the maximum residual would be positive.

Alternatively, the matching procedure in \S\ref{sec:spectrum-matching} enforces a relationship between $\niso$ and $\kiso$ so that a similar scan could be done with just the single parameter, $k_m$.

\begin{figure*}
    \centering
    \includegraphics[scale=0.22]{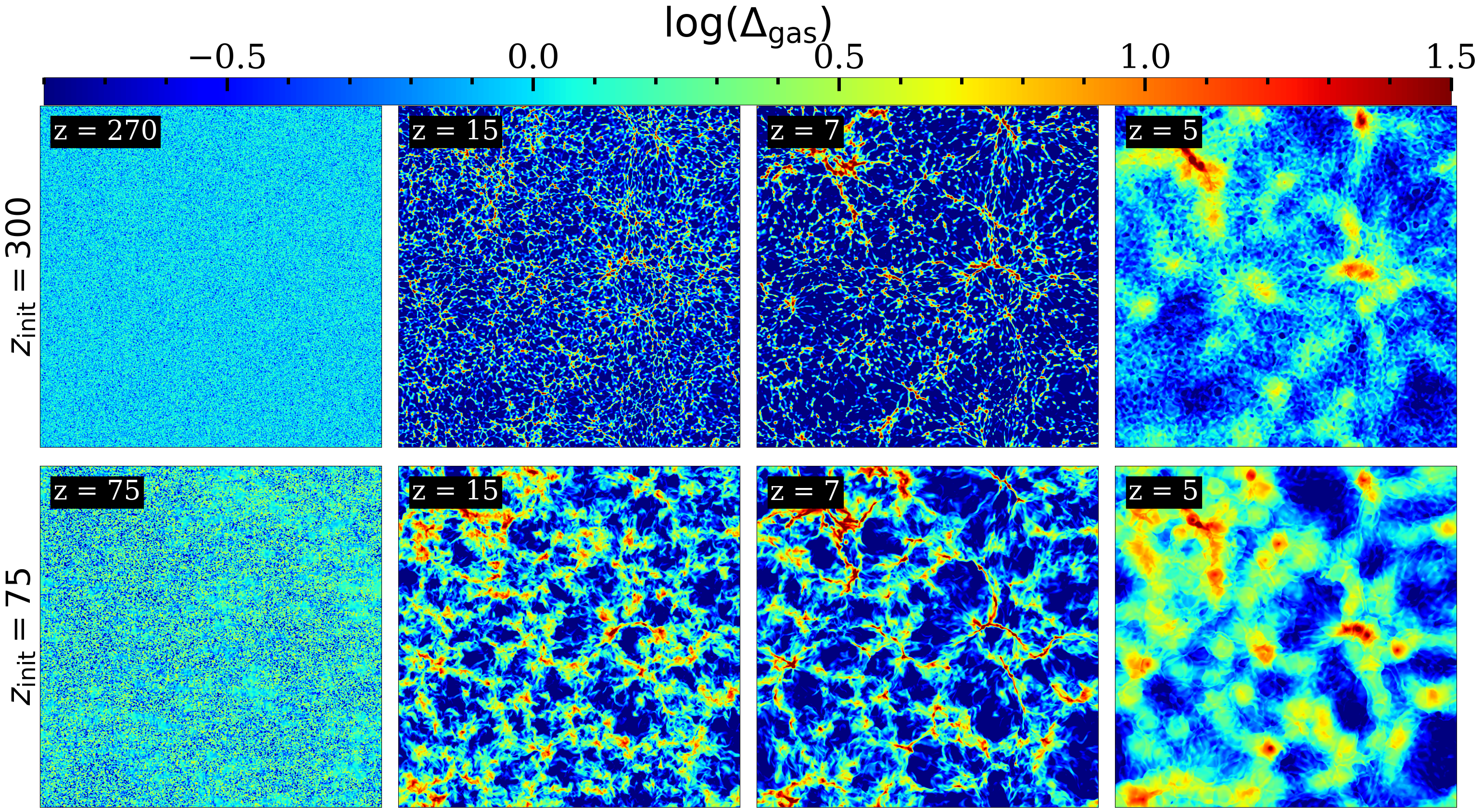}
    \caption{Comparison of the gas density field in Blue Tilt simulations initialized at $z = 300$ (top) and $75$ (bottom) with $2$ $h^{-1}$ kpc resolution.  The $z_{\rm init} = 75$ case clearly undergoes structure formation at the wrong spatial scales, manifesting in an over-abundance of massive gas structures that survive pressure smoothing by reionization.  These are caused by the fact that the power spectrum for both the dark matter and baryons has gone highly non-linear at resolved scales by the initialization redshift. These spurious structures cause large errors in the Ly$\alpha$ forest power spectrum.  }
    \label{fig:time_series_300}
\end{figure*}

\section{Effect of initialization redshift}
\label{app:zinit}

In this appendix, we carefully investigate the effect of the initialization redshift ($z_{\rm init}$) on our results.  
As we noted in \S\ref{subsec:init_conditions}, some $k$ modes above the break scale $k_b$ have already reached the non-linear regime by $z_{\rm init}$ in our highest-resolution Blue Tilt simulations, and the scale at which this occurs becomes larger the lower $z_{\rm init}$ is.  
This will inevitably lead to errors in our 1st order linear perturbation theory (1LPT) initialization scheme that could affect our Ly$\alpha$ forest results if $z_{\rm init}$ is not set high enough.  
Figure~\ref{fig:time_series_300} illustrates this by comparing slices through the gas density field for fiducial Blue Tilt simulations initialized at $z_{\rm init} = 300$ (top) and $75$ (bottom).  
These tests have $L_{\rm box} = 2$ $h^{-1}$Mpc and $N_{\rm gas} = 1024^3$, so their resolution is slightly higher than that of our highest-resolution runs in $5$ $h^{-1}$Mpc boxes.  

\begin{figure*}
    \centering
    \includegraphics[scale=0.2]{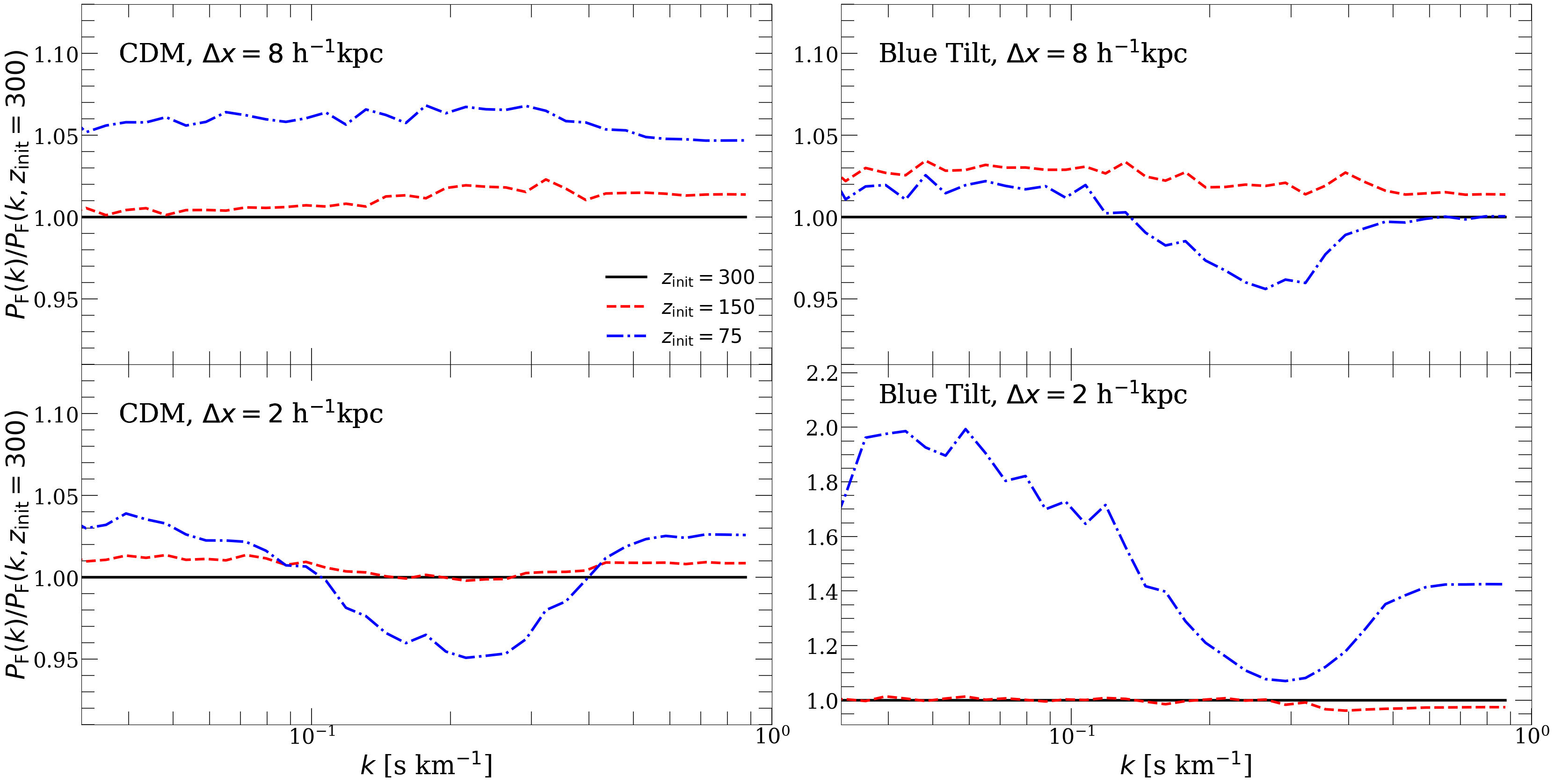}
    \caption{Convergence of $P_{\rm F}(k)$ with respect to $z_{\rm init}$.  Left and right columns compare CDM to Blue Tilt, while the top and bottom rows compare resolutions of $8$ and $2$ $h^{-1}$kpc.  In all cases, initializing at $z_{\rm init} = 75$ produces at most a $7\%$ deviation from $z_{\rm init} = 300$, with the exception of the Blue Tilt model with $2$ $h^{-1}$kpc resolution.  In that case, $z_{\rm init} = 75$ clearly yields an incorrect result, while $z_{\rm init} = 150$ remains in agreement with $300$.  }
    \label{fig:zinit_power_ratios}
\end{figure*}

The left-most panels compare snapshots at or close to $z_{\rm init}$.  
We see that for $z_{\rm init} = 300$, the initial conditions (ICs) resemble a Gaussian random field with fluctuations $\delta \equiv \Delta - 1$ close to $0$.  
However, in the $z_{\rm init} = 75$ case, the condition $\delta \ll 1$ in which 1LPT is valid on an Eulerian mesh is clearly violated, suggesting that resolved modes are deep into the non-linear regime already and are not being initialized correctly.  
At $z = 15$, the resulting evolved non-linear density fields are very different, with the $z_{\rm init} = 75$ case displaying density fluctuations on spuriously large scales.  
We have checked that at $z = 15$, these large-scale features trace those in the dark matter, suggesting spurious evolution of modes in the underlying particle field is the main driver\footnote{However, this is likely accentuated by the fact that, for $z_{\rm init} = 75$, initialization of the gas density field violates $\delta \ll 1$ so badly that the resulting ICs contain a factor of $\approx 1.5$ too much gas mass for the assumed cosmology!  This difference is large enough to affect the gravitational evolution of the dark matter and could be partially responsible for spurious structure formation.  }.   
The discrepancy between top and bottom rows worsens at $z = 7$, before reionization heating erases fluctuations on the smallest scales by $z = 5$.  
Even after heating, however, there are still large-scale differences in the density field that will inevitably affect the Ly$\alpha$ forest.  

\begin{figure}
    \centering
    \includegraphics[scale=0.25]{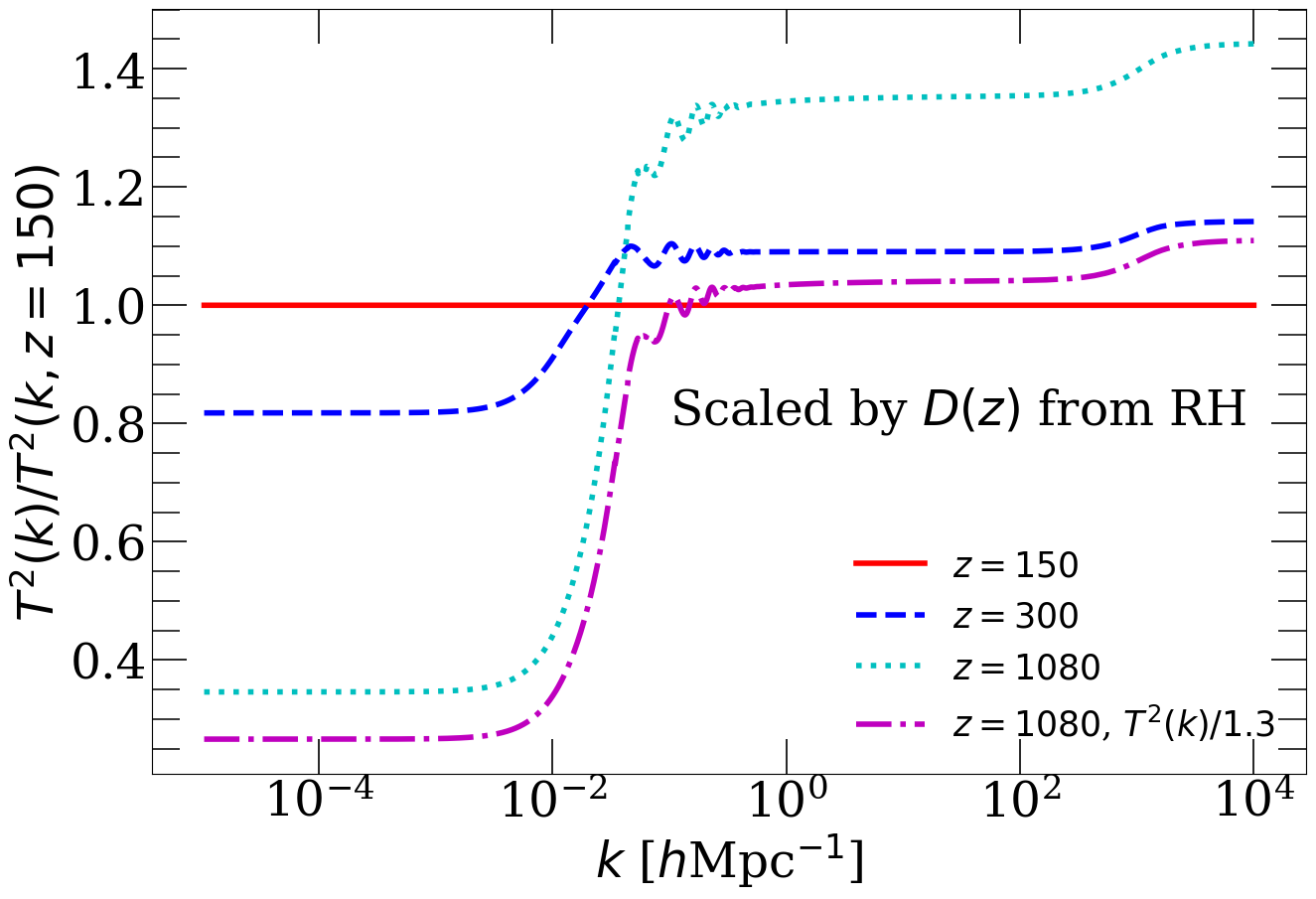}
    \includegraphics[scale=0.265]{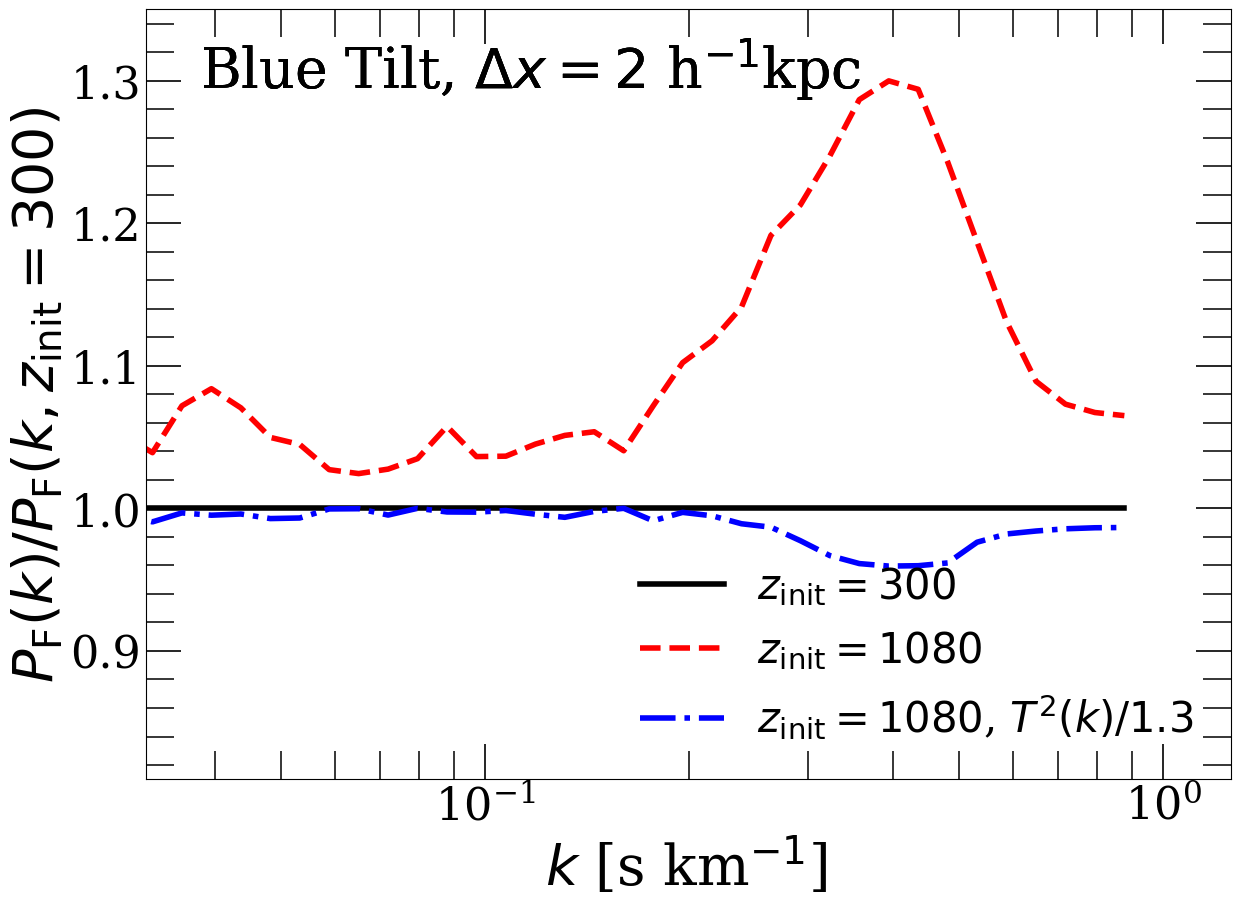}
    \caption{Convergence test with $z_{\rm init} = 1080$ in our Blue Tilt cosmology with $\Delta x = 2$ $h^{-1}$kpc.  {\bf Top}: Ratio of the squared total matter transfer functions with those for $z = 150$, re-scaled to that redshift by the appropriate linear growth factors computed by the \textsc{RadHydro} code.  Differences in shape arise from radiation effects that are not captured by a scale-independent growth factor.  Scaling down $T^2(k,z=1080)$ by an additional factor of $1.3$ restores good agreement with the $z = 300$ and $150$ cases at scales relevant for our simulations. {\bf Bottom}: Ratio of $P_{\rm F}(k)$ at $z = 5$ with the $z_{\rm init} = 300$ case for two $z_{\rm init} = 1080$ tests: one without (red dashed) and one with (blue dot-dashed) the factor of $1.3$ re-scaling indicated in the top panel.  The agreement of the latter with the $z_{\rm init} = 300$ case serves to validate our claim of convergence for that choice of $z_{\rm init}$.  }
    \label{fig:zinit1080}
\end{figure}

In Figure~\ref{fig:zinit_power_ratios}, we compare $P_{\rm F}(k)$ at $z = 5$ for different $z_{\rm init}$, cosmologies, and resolutions.  
In each panel, we plot the ratio of $P_{\rm F}(k)$ for $z_{\rm init} = 300$, $150$, and $75$ with that of the $300$ case.  
The top two panels show CDM (left) and Blue Tilt (right) for $\Delta x = 8$ $h^{-1}$kpc resolution (still at the same box size), and the bottom row shows the same for $\Delta x = 2$ $h^{-1}$kpc.  
For $\Delta x = 8$ $h^{-1}$kpc, we see that $z_{\rm init} = 150$ and $75$ are both converged at the $\sim 5\%$ level or better in both cosmologies.  
This makes sense because the highest resolved $k$ is a factor of $4$ larger.  
Since our fiducial Blue Tilt cosmology has a $\propto k^3$ enhancement, density fluctuations at the highest resolved $k$ are a factor of $\approx 4^3$ smaller (see Figure~\ref{fig:DM_power_ICs}).  
For $\Delta x = 2$ $h^{-1}$kpc, differences in the CDM case are at a similar level. 
However, for the Blue Tilt case, the $z_{\rm init} = 75$ scenario displays egregious errors in $P_{\rm F}(k)$ up to a factor of $2$ at all resolved scales, as we might expect from the bottom right-most panel of Figure~\ref{fig:time_series_300}.  
Perhaps surprisingly, the $z_{\rm init} = 150$ case is actually quite similar to the $300$ one, suggesting that, for this combination of resolution and box size, initialization errors in our fiducial Blue Tilt scenario abruptly become a significant problem somewhere between $z_{\rm init} = 150$ and $75$.  

This tight agreement between $z_{\rm init} = 300$ and $150$, and sudden divergence at $75$, is puzzling given that both of the former are initialized with non-linear fluctuations at resolved scales (bottom panel of Figure~\ref{fig:DM_power_ICs}).  
To fully convince ourselves that the appearance of convergence is not spurious, we also ran tests in which we initialized the simulations at $z_{\rm init} = 1080$, for which fluctuations seem to be reasonably linear at all resolved scales (cyan curve in Figure~\ref{fig:DM_power_ICs}).  
However, one problem with doing this is that at $z = 1080$, the universe has not fully exited the radiation era and the shape of the linear matter power spectrum is still evolving.  
This is illustrated in the top panel of Figure~\ref{fig:zinit1080}, where we plot the ratio of the square of the total matter transfer functions at different redshifts relative to that at $z = 150$.  
For each redshift, we re-scale the transfer functions by the square of the growth function $D^2(z)$ computed internally within \textsc{RadHydro}, such that all curves should lie on top of each other if their redshift evolution were well-described by a linear growth factor (as \textsc{RadHydro} assumes).  
We see, however, that this is not the case.  
The shape of $T(k)$ is still evolving even between $z = 300$ and $150$, and more so from $1080$ to $300$.  
The magenta dot-dashed curve shows that scaling down $T(k,z=1080)$ by an additional factor of $1.3$ recovers reasonable agreement with the $z = 300$ and $150$ cases at $k > 10^{-1}$ $h$ Mpc$^{-1}$, which are relevant for the simulations performed here.

In the bottom panel of Figure~\ref{fig:zinit1080}, we plot the ratio of $P_{\rm F}(k)$ at $z = 5$ with the $z_{\rm init} = 300$ case for two tests with $z_{\rm init} = 1080$ in our Blue Tilt cosmology with $\Delta x = 2$ $h^{-1}$kpc.  
For the first (red-dashed curve), we initialize with the CAMB TF at $z = 1080$, and for the second (blue dot-dashed), we scale $T^2(k)$ down by a factor of $1.3$ as motivated by the comparison in the top panel.  
We see that in the case without re-scaling, $P_{\rm F}(k)$ is over-estimated by up to $30\%$, reflecting $k$-dependent radiation effects.  
Encouragingly, our crude rescaling procedure restores $5\%$ or better agreement with the $z_{\rm init} = 300$ case.  
This exercise demonstrates that, when correcting for radiation effects, $P_{\rm F}(k)$ remains in agreement with the $z_{\rm init} = 300$ case for much higher initialization redshifts, validating the conclusion that $P_{\rm F}(k)$ is actually well-converged for our fiducial choice of $z_{\rm init}$.  
Our findings in this section motivate taking special care with initial conditions when simulating Blue Tilt cosmologies at very high spatial resolution.  

\section{Sharp small-scale power cutoff test}
\label{app:kcut}

\begin{figure}[t]
    \centering
    \includegraphics[width=\linewidth]{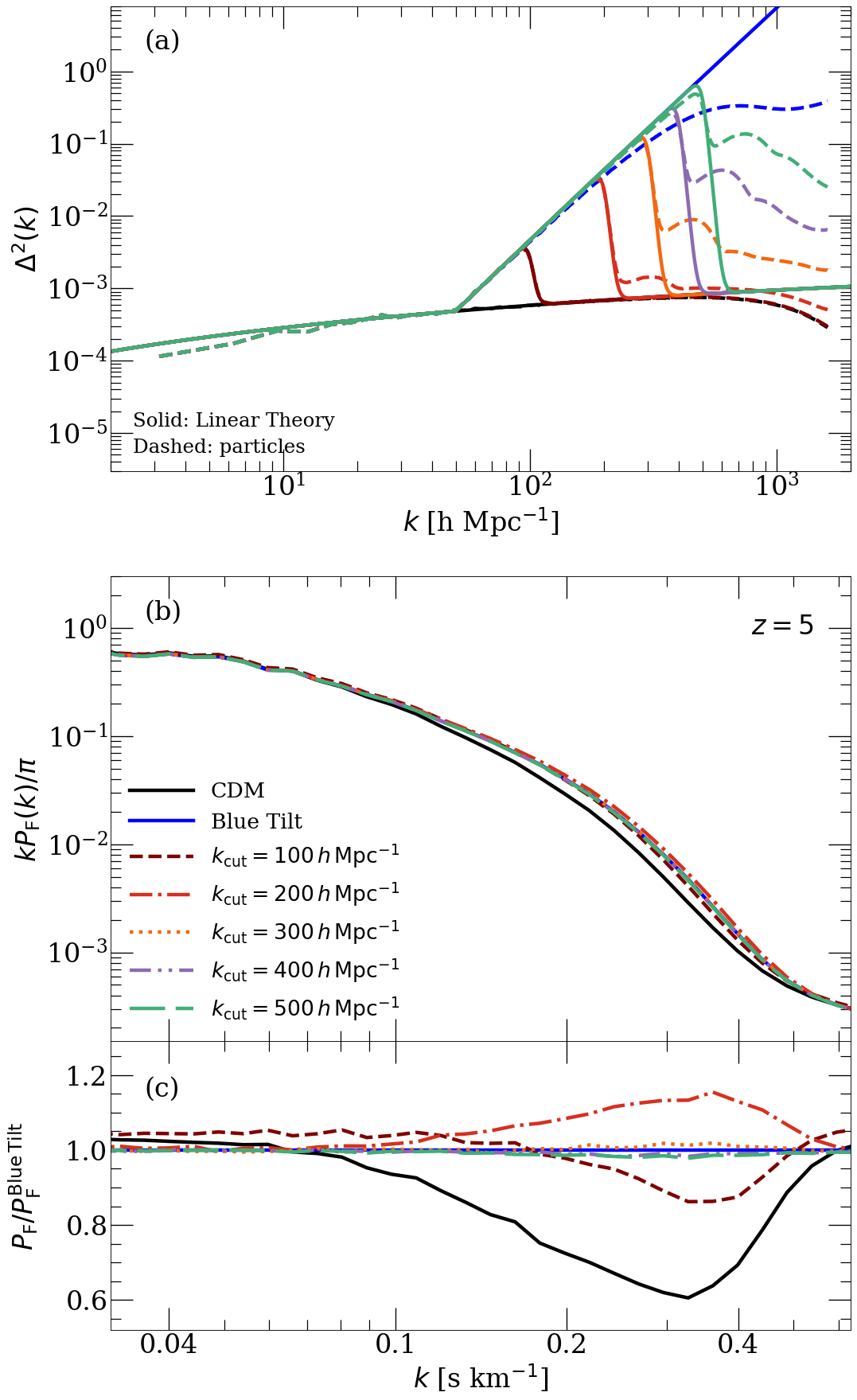}
    \caption{Comparison of tests designed to isolate the range of $k$ scales responsible for the small-scale enhancement in $P_{\rm F}(k)$ in our fiducial Blue Tilt cosmology relative to CDM.  {\bf Top:} Initial power spectra in our cutoff tests, with $k_{\rm cut}$ varying from $100$-$500$ $h$ Mpc$^{-1}$.   {\bf Bottom:} $P_{\rm F}(k)$ in each test, compared against the corresponding CDM and Blue Tilt reference runs (see text).  We find converged Blue Tilt power spectra for $k_{\rm cut} \gtrsim 300$ $h$ Mpc$^{-1}$, with $k_{\rm cut} = 100$ and $200$ $h$ Mpc$^{-1}$ respectively under- and over-producing the small-scale enhancement at $k \gtrsim 0.1$ s km$^{-1}$.  }
    \label{fig:kcut_ic_power}
\end{figure}

In this appendix, we scrutinize the co-moving scales responsible for boosting the small-scale Ly$\alpha$ flux power in the Blue Tilt cosmology relative to the CDM scenario.  
Recall that in Figure~\ref{fig:DM_power_ICs}, we show that the small-scale enhancement applied to the initial conditions in our highest-resolution Blue Tilt runs is not well-captured at $k \gtrsim 300$ $h$ Mpc$^{-1}$, since the fluctuations enter the non-linear regime at smaller scales by $z_{\rm init} = 300$.  
While our tests in Appendix~\ref{app:zinit} provide strong evidence that our fiducial simulations are converged in the choice of $z_{\rm init}$ (with respect to $P_{\rm F}(k)$), it is instructive to consider whether the $k$-scales responsible for the small-scale power enhancement are well-captured in our initial conditions.  

We do this by re-running our test set used in Appendix~\ref{app:zinit} ($2$ $h^{-1}$Mpc box, $N = 1024^3$ cells) with our Blue Tilt cosmology, but with the power enhancement switched off above a cutoff wavenumber $k_{\rm cut}$.  
That is, we set $\mathcal{P}^{\text{Blue Tilt}}_{\rm lin}(k > k_{\rm cut}) = \mathcal{P}^{\rm CDM}_{\rm lin}(k > k_{\rm cut})$, such that the enhancement in power peaks at approximately $k_{\rm cut}$.  
The top panel of Figure~\ref{fig:kcut_ic_power} 
shows initial conditions for tests with $k_{\rm cut} = 100$-$500$ $h$ Mpc$^{-1}$ in a format similar to Figure~\ref{fig:DM_power_ICs}, with solid and dashed curves showing the linear theory and IC dark matter particle power, respectively.  
These models peak close to $k_{\rm cut}$ and drop back to CDM at higher $k$, such that they isolate the net effect of the adiabatic power enhancement at $k < k_{\rm cut}$.  
Note that the power spectrum of the particle ICs retains some spurious enhancement at $k > k_{\rm cut}$ due to aliasing near the cutoff scale, though they drop below the fiducial Blue Tilt ICs (blue dashed curve) in all cases.  

\begin{figure*}
    \centering
    \includegraphics[width=0.95\linewidth]{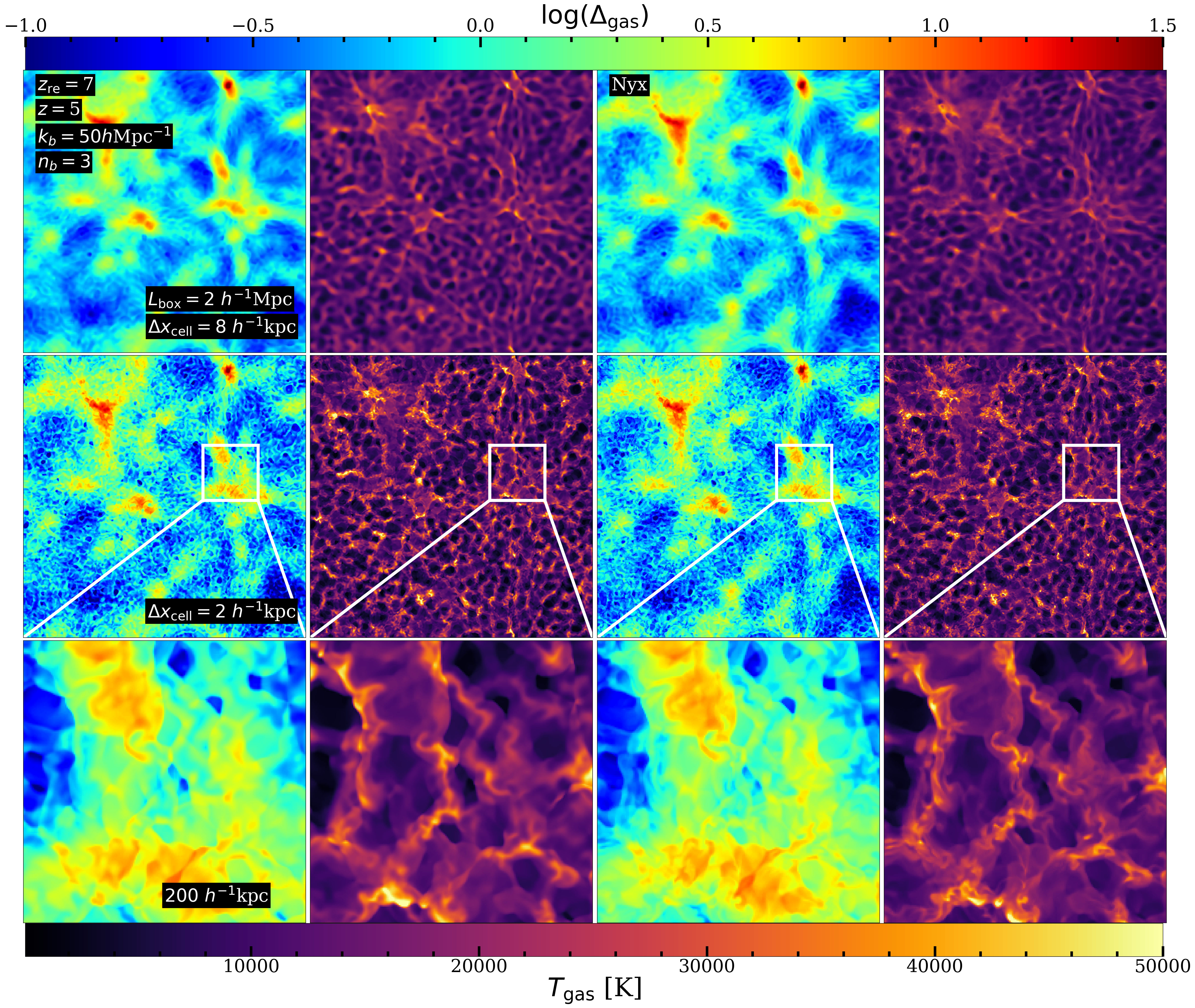}
    \caption{Visualization of gas properties (density and temperature) in Blue Tilt runs with \textsc{RadHydro} (left) and \textsc{Nyx} (right).  The layout is the same as that of Figure~\ref{fig:visualization}, although here we use a $2$ $h^{-1}$Mpc box with $8$ and $2$ $h^{-1}$kpc spatial resolution.  The low-resolution runs are indistinguishable in both density and temperature.  The high resolution runs look very similar on large scales, but differ slightly in the $T$ map at the smallest scales.  The differences hint that turbulence may be starting to form at resolved scales in the Blue Tilt case, and that \textsc{Nyx} captures this effect better than does \textsc{RadHydro}.  }
    \label{fig:nyx_vis}
\end{figure*}

The bottom panels show the corresponding $P_{\rm F}(k)$ for our reference CDM and Blue Tilt runs and the runs with varying $k_{\rm cut}$.  
We see that, as expected, the run with $k_{\rm cut} = 100$ significantly under-estimates the enhancement of power relative to CDM in the fiducial Blue Tilt run.  
Perhaps surprisingly, the $k_{\rm cut} = 200$ $h$ Mpc$^{-1}$ case actually displays a {\it larger} enhancement, suggesting that the $k = 100-200$ $h$ Mpc$^{-1}$ range is the source of most of the small-scale enhancement\footnote{It is unclear why $P_{\rm F}(k)$ is enhanced in the $k_{\rm cut} = 200$ $h$ Mpc$^{-1}$ case over the fiducial Blue Tilt one.  One possibility is that the peak in this scenario concentrates small-scale power at a scale the Ly$\alpha$ forest is most sensitive to, and in the full Blue Tilt case some of this power is pushed to smaller scales that have little effect on baryonic structures prior to the start of reionization.  } to $P_{\rm F}(k)$.  
For $k_{\rm cut} \gtrsim 300$ $h$ Mpc$^{-1}$, $P_{\rm F}(k)$ converges to the fiducial Blue Tilt value, suggesting that the Ly$\alpha$ forest in these simulations is insensitive to dark matter structure at smaller scales.  
This result suggests that (1) our simulations are converged at $z_{\rm init} = 300$ because they are insensitive to deviations in our 1LPT ICs from linear theory at $k \gtrsim 300$ $h$ Mpc$^{-1}$, and (2) the physics responsible for producing the observed differences between Blue Tilt and CDM cosmologies in our highest-resolution runs originates from $50 < k/[h\text{ Mpc}^{-1}] \lesssim 300$.

\section{Test against the \textsc{Nyx} Hydrodynamical Code}
\label{app:Nyx}

As in Refs.~\cite{Cain2024a,Cain2025b}, we validate our results with tests against the \textsc{Nyx} cosmological hydrodynamical code (see Ref.~\citep{Almgren2013} for a description).  
\textsc{Nyx} and \textsc{RadHydro} are both particle-mesh (PM) gravity codes, so differences between them (for fixed initial conditions) should originate from differences in the hydrodynamics and thermochemistry solvers.  
We also note that the reionization setup in the two codes is fairly similar\footnote{One minor difference is that \textsc{Nyx} also imposes a constant reionization temperature (which we tune to approximately match that in \textsc{RadHydro}), whereas \textsc{RadHydro} permits over-dense regions to cool more while the gas is re-ionizing, resulting in a mildly negative temperature-density relation initially (see Figure 2 of Ref.~\cite{Cain2024a}).  }, with flash ionization and (almost) instantaneous heat injection at $z = z_{\rm re}$. 

Appendix A of Ref.~\cite{Doughty2023} highlights a known issue with the treatment of thermal energy transport at low temperatures in \textsc{Nyx}.  
Specifically, errors in the advection of thermal energy can build up in low-temperature cells that are adjacent to shock-heated, high temperature cells when the thermal energy is much larger than the kinetic energy. 
This can cause significant errors in the temperature of cold ($\sim 10-100$K) gas in over-densities before the start of reionization, which can influence the buildup of small-scale structure and potentially affect our comparison between the two codes.  
To bracket the effect of this uncertainty, we include a set of \textsc{Nyx} runs where we enforce a tight power-law temperature-density relation in the IGM prior to $z_{\rm re}$, which (intentionally) over-compensates for the effect of errors in thermal energy advection.  
We refer to this as the ``enforced TDR'' case.  
This allows us to quantify the uncertainty arising from different treatments of thermal energy in \textsc{Nyx} and \textsc{RadHydro}.  

\begin{figure}
    \centering
    \includegraphics[width=\linewidth]{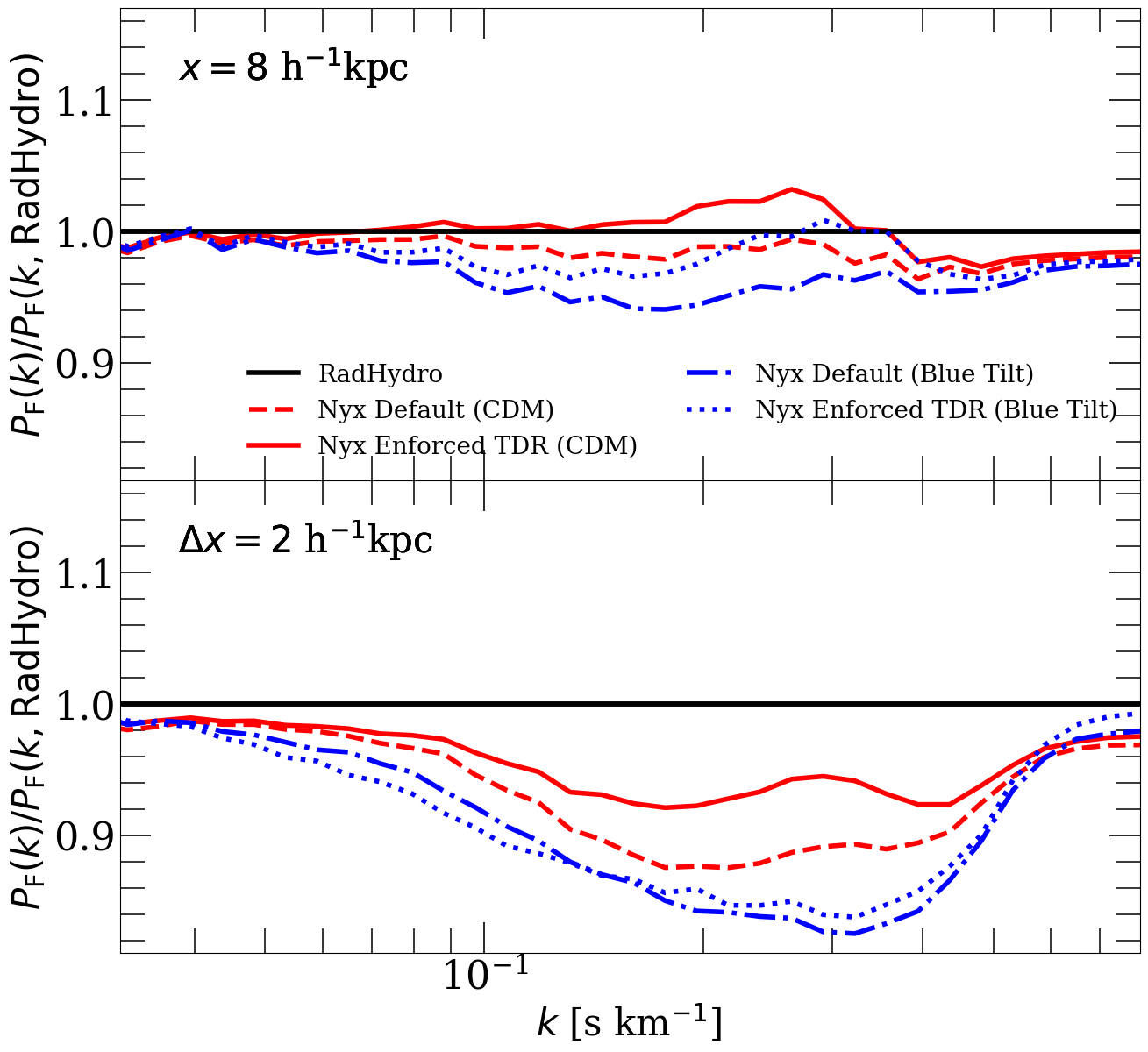}
    \caption{Comparison of $P_{\rm F}(k)$ in \textsc{RadHydro} and \textsc{Nyx}.  The top and bottom panels compare $P_{\rm F}(k)$ at $8$ and $2$ $h^{-1}$kpc resolution, respectively.  Red and blue lines denote CDM and Blue Tilt cosmologies, and line styles further differentiate between types of \textsc{Nyx} runs (see text).  Discrepancies between \textsc{RadHydro} and \textsc{Nyx} are at the few-percent level for $\Delta x = 8$ $h^{-1}$kpc and increase to $10-20\%$ at high $k$ for $\Delta x = 2$ $h^{-1}$kpc.  }
    \label{fig:nyx_PkF_compare}
\end{figure}

Figure~\ref{fig:nyx_vis} shows a visual comparison of \textsc{RadHydro} (left) and \textsc{Nyx} (right) assuming our fiducial Blue Tilt cosmology at $z = 5$.  
As noted in Table~\ref{tab:simulation_summary}, our box size and resolutions for this test match those shown in Figure 1 of Ref.~\cite{Cain2024a} - that is, $L_{\rm box} = 2$ $h^{-1}$Mpc and $\Delta x_{\rm cell} = 8$ and $2$ $h^{-1}$kpc, as in Appendix~\ref{app:zinit}.  
The plot is laid out similarly to Figure~\ref{fig:visualization}, with \textsc{RadHydro} slices shown on the left and \textsc{Nyx} on the right. 
The codes are almost indistinguishable in the low-resolution case (top row) and are also very similar at high-resolution (middle row). 
This re-affirms the finding in Appendix A of Ref.~\cite{Cain2024a} that \textsc{RadHydro} and \textsc{Nyx} make very similar predictions for the small-scale TDR, and extends that result to include our fiducial Blue Tilt model.   

However, the zoom in the bottom row does reveal one difference between the two codes. 
In particular, the $T$ map reveals subtle differences in gas dynamics at scales close to the resolution limit.  
The gas in the \textsc{Nyx} run shows discernible signs of small-scale eddies beginning to form in the hot, compressed gas around recently destroyed minihalos.  
Indeed, these flows are reminiscent of the turbulent eddies seen in the much higher-resolution simulations of Ref.~\cite{Cain2025b}.  
It was demonstrated in the supplementary material of that work (\S C.3) that these eddies begin to form at lower spatial resolution in \textsc{Nyx} than they do in \textsc{RadHydro}, likely due to differences in the numerical diffusivity at the grid scale of their hydrodynamical solvers.  
It is therefore reasonable to expect that, given the more violent small-scale relaxation occurring in our fiducial Blue Tilt model, these turbulent features should begin to emerge even at the somewhat lower spatial resolutions simulated here.  

In Figure~\ref{fig:nyx_PkF_compare}, we compare $P_{\rm F}(k)$ in \textsc{RadHydro} and \textsc{Nyx} by plotting the ratios of their predicted power spectra at $z = 5$.  
The top and bottom panels compare results for $8$ and $2$ $h^{-1}$kpc, respectively.  
Red and blue curves denote CDM and Blue Tilt cosmologies, respectively, while different line styles differentiate between default and ``enforced TDR'' \textsc{Nyx} runs (see legend).  
We see in the top panel that in both the CDM and Blue Tilt cases, differences in $P_{\rm F}(k)$ between \textsc{RadHydro} and \textsc{Nyx} are at the few-percent level, and comparable to the differences between the two types of \textsc{Nyx} runs.  
However, in the bottom panel the differences are modestly larger, with the Blue Tilt case being different by as much as $20\%$ at $k \approx 0.3$ s km$^{-1}$.  
While these differences are not large enough to change our main results, they are perhaps surprising in light of the high degree of similarity of the $\Delta$ and $T$ maps in Figure~\ref{fig:nyx_vis}.   

We speculate that early stages of turbulent eddy formation in the high-resolution \textsc{Nyx} run may be playing a role in setting these modest differences.  
This could be true if (1) these eddies smooth out fluctuations in HI number density slightly on the smallest scales and/or (2) they increase the small-scale velocity dispersion of the gas enough to significantly broaden the Ly$\alpha$ emission features.  
We have tested the second possibility by setting all peculiar velocities in both simulations to $0$ and re-computing $P_{\rm F}(k)$.  
We find that this exercise, though it changes $P_{\rm F}(k)$ considerably, has little effect on the relative difference between the simulations.  
This suggests that the cause of the discrepancy is either (1) or perhaps something else.  
Since these discrepancies are not large enough to impact our main results, we have not investigated them further here.  
However, the question of whether un-resolved turbulence has an effect on the $4 < z < 5$ Ly$\alpha$ forest deserves further study.

\begin{figure*}
    \centering
    \includegraphics[scale=0.26]{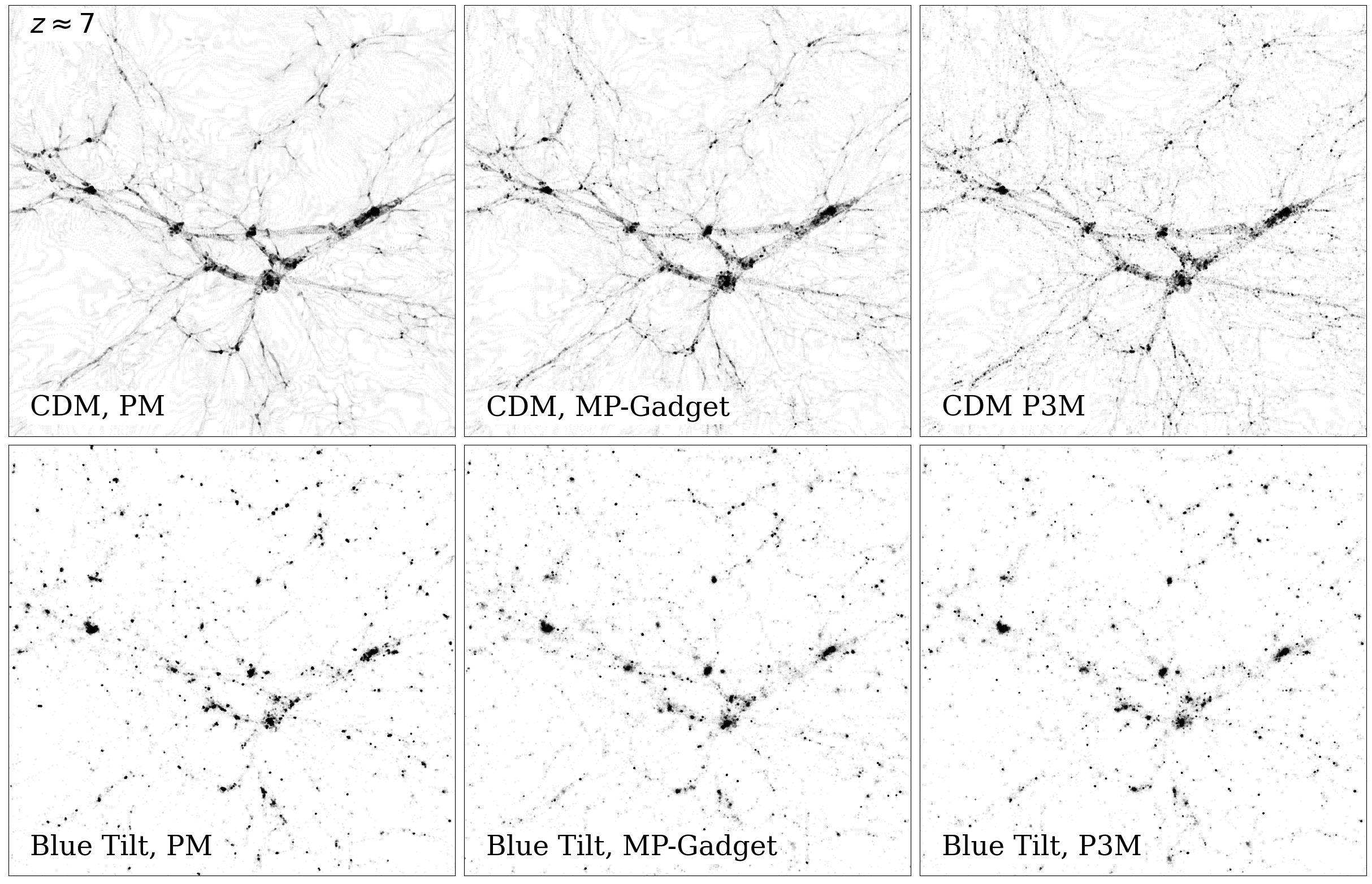}
    \caption{Slices through the DM particle distribution in CDM (top) and Blue Tilt (bottom) runs with different gravity treatments (left to right) at $z \approx 7$.  The cutouts are $800$ $h^{-1}$kpc on a side and $0.5$ $h^{-1}$kpc thick.  From left to right, we show \textsc{RadHydro} (PM), MP-Gadget (Tree-PM), and the N-body code of Ref.~\cite{Trac2015} (P3M).  In the top row, we can see that Tree-PM and P3M do a better job of capturing the smallest dark matter structures in and around filaments than PM.  In the Blue Tilt case, the main effect of PM appears to be that the smallest halos are slightly less compact than they should be.  However, at scales of a few $h^{-1}$kpc that are relevant for the Ly$\alpha$ forest, the agreement appears quite good.  }
    \label{fig:DM_slices}
\end{figure*}

\section{Effects of Particle-Mesh Gravity}
\label{app:PM}

Our goal in this section is to assess the effects of our use of PM gravity to model dark matter dynamics on our results.  
We use two codes to make this comparison.  
The first is the publicly available particle code MP-Gadget~\citep{Feng2018}, which solves for the dark matter particle accelerations using the Tree-PM method and for gas dynamics using smoothed particle hydrodynamics (SPH).  
We have also run dark matter-only simulations using the N-body code from Ref.~\citep{Trac2015}, which uses a P3M gravity solver.  
Both Tree-PM and P3M are more accurate gravity solvers on small scales than PM, since they directly resolve particle-particle force pairs and thus avoid smoothing effects near the grid scale that occur in PM.  
Since MP-Gadget uses particles to model the gas also, comparing to it also helps gauge differences between SPH codes and Eulerian codes such as \textsc{RadHydro} and \textsc{Nyx}.  
In this section we run the same tests in $2$ $h^{-1}$Mpc boxes that we show in the previous two appendices.  

\begin{figure*}
    \centering
    \includegraphics[width=0.9\linewidth]{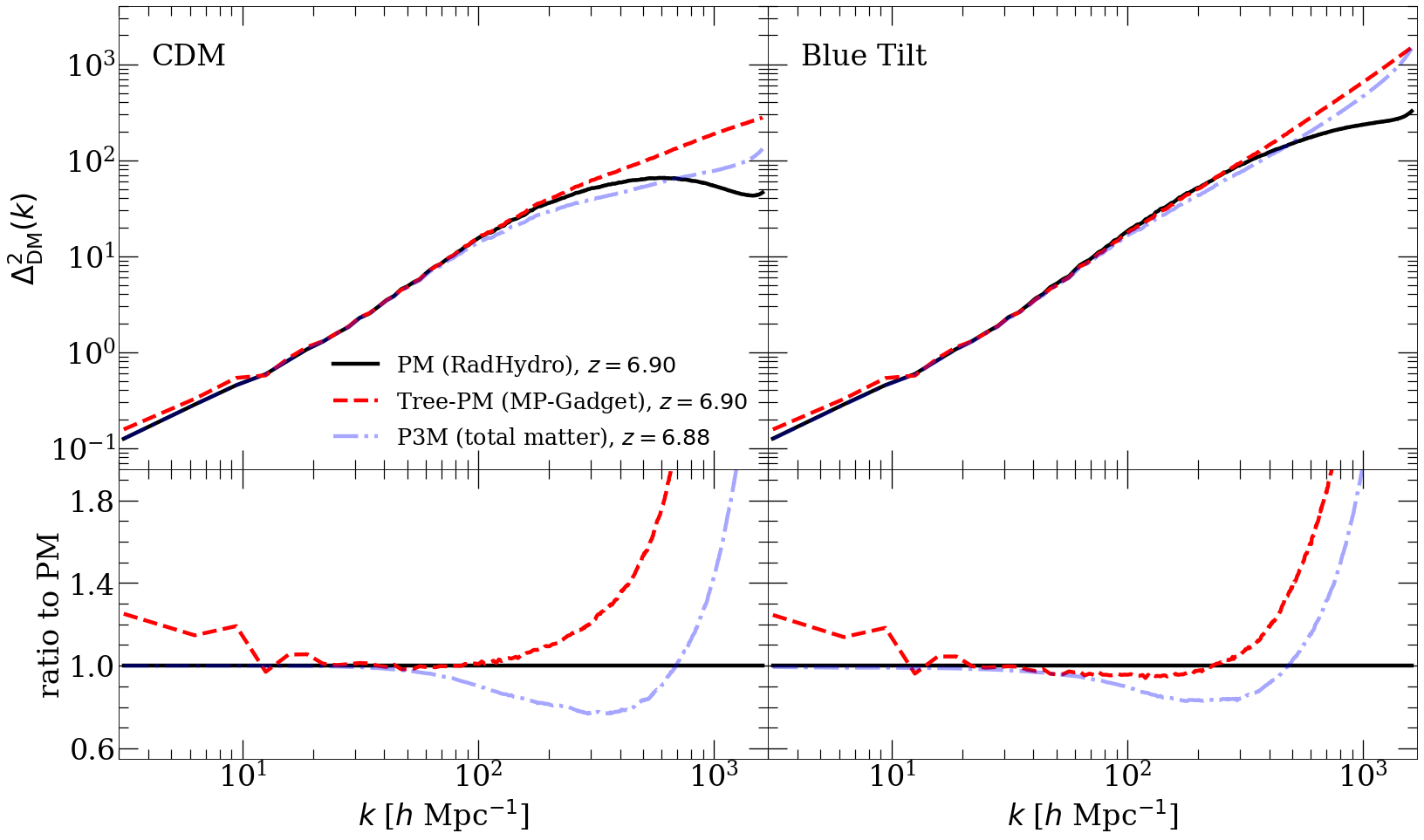}
    \caption{Dark matter power spectra in the snapshots shown in Figure~\ref{fig:DM_slices}, with the CDM and Blue Tilt comparisons shown on the left and right, respectively.  We show the P3M case as a faded curve since it does not include baryons, which likely explains the suppression of power relative to the PM case at $100 \lesssim k/[h\text{ Mpc}^{-1}] \lesssim 500$.  The PM and MP-Gadget runs agree well up to $k \approx 300$ $h\text{ Mpc}^{-1}$, above which the MP-Gadget run retains more power thanks to its better treatment of gravity near the particle scale.  Encouragingly, the agreement between all three cases is actually better in the Blue Tilt case than in CDM, further suggesting that PM is acceptable for the purposes of this work.  }
    \label{fig:DM_power_PM}
\end{figure*}

We start by visualizing the dark matter distribution in CDM and Blue Tilt models at $z \approx 7$.  
We show cutouts $800$ $h^{-1}$kpc on a side and $0.5$ $h^{-1}$kpc thick in \textsc{RadHydro} (PM), MP-Gadget (Tree-PM) and the N-body code of Ref.~\cite{Trac2015} (left to right).  
The top row shows CDM and the bottom our fiducial Blue Tilt model.  
We can see how PM differs from Tree-PM and P3M most easily in the top row.  
All three panels have the same large-scale particle distribution, but differ in the amount of granularity they resolve in and around dense filaments. 
PM captures the smallest structures the least well, with Tree-PM and P3M displaying significantly more structure on the smallest scales.

\begin{figure*}
    \centering
    \includegraphics[width=0.48\linewidth]{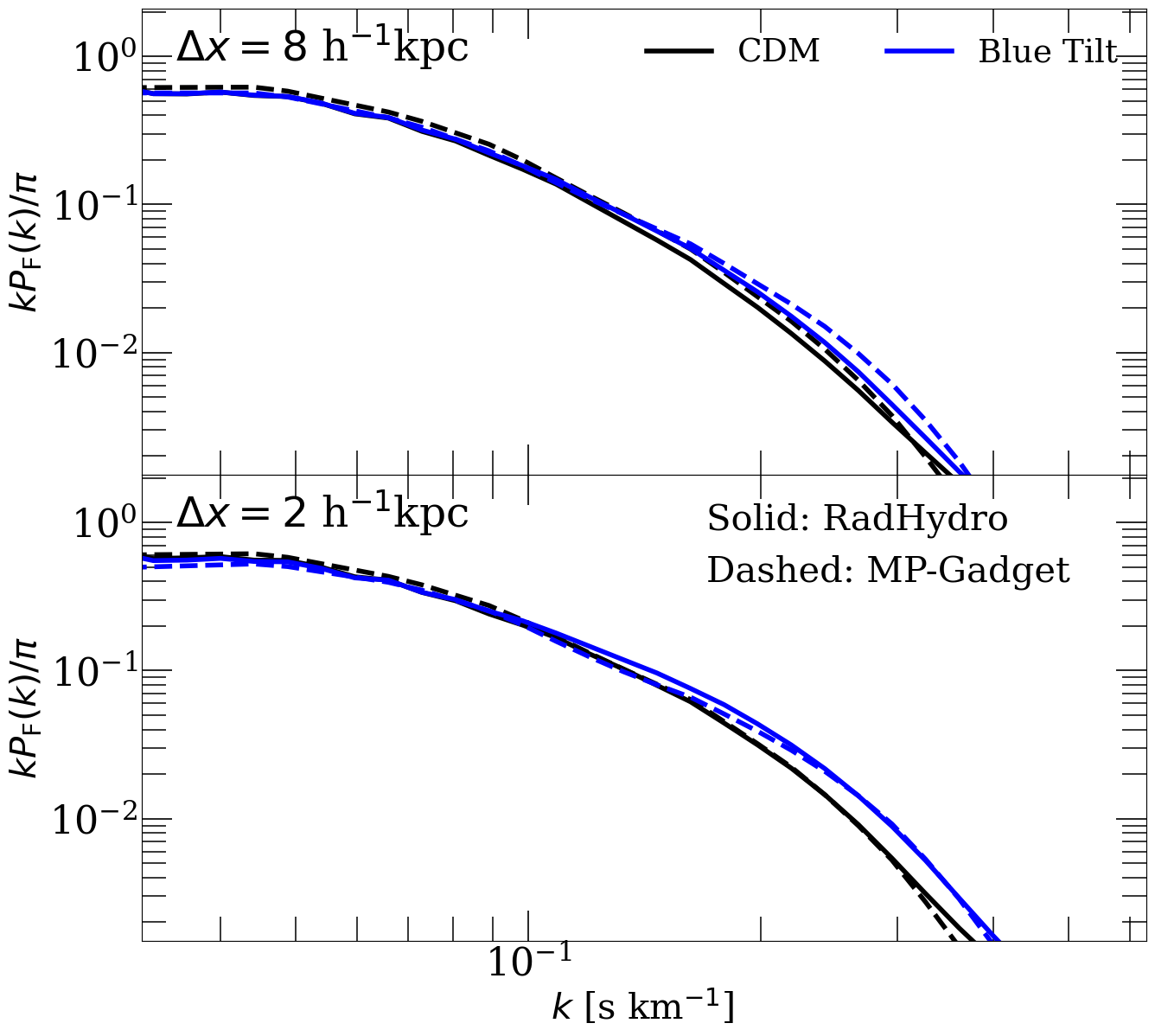}
    \includegraphics[width=0.48\linewidth]{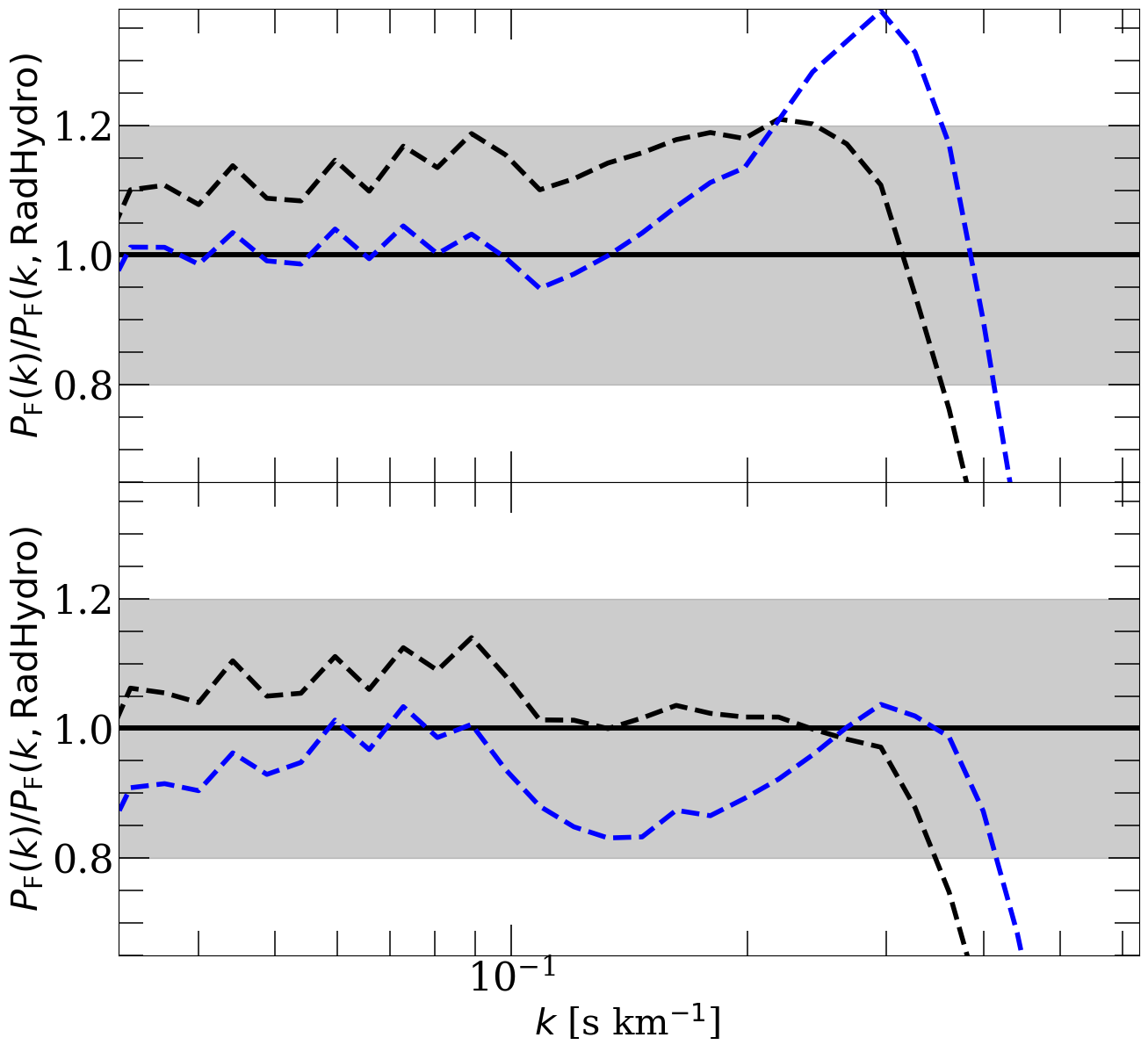}
    \caption{Differences between $P_{\rm F}(k)$ in \textsc{RadHydro} and \textsc{MP-Gadget} runs, for the same resolutions and box sizes as in Figure~\ref{fig:zinit_power_ratios} at $z = 5$.  The left side compares $P_{\rm F}(k)$ directly between our tests, and the right side shows ratios between \textsc{MP-Gadget} and \textsc{RadHydro}, as we did with \textsc{Nyx} in Figure~\ref{fig:nyx_PkF_compare}.  The shaded bands on right indicate a $\pm 20\%$ range.  See text for details.  }
    \label{fig:Lya_forest_PMhack}
\end{figure*}

Counter-intuitively, the differences are actually less obvious in the Blue Tilt cosmology, despite it having more small-scale structure.  
In this case, there is much less filamentary structure around over-densities, with most particles having collapsed into a gravitationally-bound halo by $z = 7$.  
The smaller halos are noticeably more compact in the Tree-PM and P3M runs than in the PM case, suggesting that PM artificially inflates the virial radius of small halos slightly.  
This makes sense because the gravitational forces are limited by the scale of the PM grid resolution (which is the same as the gas resolution) and are thus hindered from collapsing below a certain minimum size.  
However, this size still appears to be smaller than the PM grid resolution itself, and as such these differences should be at too small a scale to affect resolved gas structures appreciably.  
Overall, the visual similarity of the PM case to the other two is encouraging and suggests that the DM physics essential for setting Ly$\alpha$ forest properties is being captured reasonably well in the PM case, even for the Blue Tilt cosmology. 

Figure~\ref{fig:DM_power_PM} compares the dark matter power spectra of the dark matter particles in each of the snapshots in Figure~\ref{fig:DM_slices}.  
We compare the three CDM runs at $z \approx 7$ on the left, and the Blue Tilt runs on the right.  
The bottom rows show the ratio of each curve with the respective PM run.  
The P3M run is shown with a faded blue curve since its dark matter and total matter power spectra are the same, which is not true of the PM and MP-Gadget runs.  
All three runs agree well at $k < 100$ $h$ Mpc$^{-1}$, with the P3M run dropping below the other two at around this scale, likely due to the absence of baryon physics in that run.  
At $k < 200$ $h$ Mpc$^{-1}$, the PM run begins to drop below MP-Gadget, reflecting the small-scale smoothing seen in Figure~\ref{fig:DM_slices}.  
While the same trends are seen in both cosmologies, the agreement between the three runs is actually better down to $k$ of a few hundred in the Blue Tilt case than in CDM, confirming the improved agreement seen in Figure~\ref{fig:DM_slices}.  
This shows that the smaller-scale dark matter power in the PM runs is captured well at $k \lesssim 300$ $h$ Mpc$^{-1}$, the same range of scales that are well-captured by our $z_{\rm init} = 300$ Blue Tilt initial conditions (per Figure~\ref{fig:DM_power_ICs}).  
As shown in Appendix~\ref{app:kcut}, we have checked that the bulk of the effect on $P_{\rm F}(k)$ seen in our Blue Tilt model relative to CDM originates from these scales.

Lastly, in Figure~\ref{fig:Lya_forest_PMhack}, we compare $P_{\rm F}(k)$ at $z = 5$ between \textsc{RadHydro} and \textsc{MP-Gadget} codes.  
We show the full power spectrum in the left half, with top and bottom indicating resolutions of $8$ and $2$ $h^{-1}$kpc, respectively.  
Blue and black curves indicate our Blue Tilt and CDM cosmologies, while solid and dashed lines show results from \textsc{RadHydro} and \textsc{MP-Gadget}, respectively.  
The right panels show the corresponding ratios between different codes for different parameters (as in Figure~\ref{fig:nyx_PkF_compare}), and the gray shaded bands denote $\pm 20\%$.  
On the left, we see that the two codes produce broadly similar results, but that there is slightly more power in the lower-resolution runs in \textsc{MP-Gadget} than in \textsc{RadHydro}.  
At high $k$, there is good agreement for the high-resolution runs, but there is a noticeable shape difference at $0.1 < k /[{\rm s\,km}^{-1}] < 0.2$.  
There also seems to be some dependence on cosmology, with the Blue Tilt power being less elevated relative to CDM in \textsc{MP-Gadget} than in \textsc{RadHydro}.  
These differences are most easily seen on the right.  
It is worth noting that these differences are generally at the $10-20\%$ level, with the largest difference between any two curves on the right being $\approx 30\%$.  
This is somewhat smaller than the effect of resolution convergence, which we found in the previous sections could be as high as $50\%$ for CDM and a factor of $2-3$ for Blue Tilt - thus, we expect our findings are qualitatively insensitive to the methodological differences between the two codes.  

There are a few reasons to expect that there should be $10-20\%$ level differences in Figure~\ref{fig:Lya_forest_PMhack}.  
First, particle-based codes like \textsc{MP-Gadget} do a better job of resolving over-dense structures than mesh codes at a fixed number of resolution elements.  Thus, it may be expected that \textsc{MP-Gadget} should converge more quickly to the correct $P_{\rm F}(k)$ than \textsc{RadHydro}.  
This could explain why the former has more power at high $k$ in the $8$ $h^{-1}$kpc case than the latter, but the two codes converge to more similar answers at $2$ $h^{-1}$kpc resolution.  
However, this boost in small-scale power is at most $30\%$ at $k \approx 0.3$ s km$^{-1}$ for the Blue Tilt cosmology - not enough to overcome the $2.5\times$ difference seen in the convergence comparison in Figure~\ref{fig:resolution_convergence_ratios}.  
As such, we can confidently conclude that Tree-PM/SPH codes like \textsc{MP-Gadget} should still suffer from the lack of resolution convergence identified in this paper, although perhaps to a moderately lesser degree than mesh-based codes. 
However, there are several other important differences between \textsc{RadHydro} and \textsc{MP-Gadget} that could contribute to the differences in Figure~\ref{fig:Lya_forest_PMhack}.  
These include differences in the treatment of star formation\footnote{Our \textsc{MP-Gadget} simulations convert gas particles to collisionless star particles when they reach over-densities of $> 1000$. \textsc{RadHydro} does not have any star formation criteria.  }, thermochemistry, and estimation of $P_{\rm F}(k)$ itself, all of which could plausibly contribute $\lesssim 10\%$ level differences with \textsc{RadHydro}.  
Given these considerations, the level of agreement we find with \textsc{MP-Gadget} is quite encouraging.

\clearpage
\bibliography{biblio}

\end{document}